\pdfoutput=1
\documentclass[a4paper,fleqn]{cas-sc}

\usepackage{amsmath,amssymb,amstext}

\usepackage[T1]{fontenc}

\usepackage[caption=false]{subfig}
\usepackage{booktabs}
\usepackage{multirow}
\usepackage{makecell}

\usepackage{xcolor}
\usepackage{graphicx}
\usepackage{flafter}
\usepackage{placeins}

\usepackage{algorithm}
\usepackage{algpseudocode}

\usepackage[numbers,sort]{natbib}

\providecommand{\tensor}[1]{\boldsymbol{#1}}
\DeclareMathOperator{\tr}{\mathrm{tr}}

\numberwithin{equation}{section}

\begin{document}
\let\WriteBookmarks\relax
\def\floatpagepagefraction{1}
\def\textpagefraction{.001}

\shorttitle{Piston-Driven Elastic--Plastic Waves with EOS-Closure Comparison}
\shortauthors{Giron, Steinberg, \& Krief}

\title[mode=title]{Piston-Driven Elastic--Plastic Waves with Thermal--Elastic Energy Decomposition and EOS-Closure Comparison}

\author[1]{Itamar Giron}[orcid=0000-0003-2234-1319]
\cormark[1]
\ead{itamar.giron@mail.huji.ac.il}
\credit{Conceptualization, Methodology, Software, Validation, Formal analysis, Investigation, Visualization, Writing - original draft, Writing - review \& editing.}

\author[1]{Elad Steinberg}[orcid=0000-0003-0053-0696]
\ead{elad.steinberg@mail.huji.ac.il}
\credit{Conceptualization, Methodology, Software, Validation, Formal analysis, Investigation, Visualization, Writing - original draft, Writing - review \& editing.}

\author[1]{Menahem Krief}[orcid=0000-0002-7093-6467]
\ead{menahem.krief@mail.huji.ac.il}
\credit{Conceptualization, Methodology, Software, Validation, Formal analysis, Investigation, Visualization, Writing - original draft, Writing - review \& editing.}

\affiliation[1]{organization={Racah Institute of Physics, The Hebrew University},
            city={Jerusalem},
            postcode={9190401},
            country={Israel}}

\cortext[1]{Corresponding author}

\begin{abstract}
	We derive a complete analytic solution of the one-dimensional elastic--perfectly plastic piston problem in a hypoelastic solid under uniaxial strain for a general equation of state. The solution covers all three regimes: elastic, two-wave elastic--plastic, and overdriven single-shock. The solution is formulated under two EOS closures: the full-internal-energy EOS closure, in which the EOS is supplied with the total internal energy $e=e_{th}+e_{el}$, and the thermal-energy EOS closure, in which the EOS is supplied only with the thermal energy $e_{th}$, excluding recoverable elastic shear energy from the EOS input. This yields closed relations for the wave speeds, yield state, post-wave states, and piecewise profiles of the main mechanical and thermodynamic fields. Comparisons with a compatible staggered-grid Lagrangian scheme verify the solution across Mie--Gr\"uneisen and ideal-gas test problems and show that the two EOS closures agree closely for small yield-strength to shear-modulus ratio $Y_0/G$, but can differ substantially when recoverable elastic energy is not negligible. Numerical comparisons agree with the analytic solution, and a five-case convergence study shows the expected first- to sub-first-order behavior for discontinuous waves, with substantially better shock-dominated convergence when linear viscosity is included.
\end{abstract}

\begin{highlights}
	\item Analytic solution of the 1D elastic-plastic piston problem under uniaxial strain.
	\item Complete solutions cover elastic, two-wave, and overdriven regimes.
	\item General-EOS formulas are derived for thermal-energy and full-internal-energy EOS closures.
	\item EOS-closure effects are weak for small $Y_0/G$ and strong at moderate $Y_0/G$.
	\item Exact states and profiles provide a code-verification benchmark.
\end{highlights}


\maketitle

\section{Introduction} \label{sec:intro}

Dynamic loading of solids by impact or piston motion generates elastic precursors, plastic waves, and overdriven shocks that have long served as canonical problems in shock physics and computational solid dynamics \citep{Taylor1948,wilkins2013computer}. The one-dimensional piston problem is especially useful because it exposes, in a minimal setting, the interplay between elastic compression, yielding, plastic shock formation, and equation-of-state-controlled volumetric response. It therefore remains a standard benchmark for both physical analysis and code verification~[\citealp{UDAYKUMAR2003136,MAIRE2013626,Tyndall1993,LIEBERMAN2019318,LIEBERMAN2019467}].

A standard description of this response is the Wilkins-type hypoelastic--plastic framework, which is widely used in Lagrangian, Eulerian, and ALE computations of solids \citep{wilkins2013computer,HughesWinget1980,simo2006computational,Shashkov2013_planar,Shashkov2013_cylindrical,UDAYKUMAR2003136,SAMBASIVAN2013334}. In this setting the volumetric response is supplied by an equation of state, while the deviatoric stress is evolved through a rate constitutive law using an objective stress rate, in the present work we adopt the Jaumann rate. The model assumes that elastic shear response is represented incrementally rather than through a stored finite-strain elastic potential, that the deviatoric strain rate admits an additive elastic--plastic split, and that plastic flow is isochoric and governed here by perfect $J_2$ plasticity. These assumptions make the model particularly natural for the classical piston benchmark and for the numerical formulation used for comparison below. By contrast, hyperelastic formulations derive stress from a stored-energy function, typically through the deformation gradient \citep{ogden1997non,holzapfel2000nonlinear,KLUTH20109092,CAMACHO1997269,MILLER2001131,BURTON2018492}.

A separate issue is thermodynamic consistency in the coupling between the strength model and the equation of state. In many practical hypoelastic--plastic formulations, the equation of state is supplied with the total internal energy $e=e_{th}+e_{el}$, even though part of that energy is the recoverable deviatoric elastic energy $e_{el}$, while the thermal energy is $e_{th}$ \citep{MAIRE2013626,MILLER2001131,Rice1971,Shashkov2013_planar}. The thermal-energy EOS closure instead evolves the thermal energy $e_{th}$ independently and supplies only that quantity to the equation of state, so that recoverable elastic shear energy is excluded from the EOS input while the elastic contribution is tracked separately. What has been missing, however, is a corresponding analytic solution of the piston problem that isolates the consequences of this EOS-closure choice.

The main result of the present paper is a complete analytic solution of the elastic--plastic piston problem for a general equation of state $P=P(e_{\mathrm{eos}},\rho)$ under two EOS closures: the conventional full-internal-energy EOS closure, defined by $e_{\mathrm{eos}}=e=e_{th}+e_{el}$, and the thermal-energy EOS closure, defined by $e_{\mathrm{eos}}=e_{th}$. The derivation covers all three physically relevant regimes: a single elastic wave, a two-wave elastic--plastic structure consisting of an elastic precursor followed by a plastic shock, and the overdriven single-shock regime. It yields the admissible wave-speed equations, the yield state, closed relations for the post-wave states, and the corresponding piecewise-constant solution profiles. Earlier analyses treated parts of this problem, most notably under the full-internal-energy EOS closure, but not this unified general-EOS treatment across all three regimes and both EOS closures~[\citealp{wilkins2013computer,UDAYKUMAR2003136,MAIRE2013626,LIEBERMAN2019318,LIEBERMAN2019467,Lieberman2026MultiMat}]. Relative to these analyses, the present work (i) treats both the full-internal-energy and the thermal-energy EOS closures, (ii) covers all three wave regimes, (iii) holds for a general EOS rather than a specific Mie--Gr\"uneisen form, and (iv) supplies a verification test suite spanning all three regimes, with tabulated analytic states and profiles under both EOS closures. Most recently, \citet{Lieberman2026MultiMat} extended the hypoelastic piston solution to linear and power-law strain hardening and used it to verify hydrodynamic codes.

The resulting solution serves two roles. Physically, it identifies when excluding recoverable elastic energy from the equation of state materially changes the predicted wave structure: the two EOS closures are nearly indistinguishable for small yield-strength to shear-modulus ratio $Y_0/G$, but can differ strongly in the elastic and two-wave regimes once $Y_0/G$ is moderate or large. Numerically, it provides a stringent verification benchmark for elastic--plastic hydrodynamics codes, see also recent related work on purely hydrodynamic shock problems [\citealp{ramsey2017verification,ramsey2018converging,ramsey2019piston,giron2021solutions,krief2023piston,giron2023solutions,nath2023lie}]. We therefore compare the analytic solutions with the compatible staggered-grid Lagrangian scheme for both Mie--Gr\"uneisen and ideal-gas examples \citep{companion}. The comparisons also show that retaining the linear artificial-viscosity term~\citep{Landshoff1955} alongside the quadratic term~\citep{vonNeumann1950,MorganArcher2021} of the Kuropatenko artificial viscosity~\citep{KuropatenkoAF} improves the quality of shock-dominated results.

The remainder of the paper is organized as follows. Section 2 formulates the piston problem and identifies the elastic, two-wave elastic--plastic, and overdriven single-shock regimes. Section 3 presents the governing equations, the hypoelastic constitutive model, the Rankine--Hugoniot relations, and the thermal--elastic energy decomposition. Section 4 derives the analytic solution in all three regimes for both EOS closures. Section 5 summarizes the nonlinear solve procedure used to construct the analytic states and piecewise profiles. Section 6 presents regime maps and comparisons with the compatible staggered-grid Lagrangian scheme, including the convergence study and the effect of including a linear artificial-viscosity term. Section 7 concludes.

\section{Problem Formulation} \label{sec:problem}

We consider a semi-infinite one-dimensional elastic--plastic medium that is initially at rest. At time $t=0$, a rigid piston located at $x=0$ begins to move into the material with constant velocity $v_{\mathrm{piston}}$ in the positive $x$-direction. This loading generates a compressive wave under uniaxial-strain conditions. The resulting wave structure depends on the imposed piston velocity.

\begin{figure}[pos=htbp]
	\centering
	\subfloat[Spatial configuration.]{
		\includegraphics[width=0.48\textwidth]{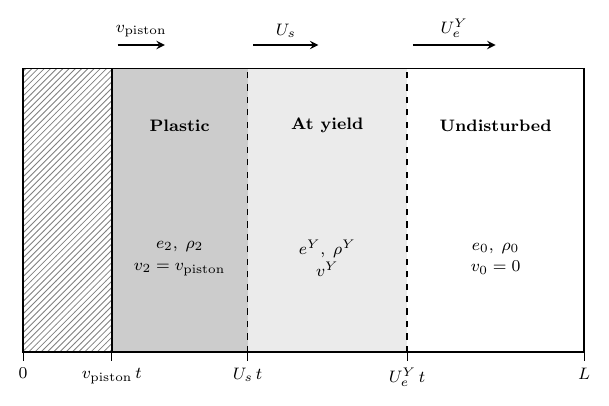}
	}\hfill
	\subfloat[$x$--$t$ diagram.]{
		\includegraphics[width=0.48\textwidth]{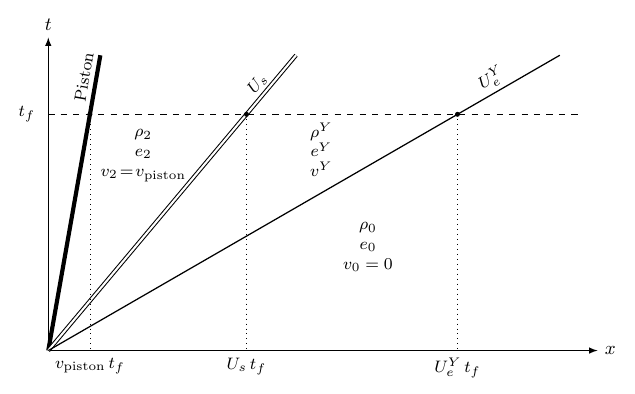}
	}
	\caption{Schematic of the elastic--plastic piston problem in the two-wave regime. (a)~Spatial configuration at a fixed time showing the three material states: post-shock plastic (state~2), yield-point elastic (state~Y), and undisturbed (state~0). (b)~Space--time diagram showing the piston, plastic shock ($U_s$), and elastic precursor ($U_e^Y$) trajectories, with positions marked at snapshot time $t_f$.}
	\label{fig:piston_config}
\end{figure}

For sufficiently small $v_{\mathrm{piston}}$, the response remains purely elastic. In this regime, a single elastic wave propagates with speed $U_e^E$ and brings the material behind the wave to the piston velocity without reaching the yield point. For larger $v_{\mathrm{piston}}$, the response enters a two-wave regime. An elastic precursor propagates with speed $U_e^Y$ and compresses the material to the yield state. A trailing plastic shock then propagates with speed $U_s < U_e^Y$ and further compresses the material until the material behind the shock moves with the piston velocity. As $v_{\mathrm{piston}}$ increases, the plastic shock strengthens and its speed $U_s$ increases. When $U_s$ reaches $U_e^Y$, the plastic shock overtakes the elastic precursor. For still larger piston velocities, the solution consists of a single elastoplastic shock propagating at speed $U_s$. Figure~\ref{fig:piston_config} illustrates the two-wave configuration.

Accordingly, three qualitatively distinct wave structures arise as $v_{\mathrm{piston}}$ varies:

\begin{itemize}
	\item \textbf{Elastic only} ($v_{\mathrm{piston}} \le v_x^Y$): a single elastic wave propagates and brings the material to state~E. At the threshold $v_{\mathrm{piston}} = v_x^Y$, state~E coincides with the yield state (state~Y), but no plastic deformation occurs.
	\item \textbf{Two-wave} ($v_x^Y < v_{\mathrm{piston}}$, $U_s < U_e^Y$): an elastic precursor first brings the material to yield, and a slower plastic shock then compresses it further to satisfy the imposed piston velocity.
	\item \textbf{Overdriven single-shock regime} ($U_s \ge U_e^Y$): the plastic shock overtakes the elastic precursor, and the solution reduces to a single elastoplastic shock connecting state~0 directly to state~2.
\end{itemize}

\section{Governing Equations and Material Model} \label{sec:governing}

We write the governing equations in Lagrangian form~\citep{wilkins2013computer,SAMBASIVAN2013334,Shashkov2013_planar,BURTON201333,companion, HughesWinget1980}. Conservation of mass:
\begin{equation}
	\frac{dm}{dt} = 0
	\label{eq:dmdt}
\end{equation}
where $m$ is the material mass. Conservation of momentum gives
\begin{equation}
	\rho\frac{d\vec{u}}{dt} = \nabla\cdot\tensor{\sigma}
	\label{eq:dudt}
\end{equation}
where $\rho$ is the density, $\vec{u}$ is the material velocity, and $\tensor{\sigma}$ is the symmetric Cauchy stress tensor. Conservation of energy gives
\begin{equation}
	\rho\frac{de}{dt} = \tensor{\sigma}:\nabla\vec{u}
	\label{eq:dedt}
\end{equation}
where $e$ is the specific internal energy. The remaining notation is standard. The velocity-gradient tensor is defined by $(\nabla\vec{u})_{ij} = \partial_j u_i$, and the double contraction is $\tensor{A}:\tensor{B} = \sum_{ij} A_{ij} B_{ij}$. To separate volumetric and deviatoric effects, we decompose the Cauchy stress as
\begin{equation}
	\tensor{\sigma} = \tensor{S} - P\tensor{I}
	\label{eq:sigma_decomp}
\end{equation}
where $\tensor{S}$ is the deviatoric stress tensor, $\tr(\tensor{S})=0$, $P = -\frac{1}{3}\tr(\tensor{\sigma})$ is the hydrostatic pressure, and $\tensor{I}$ is the identity tensor. Substituting Eq.~\eqref{eq:sigma_decomp} into Eqs.~\eqref{eq:dudt} and~\eqref{eq:dedt} gives 
\begin{equation}
	\rho\frac{d\vec{u}}{dt} = \nabla\cdot\tensor{S} - \nabla P
	\label{eq:dudt_SP}
\end{equation}
and
\begin{equation}
	\rho\frac{de}{dt} = \tensor{S}:\nabla\vec{u} - P\nabla\cdot\vec{u}
	\label{eq:dedt_SP}
\end{equation}
Equations~\eqref{eq:dudt_SP}-\eqref{eq:dedt_SP} separate the momentum--energy change into deviatoric forces/work and volumetric compression forces/work. This form is used throughout the remainder of the paper.

\subsection{Hypoelastic model} \label{subsec:hypoelastic}

We now state the constitutive equations for the hypoelastic--perfectly plastic model used throughout the paper. The deviatoric stress is evolved with an objective rate law, the volumetric response is supplied separately by the equation of state, plastic flow is taken to be isochoric, and yielding is enforced by a von Mises condition with perfect plasticity. The deviatoric stress tensor $\tensor{S}$ evolves through the Jaumann co-rotational rate \citep{HughesWinget1980,Shashkov2013_planar,Shashkov2013_cylindrical}

\begin{equation}
	\frac{d\tensor{S}}{dt} + \tensor{S}\tensor{\Omega} - \tensor{\Omega}\tensor{S} = 2G\tensor{\bar{D}}^{el}
	\label{eq:jaumann}
\end{equation}
where $G$ is the shear modulus, $\tensor{\bar{D}}^{el}$ is the deviatoric elastic strain-rate tensor, and $\tensor{\Omega}$ is the spin tensor defined by
\begin{equation}
	\tensor{\Omega} = \frac{1}{2}(\nabla\vec{u} - (\nabla\vec{u})^T)
	\label{eq:Omega}
\end{equation}
Equation~\eqref{eq:jaumann} states that the co-rotational rate of deviatoric stress is proportional to the elastic part of the deviatoric strain rate.
We define the elastic part of the deviatoric strain rate by
\begin{equation}
	\tensor{\bar{D}}^{el} = \tensor{\bar{D}} - \tensor{D}^{pl}
	\label{eq:Del}
\end{equation}
where $\tensor{D}^{pl}$ is the plastic strain-rate tensor and $\tensor{\bar{D}}$ is the total deviatoric strain-rate tensor. Assuming incompressibility of the plastic flow the plastic strain tensor satisfies $\tr(\tensor{D}^{pl})=0$. Equation~\eqref{eq:Del} expresses the standard additive split between elastic and plastic deviatoric deformation \citep{Rice1971,HughesWinget1980}.
The total deviatoric strain-rate tensor is
\begin{equation}
	\tensor{\bar{D}} = \tensor{D} - \frac{1}{3}(\nabla\cdot\vec{u})\tensor{I}
	\label{eq:Dbar}
\end{equation}
where $\tensor{D}$ is the symmetric strain-rate tensor. The symmetric strain-rate tensor is defined by
\begin{equation}
	\tensor{D} = \frac{1}{2}(\nabla\vec{u} + (\nabla\vec{u})^T)
	\label{eq:D}
\end{equation}
Together, Equations~\eqref{eq:Omega} and~\eqref{eq:D} decompose the velocity gradient into its antisymmetric part, which measures local rotation, and its symmetric part, which measures deformation.

With these kinematic definitions in place, we next impose the plasticity condition. Elastic flow is limited by the von Mises yield criterion~\citep{wilkins2013computer,HughesWinget1980}
\begin{equation}
	\tensor{S}:\tensor{S} \le \frac{2}{3}Y_0^2
	\label{eq:von_mises}
\end{equation}
where $Y_0$ is the yield strength. It is convenient to rewrite this condition in terms of the equivalent stress,
\begin{equation}
	S_{eq} = \sqrt{\frac{3}{2}\tensor{S}:\tensor{S}}
	\label{eq:Seq}
\end{equation}
so that the yield condition becomes $S_{eq} \le Y_0$.

\subsection{The Rankine-Hugoniot jump conditions}

Across a shock discontinuity propagating at speed $U$, the Rankine--Hugoniot conditions relate state~1 ahead of the shock to state~2 behind the shock \citep{wilkins2013computer}. For the one-dimensional problem, conservation of mass gives
\begin{equation}
	\rho_1(v_1 - U) = \rho_2(v_2 - U)
	\label{eq:RH_mass}
\end{equation}
conservation of momentum gives
\begin{equation}
	\rho_1 v_1(v_1 - U) - \sigma_1 = \rho_2 v_2(v_2 - U) - \sigma_2
	\label{eq:RH_mom}
\end{equation}
and conservation of total energy gives
\begin{equation}
	\rho_1(e_1 + \tfrac{1}{2}v_1^2)(v_1 - U) - \sigma_1 v_1
	=
	\rho_2(e_2 + \tfrac{1}{2}v_2^2)(v_2 - U) - \sigma_2 v_2
	\label{eq:RH_energy_full}
\end{equation}
Eliminating the shock speed and kinetic energy from~\eqref{eq:RH_mass}--\eqref{eq:RH_energy_full} yields the Hugoniot adiabat
\begin{equation}
	e_2 - e_1 = \frac{1}{2}(\sigma_1 + \sigma_2)\left(\frac{1}{\rho_2} - \frac{1}{\rho_1}\right)
	\label{eq:RH_energy}
\end{equation}
From~\eqref{eq:RH_mass}, the post-shock density is
\begin{equation}
	\rho_2 = \rho_1\frac{U - v_1}{U - v_2}
	\label{eq:RH_rho2}
\end{equation}
Substituting $\sigma = S - P$ into~\eqref{eq:RH_mom} and~\eqref{eq:RH_energy} gives the pressure  
\begin{equation}
		P_2 - P_1 = (S_2 - S_1) + \rho_1(U - v_1)(v_2 - v_1)
	\label{eq:RH_SP}
\end{equation}
and energy jumps
\begin{equation}
	e_2 - e_1 = \frac{(P_1 + P_2) - (S_1 + S_2)}{2\rho_1\rho_2}(\rho_2 - \rho_1)
	\label{eq:e2-e1_SP}
\end{equation}
in terms of the deviatoric stress. Combining~\eqref{eq:RH_mass} and~\eqref{eq:RH_mom} to eliminate the post-shock velocity gives
\begin{equation}
	(v_1 - U)^2 = \frac{\rho_2\left[(P_2 - P_1) - (S_2 - S_1)\right]}{\rho_1(\rho_2 - \rho_1)}
	\label{eq:RH_U}
\end{equation}

\subsection{Thermal-elastic energy decomposition} \label{subsec:energy_split}

Following~\citep{Rice1971,HughesWinget1980,Shashkov2013_cylindrical,MILLER2001131,LI2022110675,companion}, we distinguish between thermal and elastic contributions to the internal energy. In the conventional full-internal-energy EOS closure used in many hypoelastic--plastic implementations~\citep{SAMBASIVAN2013334,wilkins2013computer,LEE1998149,MAAN2023170,Tyndall1993,TRAN2004469,UDAYKUMAR2003136,SIJOY201585}, the total internal energy is supplied directly to the EOS, so that $e_{\mathrm{eos}}=e=e_{th}+e_{el}$. In the thermal-energy EOS closure, by contrast, the thermal energy is evolved separately and only $e_{th}$ enters the EOS, while the recoverable elastic contribution is retained independently. The distinction between these two EOS closures is central to the analysis below and becomes important when $Y_0/G \not\ll 1$ \citep{Rice1971,simo2006computational,Shashkov2013_cylindrical,MAIRE2013626}. Accordingly, the total specific internal energy is decomposed as
\begin{equation}
	e = e_{th} + e_{el}
	\label{eq:e_split}
\end{equation}
where $e_{th}$ is the thermal specific internal energy and $e_{el}$ is the elastic energy associated with reversible deviatoric work. From~\eqref{eq:dedt_SP}, we define the deviatoric stress specific power
\begin{equation}
	\mathcal{P}_{dev} = \frac{\tensor{S}:\nabla\vec{u}}{\rho} = \frac{\tensor{S}:\tensor{D}}{\rho} = \frac{\tensor{S}:\tensor{\bar{D}}}{\rho}
	\label{eq:P_dev}
\end{equation}
where we used the symmetry and tracelessness of $\tensor{S}$. Using the decomposition $\tensor{\bar{D}} = \tensor{\bar{D}}^{el} + \tensor{D}^{pl}$, we identify the elastic and plastic specific powers~\citep{companion,Shashkov2013_cylindrical,wilkins2013computer,Rice1971,HughesWinget1980,MILLER2001131}
\begin{equation}
	\mathcal{P}_{el} = \frac{\tensor{S}:\tensor{\bar{D}}^{el}}{\rho}, \qquad \mathcal{P}_{pl} = \frac{\tensor{S}:\tensor{D}^{pl}}{\rho} = \frac{S_{eq}\dot{\varepsilon}^{pl}}{\rho}
	\label{eq:powers}
\end{equation}
where
\begin{equation}
	\dot{\varepsilon}^{pl} = \sqrt{\frac{2}{3}\tensor{D}^{pl}:\tensor{D}^{pl}},\qquad 
	\varepsilon^{pl} = \intop_{t_0}^{t_1} \dot{\varepsilon}^{pl} dt
	\label{eq:eps_pl_rate_and}
\end{equation} 
are the equivalent plastic strain rate and the equivalent plastic strain. The thermal energy is evolved through pressure work and plastic dissipation \citep{Rice1971}
\begin{equation}
	\rho\frac{de_{th}}{dt} = \rho\mathcal{P}_{pl} - P\nabla\cdot\vec{u}
	\label{eq:deth_dt}
\end{equation}
and the elastic energy is evolved via 
\begin{equation}
	\rho\frac{de_{el}}{dt} = \tensor{S}:\tensor{\bar{D}}^{el}
	\label{eq:deel_dt}
\end{equation}

\subsection{Equation of state} \label{subsec:eos}

The equation of state provides the pressure as a function of density and the appropriate energy variable,
\begin{equation}
	P = P(e_{\mathrm{eos}},\rho)
	\label{eq:eos_general}
\end{equation}
where $e_{\mathrm{eos}}=e=e_{th}+e_{el}$ in the full-internal-energy EOS closure and $e_{\mathrm{eos}}=e_{th}$ in the thermal-energy EOS closure. The formulation is applicable to any EOS of the form~\eqref{eq:eos_general}. For the numerical experiments in this work we employ two specific equations of state: the Mie--Gr\"uneisen EOS, whose detailed expressions are given in Appendix~\ref{app:MG}, and the ideal-gas EOS,
\begin{equation}
	P = (\gamma - 1)\rho\, e_{\mathrm{eos}}
	\label{eq:ideal_gas}
\end{equation}
where $\gamma$ is the adiabatic exponent.

\section{Analytic Solution for the Piston Problem} \label{sec:analytic}

We now specialize the governing equations of Section~\ref{sec:governing} to the one-dimensional planar piston problem introduced in Section~\ref{sec:problem}. We write the derivation in a form that makes the thermal-energy and full-internal-energy EOS closures easy to compare. Prior analyses for the elastic--plastic piston are given in~\citet{wilkins2013computer}, \citet{UDAYKUMAR2003136}, \citet{MAIRE2013626}, and~\citet{LIEBERMAN2019467,Lieberman2026MultiMat}. The present derivation extends these to include the thermal--elastic energy decomposition and provides a unified treatment of all three wave regimes for a general equation of state. In the thermal-energy EOS closure, the equation of state is supplied with $e_{\mathrm{eos}}=e_{th}$, whereas in the full-internal-energy EOS closure the EOS is supplied with the total specific internal energy $e_{\mathrm{eos}}=e=e_{th}+e_{el}$. Equivalently, every explicit $e_{el}$ correction appearing below is omitted in the full-internal-energy EOS closure.
We distinguish four material states. State~0 denotes the undisturbed material ahead of all waves:
\begin{equation}
\rho_0, P_0=0, S_{x,0}=0, e_{eos,0}=0, e_{el,0}=0, v_{x,0}=0.
\label{eq:state_0}
\end{equation}
State~E is the final state behind the elastic wave in the elastic-only regime:
\begin{equation}
\rho^E, P^E, S_x^E, e^E_{eos}, e_{el}^E, v_x^E=v_{\mathrm{piston}}.
\end{equation}
State~Y is the yield state behind the elastic precursor:
\begin{equation}
\rho^Y, P^Y, S_x^Y, e^Y_{eos}, e_{el}^Y, v_x^Y.
\end{equation}
State~2 is the state behind the plastic wave:
\begin{equation}
\rho_2, P_2, S_{x,2}, e_{eos,2}, e_{el,2}, v_{x,2}=v_{\mathrm{piston}}.
\end{equation}
The elastic precursor propagates at speed $U_e^{E}$ in the elastic-only regime and at speed $U_e^{Y}$ in the two-wave regime. When present, the plastic wave propagates at speed $U_s$. Accordingly, three wave structures are possible: an elastic-only regime $(0\to E)$, a two-wave regime $(0\to Y\to 2)$, and an overdriven single-shock regime in which a single elastoplastic shock connects state~0 directly to state~2 $(0\to 2)$.

Under uniaxial strain, the velocity field has only an axial component $v_x(x,t)$, so the only non-zero strain-rate component is $D_{xx}=\partial v_x/\partial x$. The Jaumann rate~\eqref{eq:jaumann} therefore reduces to
\begin{equation}
\frac{dS_x}{dt} = \frac{4}{3}G\frac{\partial v_x}{\partial x},
\label{eq:dSxdt}
\end{equation}
where $S_x\equiv S_{xx}$ is the axial deviatoric stress. By tracelessness and lateral symmetry,
\begin{equation}
S_y = S_z = -\frac{1}{2}S_x.
\label{eq:Syz}
\end{equation}
Using the continuity relation
\begin{equation}
\frac{1}{\rho}\frac{d\rho}{dt} = -\frac{\partial v_x}{\partial x},
\end{equation}
equation~\eqref{eq:dSxdt} integrates to
\begin{equation}
S_x = \frac{4}{3}G\ln\frac{\rho_0}{\rho}.
\label{eq:Sx_log}
\end{equation}
We next specialize the elastic-energy evolution law~\eqref{eq:deel_dt} to uniaxial strain. In the elastic regime ($\rho\le \rho^Y$), all deformation is elastic, so $\tensor{\bar{D}}^{el}=\tensor{\bar{D}}$, and the elastic specific power becomes
\begin{equation}
\frac{de_{el}}{dt}
= \frac{S_x}{\rho}\frac{\partial v_x}{\partial x}
= -\frac{S_x}{\rho^2}\frac{d\rho}{dt}.
\label{eq:deel_dt_1D}
\end{equation}
Substituting~\eqref{eq:Sx_log} and integrating from $\rho_0$ to $\rho$ gives
\begin{equation}
e_{el}(\rho)
= \int_{\rho_0}^{\rho}\frac{4G}{3\rho'^2}\ln\frac{\rho'}{\rho_0}\,d\rho'.
\label{eq:eel_integral}
\end{equation}
Defining $a = \ln(\rho/\rho_0)$, the integral evaluates to
\begin{equation}
e_{el}(\rho)
= \frac{4G}{3\rho_0}\left[1-(1+a)\exp(-a)\right],
\qquad
a=\ln\frac{\rho}{\rho_0}.
\label{eq:eel_closed}
\end{equation}
Assuming perfect plasticity, once the yield point is reached any further compressive deformation is accommodated plastically. Therefore, in the post-yield regime the plastic part of the deviatoric strain rate equals the total deviatoric strain rate, and under uniaxial strain the plastic strain-rate tensor satisfies
\begin{equation}
D^{pl}_{xx}=\frac{2}{3}\frac{\partial v_x}{\partial x},
\qquad
D^{pl}_{yy}=D^{pl}_{zz}=-\frac{1}{2}D^{pl}_{xx},
\end{equation}
so from \eqref{eq:eps_pl_rate_and} the equivalent plastic strain rate is
\begin{equation}
\dot{\varepsilon}^{pl}
= \frac{2}{3}\frac{1}{\rho}\frac{d\rho}{dt},
\qquad \rho\ge\rho^Y,\;\frac{d\rho}{dt}>0,
\label{eq:eps_pl_dot}
\end{equation}
and $\dot{\varepsilon}^{pl}=0$ otherwise.
Integrating from the yield point gives
\begin{equation}
\varepsilon^{pl}(\rho)=
\begin{cases}
0, & \rho < \rho^Y,\\[6pt]
\dfrac{2}{3}\ln\left(\dfrac{\rho}{\rho^Y}\right), & \rho\ge\rho^Y.
\end{cases}
\label{eq:eps_pl}
\end{equation}

\subsection{Comparison with the state-function elastic energy}

We now compare the work-based elastic energy obtained above with a commonly used state-function form for the elastic energy, see, e.g., \citep{LI2022110675,MAIRE2013626}. In the present paper, the elastic energy is defined by the evolution law Eq.~\eqref{eq:deel_dt} and its uniaxial-strain specialization Eqs.~\eqref{eq:deel_dt_1D}--\eqref{eq:eel_closed}. By contrast, the state-function form is
\begin{equation}
e_{el}^{\mathrm{state}} = \frac{\tensor{S} : \tensor{S}}{4 G \rho} .
\end{equation}
To relate the two definitions, we differentiate the state function with respect to time:
\begin{equation}
\rho \frac{d e_{el}^{\mathrm{state}}}{d t}
=
\frac{1}{2G} \tensor{S} : \frac{d \tensor{S}}{d t}
-
\frac{\tensor{S} : \tensor{S}}{4 \rho G^{2}} \frac{d (\rho G)}{d t} .
\end{equation}
Using the Jaumann relation Eq.~\eqref{eq:jaumann} and the identity
\begin{equation}
	\tensor{S} : (\tensor{S}\tensor{\Omega} - \tensor{\Omega}\tensor{S}) = 0 ,
\end{equation}
we obtain
\begin{equation}
\frac{1}{2G} \tensor{S} : \frac{d \tensor{S}}{d t}
=
\tensor{S} : \tensor{\bar{D}}^{el} ,
\end{equation}
and therefore
\begin{equation}
\rho \frac{d e_{el}^{\mathrm{state}}}{d t}
=
\tensor{S} : \tensor{\bar{D}}^{el}
-
\frac{\tensor{S} : \tensor{S}}{4 \rho G^{2}} \frac{d (\rho G)}{d t} .
\end{equation}
Thus, the state function coincides with the work-based evolution law Eq.~\eqref{eq:deel_dt} only when
\begin{equation}
\frac{d (\rho G)}{d t} = 0 .
\end{equation}
In the present piston problem $G$ is taken constant while $\rho$ varies under compression, so this condition is not satisfied in general. For that reason, the work-based expression Eqs.~\eqref{eq:eel_integral}--\eqref{eq:eel_closed} is the appropriate elastic energy for the present analysis. This point is consistent with the thermodynamic distinction between stored elastic energy and EOS energy discussed in Section~\ref{subsec:energy_split} \citep{Rice1971,MILLER2001131,SAMBASIVAN2013334}.

Under uniaxial strain, using Eq.~\eqref{eq:Syz} together with Eq.~\eqref{eq:Sx_log}, we have
\begin{equation}
\tensor{S} : \tensor{S}
=
S_x^2 + S_y^2 + S_z^2
=
\frac{3}{2} S_x^2
=
\frac{8 G^2}{3} a^2 ,
\qquad
a = \ln \left( \frac{\rho}{\rho_0} \right) ,
\end{equation}
so the state-function elastic energy becomes
\begin{equation}
e_{el}^{\mathrm{state}}(\rho)
=
\frac{2G}{3\rho} a^2
=
\frac{2G}{3\rho_0} a^2 \exp(-a) .
\end{equation}
The work-based elastic energy derived above~\eqref{eq:eel_closed} is
\begin{equation}
e_{el}^{\mathrm{work}}(\rho)
=
\frac{4G}{3\rho_0}
\left[
1 - (1+a)\exp(-a)
\right] .
\end{equation}
Expanding both expressions for small $a$ gives
\begin{equation}
e_{el}^{\mathrm{work}}
=
\frac{2G}{3\rho_0} a^2
-
\frac{4G}{9\rho_0} a^3
+
O(a^4) ,
\end{equation}
and
\begin{equation}
e_{el}^{\mathrm{state}}
=
\frac{2G}{3\rho_0} a^2
-
\frac{2G}{3\rho_0} a^3
+
O(a^4) .
\end{equation}
The two expressions therefore agree through $O(a^2)$ and first differ at $O(a^3)$. The state-function form has the larger negative cubic correction, and therefore underestimates the stored elastic energy relative to the work integral at finite compression. Their exact ratio is
\begin{equation}
\frac{e_{el}^{\mathrm{work}}}{e_{el}^{\mathrm{state}}}
=
\frac{2 \left( \exp(a) - 1 - a \right)}{a^2} .
\end{equation}

This comparison applies along the entire elastic branch $\rho_0 \le \rho \le \rho^Y$, not only at yield. In particular, it affects both the elastic-only final state $E$ and the elastic precursor in the two-wave regime. For weak compression the difference is asymptotically small, which is consistent with the near-agreement of the two closures for small $Y_0/G$. For moderate or large compression, however, the discrepancy becomes appreciable, so the amount of stored elastic energy can materially influence the elastic state and the yield state seen by the EOS.

\subsection{Elastic-only regime}

When the imposed piston velocity is below the yield-state particle velocity,
\begin{equation}
v_{\mathrm{piston}} \le v_x^Y,
\end{equation}
the solution consists of a single elastic wave connecting state~0 to state~E. For a trial elastic-wave speed $U_e^E$, the Rankine--Hugoniot conditions give
\begin{equation}
\rho^E = \rho_0\frac{U_e^E}{U_e^E-v_{\mathrm{piston}}},
\label{eq:rhoE}
\end{equation}
\begin{equation}
P^E = S_x^E + \rho_0 U_e^E v_{\mathrm{piston}},
\end{equation}
\begin{equation}
e^E_{eos}
= \frac{P^E-S_x^E}{2\rho^E\rho_0}\left(\rho^E-\rho_0\right)-e_{el}^E,
\end{equation}
where
\begin{equation}
S_x^E = -\frac{4G}{3}a_E,
\qquad
e_{el}^E = \frac{4G}{3\rho_0}\left[1-(1+a_E)\exp(-a_E)\right],
\qquad
a_E = \ln\left(\frac{\rho^E}{\rho_0}\right).
\end{equation}
The admissible elastic-wave speed is obtained from the scalar residual
\begin{equation}
f_{\mathrm{shock},\,0\to E}(U_e^E)
= P^E(U_e^E)-P_{eos}\left(e_{\mathrm{eos}}^E(U_e^E),\rho^E(U_e^E)\right)=0.
\label{eq:fshock_E}
\end{equation}

\subsection{Two-wave regime}

When the piston velocity is large enough to reach yield but the plastic shock remains slower than the elastic precursor,
\begin{equation}
v_{\mathrm{piston}} > v_x^Y,
\qquad
U_s < U_e^Y,
\end{equation}
the solution has a two-wave structure: an elastic precursor connects state~0 to the yield state~Y, and a slower plastic shock connects state~Y to state~2.
At yield, the von Mises condition~\eqref{eq:von_mises} with $S_y=S_z=-\tfrac{1}{2}S_x$ gives
\begin{equation}
\frac{3}{2}S_x^2 = \frac{2}{3}Y_0^2,
\end{equation}
so the axial deviatoric stress at yield is
\begin{equation}
S_x^Y = -\frac{2}{3}Y_0.
\end{equation}
The yield condition admits both signs. Since $\rho^Y>\rho_0$, Eq.~\eqref{eq:Sx_log} gives $S_x^Y<0$, so we select the compressive solution~\citep{Tyndall1993,UDAYKUMAR2003136,LIEBERMAN2019467}. Combining this with~\eqref{eq:Sx_log} gives the density
\begin{equation}
\rho^Y = \rho_0\exp\left(\frac{Y_0}{2G}\right).
\label{eq:rhoY}
\end{equation}
The corresponding elastic energy is
\begin{equation}
e_{el}^Y = \frac{4G}{3\rho_0}\left[1-(1+a_Y)\exp(-a_Y)\right],
\qquad
a_Y=\frac{Y_0}{2G}.
\end{equation}
The remaining yield-state variables follow from the jump conditions across the elastic precursor. Since $P^Y=P_{eos}(e_{\mathrm{eos}}^Y,\rho^Y)$, the yield-state EOS energy is obtained from the scalar residual
\begin{equation}
f_Y(e_{\mathrm{eos}}^Y)
=
e_{\mathrm{eos}}^Y
-
\left[
\frac{1}{2\rho^Y\rho_0}
\left(P_{eos}(e_{\mathrm{eos}}^Y,\rho^Y)+\frac{2}{3}Y_0\right)
(\rho^Y-\rho_0)
-
e_{el}^Y
\right]
=0.
\label{eq:eY}
\end{equation}
Once $e_{\mathrm{eos}}^Y$ is known, the pressure follows from
\begin{equation}
P^Y=P_{eos}(e_{\mathrm{eos}}^Y,\rho^Y),
\end{equation}
and the elastic-precursor speed is determined via
\begin{equation}
\left(U_e^Y\right)^2
=
\frac{\rho^Y\left(P^Y+\frac{2}{3}Y_0\right)}
{\rho_0(\rho^Y-\rho_0)}.
\label{eq:Ue}
\end{equation}
The particle velocity behind the precursor is then
\begin{equation}
v_x^Y
=
\frac{\rho^Y-\rho_0}{\rho^Y}U_e^Y.
\label{eq:vY}
\end{equation}
In the plastic regime ($\rho>\rho^Y$), the deviatoric stress is clamped at its yield value and the elastic strain no longer evolves, so
\begin{equation}
S_x = -\frac{2}{3}Y_0,
\qquad
e_{el}(\rho)=e_{el}^Y
\quad \text{for } \rho>\rho^Y.
\label{eq:eel_frozen}
\end{equation}
Across the plastic shock connecting state~Y to state~2, the jump conditions give
\begin{equation}
\rho_2
=
\rho^Y\frac{U_s-v_x^Y}{U_s-v_{\mathrm{piston}}},
\label{eq:rho2}
\end{equation}
\begin{equation}
P_2
=
P^Y+\rho^Y(U_s-v_x^Y)(v_{\mathrm{piston}}-v_x^Y),
\label{eq:P2}
\end{equation}
\begin{equation}
e_{eos,2}
=
e_{\mathrm{eos}}^Y
+
\frac{1}{2\rho^Y\rho_2}
\left(P^Y+P_2+\frac{4}{3}Y_0\right)(\rho_2-\rho^Y).
\label{eq:e2}
\end{equation}
The elastic-energy contribution cancels from the jump because $e_{el,2}=e_{el}^Y$. The plastic-shock speed $U_s$ is determined from
\begin{equation}
f_{\mathrm{shock},\,Y\to 2}(U_s)
=
P_2(U_s)-P_{eos}\left(e_{eos,2}(U_s),\rho_2(U_s)\right)=0.
\label{eq:fshock}
\end{equation}

\subsection{Overdriven single-shock regime} \label{subsec:plastic_shock}

If the direct $0\to2$ (from the undisturbed state directly to the final state) direct-shock solution satisfies
\begin{equation}
U_s \ge U_e^Y,
\end{equation}
then the elastic precursor is overdriven and the solution consists of a single elastoplastic shock. In this regime the post-shock deviatoric stress is already at yield,
\begin{equation}
S_{x,2}=-\frac{2}{3}Y_0,
\end{equation}
and the elastic contribution is frozen at the yield value $e_{el}^Y$.
The direct $0\to2$ Rankine--Hugoniot conditions are
\begin{equation}
\rho_2
=
\rho_0\frac{U_s}{U_s-v_{\mathrm{piston}}},
\label{eq:rho2_0to2}
\end{equation}
\begin{equation}
P_2
=
-\frac{2}{3}Y_0+\rho_0 U_s v_{\mathrm{piston}},
\label{eq:P2_0to2}
\end{equation}
\begin{equation}
e_{eos,2}
=
\frac{1}{2\rho_0\rho_2}
\left(P_2+\frac{2}{3}Y_0\right)(\rho_2-\rho_0)
-
e_{el}^Y.
\label{eq:e2_0to2}
\end{equation}
The admissible shock speed is obtained from
\begin{equation}
f_{\mathrm{shock},\,0\to 2}(U_s)
=
P_2(U_s)-P_{eos}\left(e_{eos,2}(U_s),\rho_2(U_s)\right)=0.
\label{eq:fshock_0to2}
\end{equation}

\section{Solver Algorithm} \label{sec:algorithm}

The analytic solution requires solving a sequence of nonlinear scalar residual equations, one for each unknown wave speed, to determine the shock speeds and thermodynamic states in each regime. The inputs are the EOS parameters (here either Mie--Gr\"uneisen parameters $\rho_0$, $C_0$, $s$, $\Gamma_0$ or ideal-gas $\gamma$), the elastoplastic parameters ($G$, $Y_0$), and the piston velocity $v_{\mathrm{piston}}$. Because the residuals may be non-monotone, a robust two-stage strategy is employed: the residual is first evaluated at 600 geometrically spaced sample points spanning the admissible wave-speed interval to identify all sign-change brackets, and each bracket is then refined to machine precision with Brent's method. The complete procedure is summarized in Algorithm~\ref{alg:solver}.

At time $t$, the solution consists of piecewise-constant regions separated by the wave fronts. For a generic field $X \in \{\rho, P, v_x, e, S_x, \sigma_x, \varepsilon^{pl}, e_{el}\}$, the spatial profiles are
\begin{equation}
		X_{E}(x,t) =
		\begin{cases}
			X^E & x < U_e^E\, t \\
			X_0 & x \ge U_e^E\, t
		\end{cases},\quad 
		X_{\text{EP}}(x,t) =
		\begin{cases}
			X_2 & x < U_s\, t \\
			X^Y & U_s\, t \le x \le U_e^Y\, t \\
			X_0 & x > U_e^Y\, t
		\end{cases},\quad
		X_{P}(x,t) =
		\begin{cases}
			X_2 & x < U_s\, t \\
			X_0 & x \ge U_s\, t
		\end{cases}
	\label{eq:spatial_profile}
\end{equation}
where $X_E, X_{EP}$ and $X_P$ denote the field profile for the elastic only, two wave and overdriven single-shock regimes of the solution space respectively. 

\begin{algorithm}[t]
\caption{Elastoplastic piston solver}\label{alg:solver}
\begin{algorithmic}[1]
\Require EOS parameters, $G$, $Y_0$, $e_0$, $v_{\mathrm{piston}}$, $t$, $x$-grid
\State $\rho^Y \gets \rho_0\exp(Y_0/(2G))$ \hfill\eqref{eq:rhoY}
\State Solve Eq.~\eqref{eq:eY} for $e_{\mathrm{eos}}^Y$ and evaluate $P^Y$~\eqref{eq:eos_general}
\State $U_e^Y \gets \sqrt{-\rho^Y(P^Y + \tfrac{2}{3}Y_0)/[\rho_0(\rho_0-\rho^Y)]}$ \hfill\eqref{eq:Ue}
\State $v_x^Y \gets (\rho^Y-\rho_0)U_e^Y/\rho^Y$ \hfill\eqref{eq:vY}
\If{$v_{\mathrm{piston}} \le v_x^Y$}
	\State \textbf{Elastic regime}: solve Eqs.~\eqref{eq:rhoE}--\eqref{eq:fshock_E} for $U_e^E$ and evaluate $\rho^E$, $P^E$, $e_{\mathrm{eos}}^E$
\Else
	\State Solve Eqs.~\eqref{eq:rho2_0to2}--\eqref{eq:fshock_0to2} for $U_{s}$
	\If{$U_{s} \ge U_e^Y$}
		\State \textbf{Overdriven single-shock regime}: evaluate $\rho_2$, $P_2$, $e_{eos,2}$~\eqref{eq:rho2_0to2}--\eqref{eq:e2_0to2}
	\Else
		\State \textbf{Two-wave regime}: solve Eqs.~\eqref{eq:rho2}--\eqref{eq:fshock} for $U_s$ and evaluate $\rho_2$, $P_2$, $e_{eos,2}$~\eqref{eq:rho2}--\eqref{eq:e2}
	\EndIf
\EndIf
\State Construct piecewise spatial profile~\eqref{eq:spatial_profile} at time $t$
\end{algorithmic}
\end{algorithm}

\section{Results} \label{sec:results}

\begin{figure}[pos=htbp]
	\centering
	\subfloat[Mie--Gr\"uneisen EOS.]{
		\includegraphics[width=0.48\textwidth]{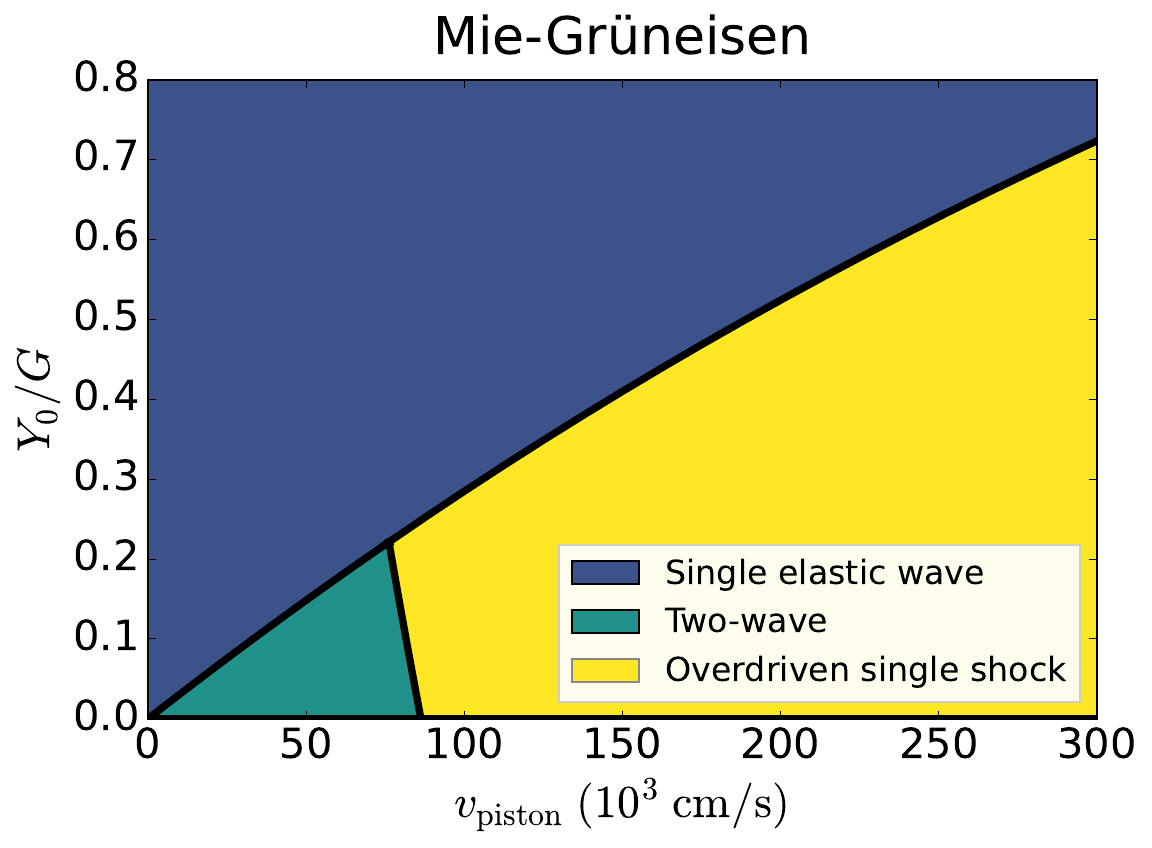}
	}\hfill
	\subfloat[Ideal-gas EOS.]{
		\includegraphics[width=0.48\textwidth]{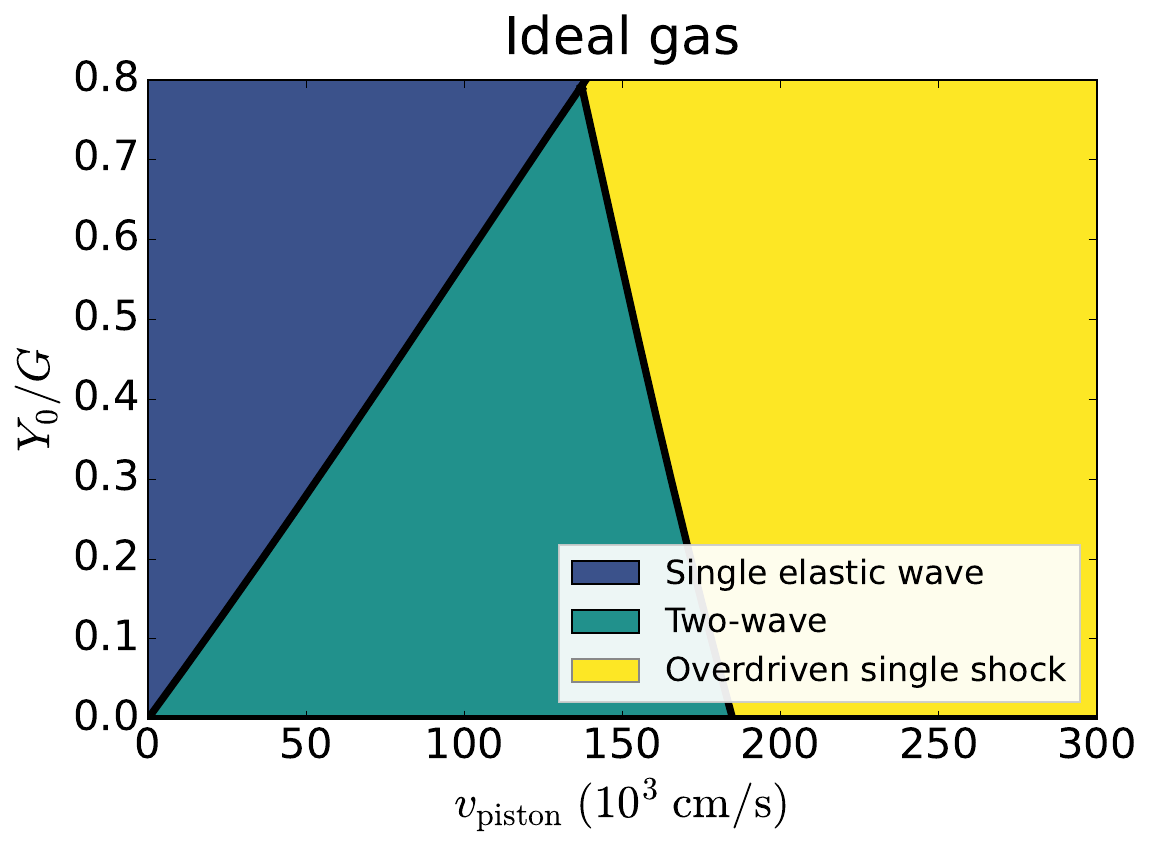}
	}
	\caption{Regime maps on the $(Y_0/G,\,v_{\mathrm{piston}})$ plane for the thermal-energy EOS closure ($e_{\mathrm{eos}}=e_{th}$). Colors indicate: single elastic wave (blue), two-wave (teal), and overdriven single shock (yellow). The regime maps for the full-internal-energy EOS closure ($e_{\mathrm{eos}}=e=e_{th}+e_{el}$) are qualitatively similar and therefore not shown.}
	\label{fig:regime_combined}
\end{figure}

\begin{figure}[pos=htbp]
	\centering
	\subfloat[Mie--Gr\"uneisen EOS.]{
		\includegraphics[width=0.48\textwidth]{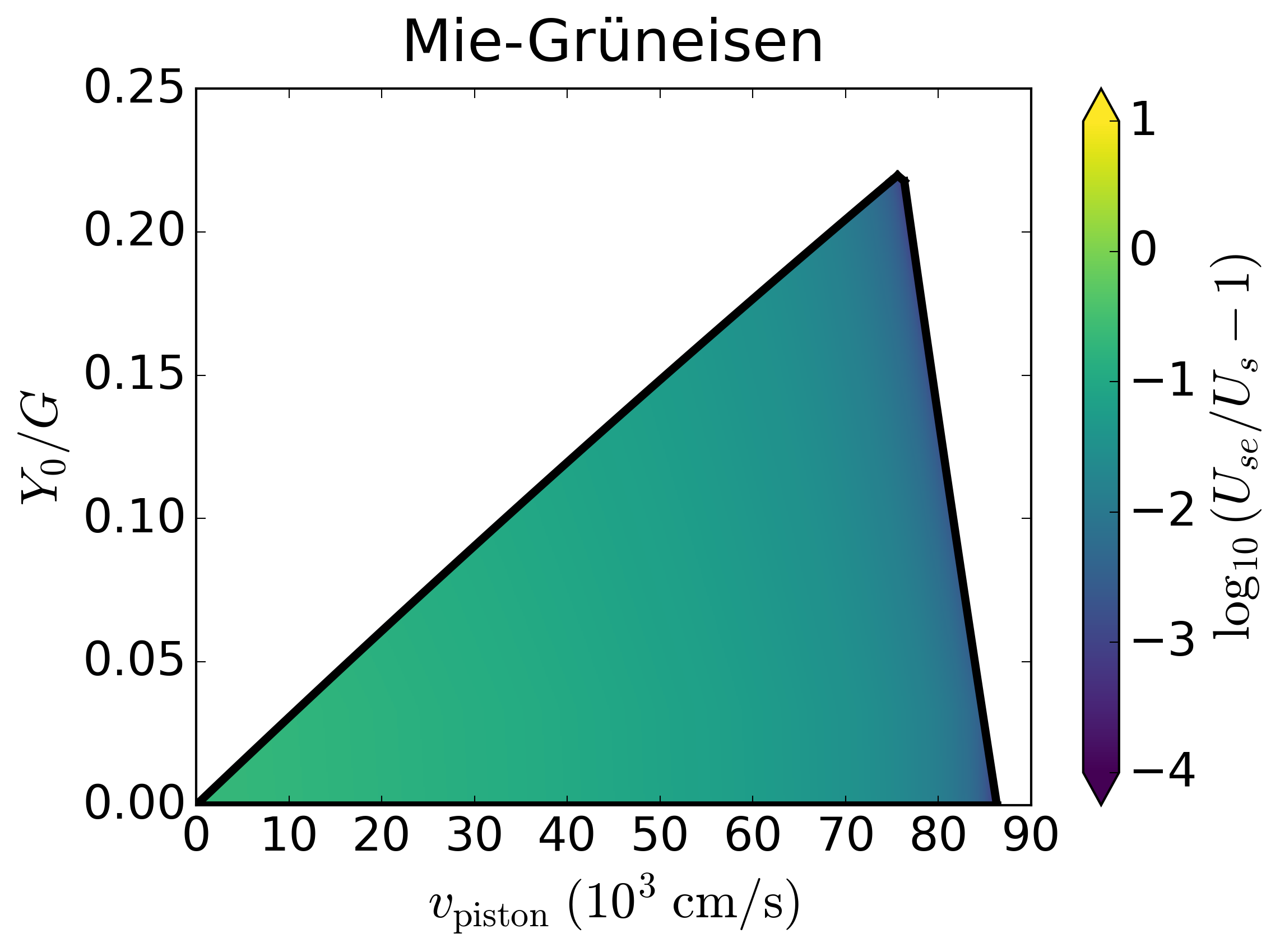}
	}\hfill
	\subfloat[Ideal-gas EOS.]{
		\includegraphics[width=0.48\textwidth]{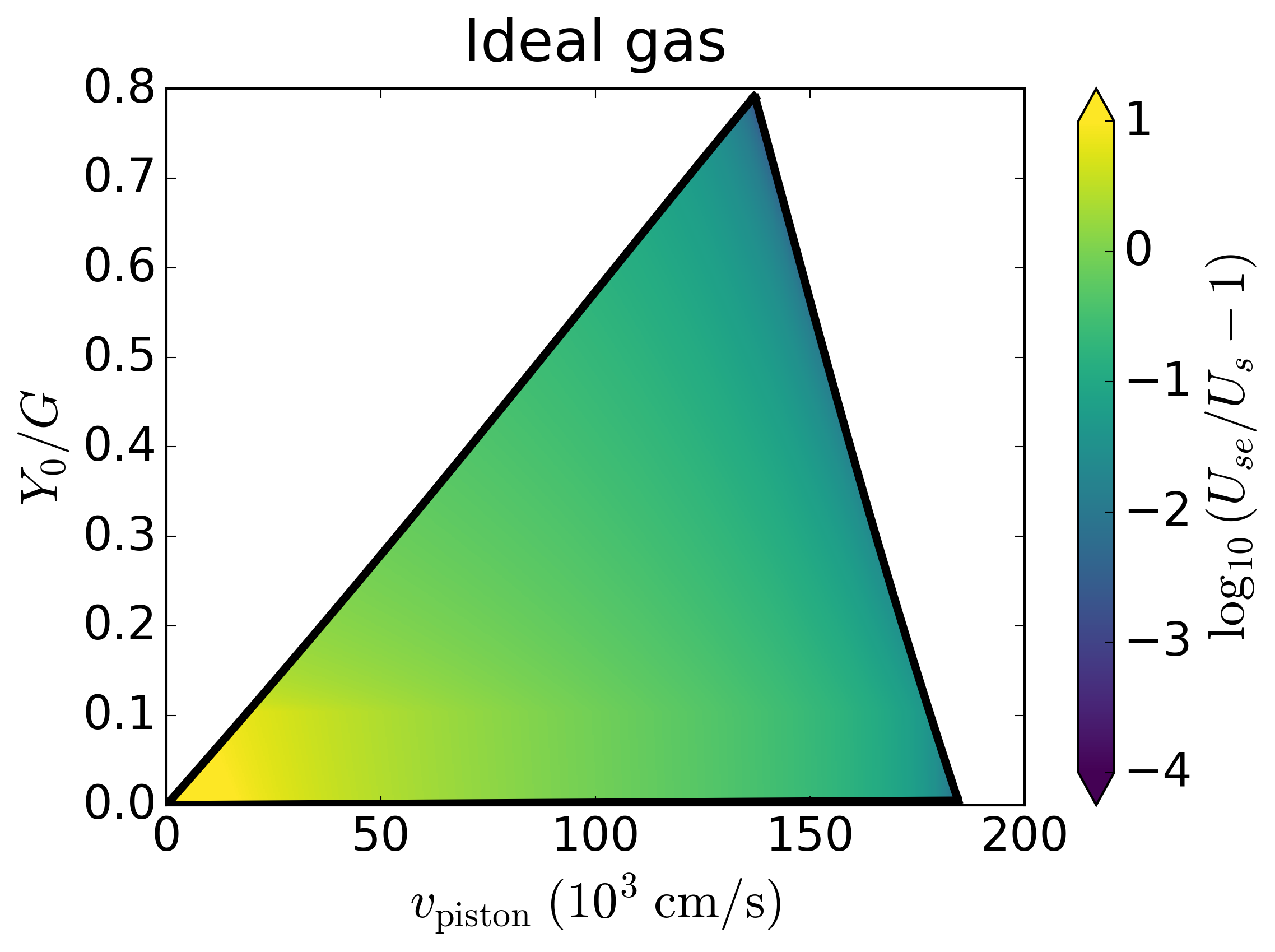}
	}
	\caption{Wave speed ratio $\log_{10}(U_e/U_s - 1)$ across the physical two-wave region for the thermal-energy EOS closure ($e_{\mathrm{eos}}=e_{th}$). The maps for the full-internal-energy EOS closure ($e_{\mathrm{eos}}=e=e_{th}+e_{el}$) are qualitatively similar and therefore not shown.}
	\label{fig:ratio_panel}
\end{figure}

Figure~\ref{fig:regime_combined} presents the regime maps on the $(Y_0/G,\,v_{\mathrm{piston}})$ plane for the thermal-energy EOS closure ($e_{\mathrm{eos}}=e_{th}$) under both the Mie--Gr\"uneisen (left) and ideal-gas (right) equations of state. Both maps use the aluminum EOS and shear modulus parameters from Table~\ref{tab:materials}, with $Y_0/G$ and $v_{\mathrm{piston}}$ varied over the indicated ranges, for the ideal-gas panel $\gamma = 3$.
Within the physical two-wave region, we compute the fractional speed excess of the elastic precursor over the plastic shock,
\begin{equation}
	\log_{10}\!\left(\frac{U_e}{U_s} - 1\right)
	\label{eq:ratio}
\end{equation}
Figure~\ref{fig:ratio_panel} presents this quantity for the thermal-energy EOS closure ($e_{\mathrm{eos}}=e_{th}$) under both the Mie--Gr\"uneisen and ideal-gas equations of state.

\subsection{Numerical Results} \label{subsec:numerical_scheme}

All simulations (Table \ref{tab:test_summary}) are performed using the compatible staggered-grid Lagrangian hydrodynamics scheme described in~\citep{companion}. The scheme uses a staggered placement of variables with compatible energy discretization~\citep{CARAMANA1998227,CARAMANA1998174,Burton1994}. In all simulations we use the Kuropatenko artificial viscosity~\citep{KuropatenkoAF,CampbellShashkov2001,CARAMANA199870} (see Appendix~\ref{app:viscosity}), in all cases the viscosity coefficients $c_1$ and $c_2$ are set to $c_1 = 0.5$, $c_2 = 1.0$ (see Eq.~\eqref{eq:q_kur}). Analytic solutions are computed for both EOS closures: the thermal-energy EOS closure ($e_{\mathrm{eos}}=e_{th}$) and the full-internal-energy EOS closure ($e_{\mathrm{eos}}=e=e_{th}+e_{el}$). The full-internal-energy simulation and analytic curves are shown only when the two EOS closures are visually distinguishable. Each figure includes vertical dashed lines indicating the elastic precursor, plastic shock, and piston locations. Table~\ref{tab:materials} lists the material parameters used in all test cases. The synthetic materials are used as controlled stress-test configurations designed to span moderate to large $Y_0/G$ values and thereby expose the regime in which the two EOS closures depart most strongly from one another. They are not intended to represent any specific real material. Their parameters are chosen so that the difference between the two EOS closures is large enough to be clearly visible in the plots.

\begin{table}[!htbp]
\centering
\caption{Material parameters for all test cases. MG denotes Mie--Gr\"uneisen and IG denotes ideal-gas EOS. Aluminum~\citep{Shashkov2013_planar} and copper~\citep{SAMBASIVAN2013334} use published values, MG~Material~I, MG~Material~II, and IG~Material are synthetic configurations. All quantities in this paper are given in CGS units.$^{a}$}
\label{tab:materials}
\begin{tabular}{llccccc}
\toprule
Parameter & Units & Al & Cu & MG-I & MG-II & IG \\
\midrule
EOS type & --- & MG & MG & MG & MG & IG \\
$\rho_0$ & g/cm$^3$ & 2.79 & 8.93 & 4.0 & 4.0 & 2.0 \\
$C_0$ & cm/s & $5.33\times10^{5}$ & $3.94\times10^{5}$ & $7.5\times10^{4}$ & $7.5\times10^{4}$ & --- \\
$s$ & --- & 1.34 & 1.49 & 1.3 & 1.3 & --- \\
$\Gamma_0$ & --- & 2.0 & 2.0 & 2.0 & 2.0 & --- \\
$\gamma$ & --- & --- & --- & --- & --- & 4 \\
$G$ & dyn/cm$^2$ & $2.86\times10^{11}$ & $4.5\times10^{11}$ & $2\times10^{11}$ & $2\times10^{11}$ & $1\times10^{8}$ \\
$Y_0$ & dyn/cm$^2$ & $2.6\times10^{9}$ & $9.0\times10^{8}$ & $1.6\times10^{11}$ & $1\times10^{11}$ & $3\times10^{7}$ \\
$Y_0/G$ & --- & 0.009 & 0.002 & 0.8 & 0.5 & 0.3 \\
\bottomrule
\end{tabular}

\smallskip
\begin{minipage}{\linewidth}
\footnotesize
$^{a}$\,The conversion factors to SI units are $1~\mathrm{g/cm^3}=10^{3}~\mathrm{kg/m^3}$, $1~\mathrm{cm/s}=10^{-2}~\mathrm{m/s}$, $1~\mathrm{dyn/cm^2}=0.1~\mathrm{Pa}$, and $1~\mathrm{erg/g}=10^{-4}~\mathrm{J/kg}$.
\end{minipage}
\end{table}

\begin{table}[!htbp]
\centering
\caption{Summary of test cases. All tests use domain length $L=2~\mathrm{cm}$ and $N=1000$ cells.}
\label{tab:test_summary}
\footnotesize
\setlength{\tabcolsep}{4pt}
\begin{tabular}{@{}clllccc@{}}
\toprule
Test & Material & EOS & Regime & $Y_0/G$ & $v_{\mathrm{piston}}$ (cm/s) & $t_{\mathrm{end}}$ (s) \\
\midrule
1 & Al          & MG & Two-wave        & 0.009 & 5\,000     & $2\times10^{-6}$   \\
2 & Cu          & MG & Two-wave        & 0.002 & 2\,000     & $2\times10^{-6}$   \\
3 & MG-I        & MG & Elastic         & 0.8   & 80\,000    & $4\times10^{-6}$   \\
4 & MG-II       & MG & Two-wave        & 0.5   & 90\,000    & $4\times10^{-6}$   \\
5 & MG-II       & MG & Overdriven      & 0.5   & 500\,000   & $1.5\times10^{-6}$ \\
6 & IG          & IG & Elastic         & 0.3   & 1\,100     & $1.2\times10^{-4}$ \\
7 & IG          & IG & Two-wave        & 0.3   & 2\,000     & $10^{-4}$          \\
8 & IG          & IG & Overdriven      & 0.3   & 10\,000    & $5\times10^{-5}$   \\
\bottomrule
\end{tabular}
\end{table}

\subsubsection{Test~1: Aluminum (Mie--Gr\"uneisen, two-wave)} \label{subsec:aluminum}

\begin{figure}[pos=htbp]
	\centering
	\subfloat[Density.]{
		\includegraphics[width=0.48\textwidth]{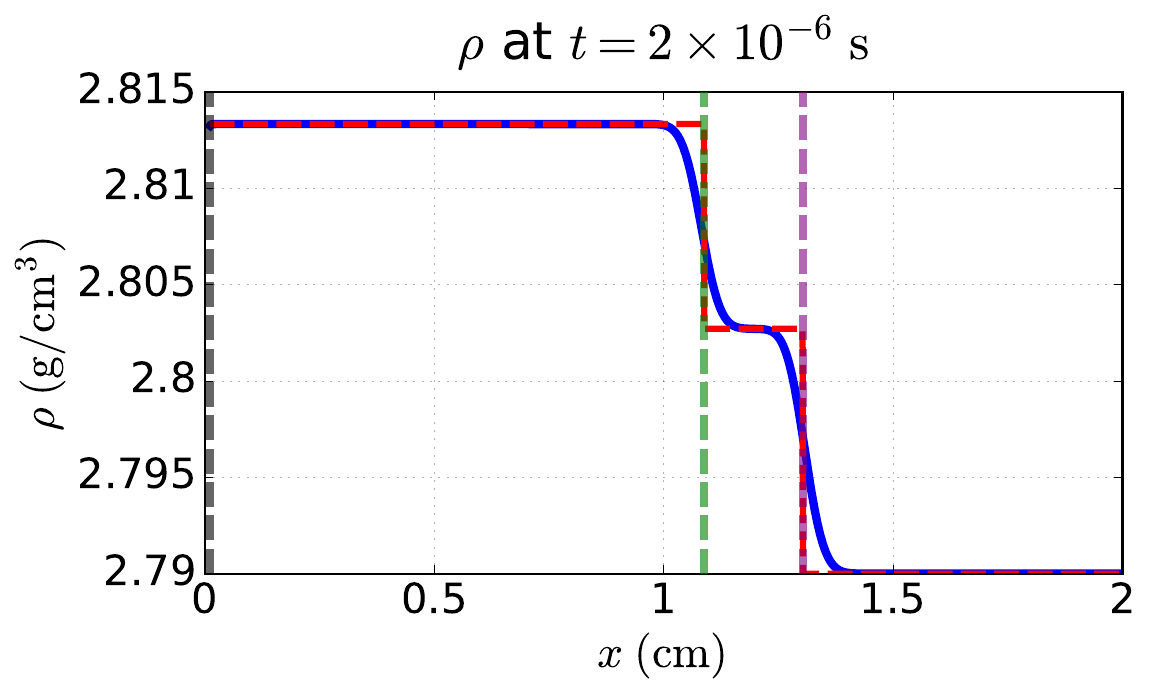}
	}\hfill
	\subfloat[Velocity.]{
		\includegraphics[width=0.48\textwidth]{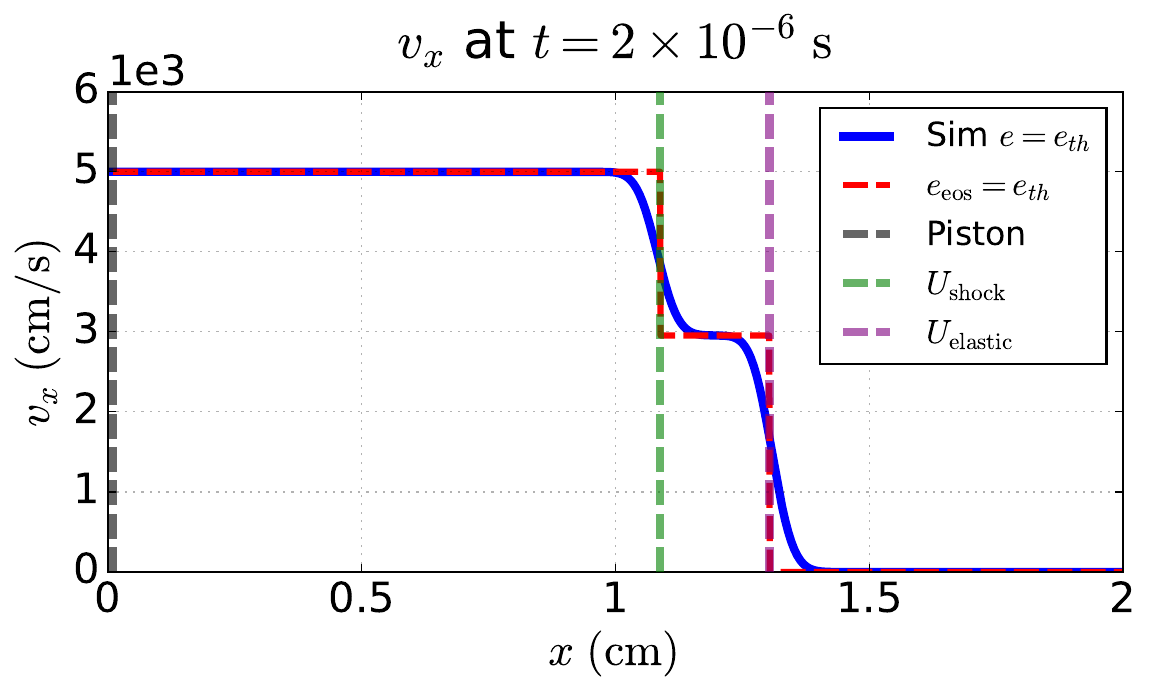}
	}

	\subfloat[Axial stress.]{
		\includegraphics[width=0.48\textwidth]{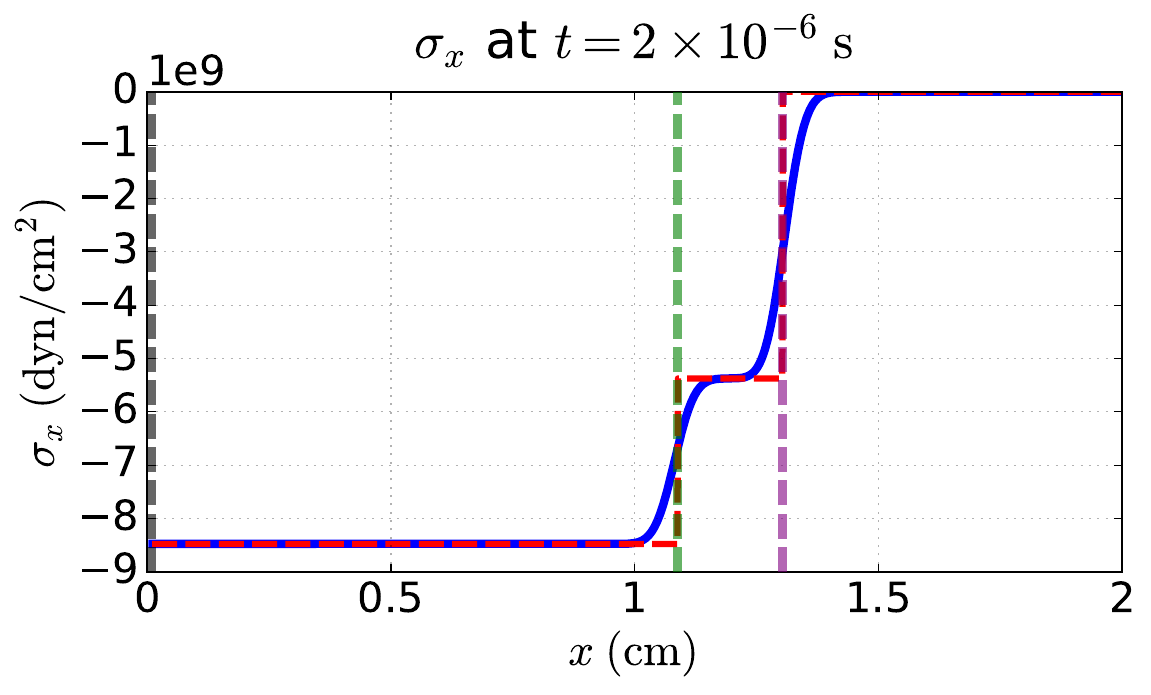}
	}\hfill
	\subfloat[Equivalent plastic strain.]{
		\includegraphics[width=0.48\textwidth]{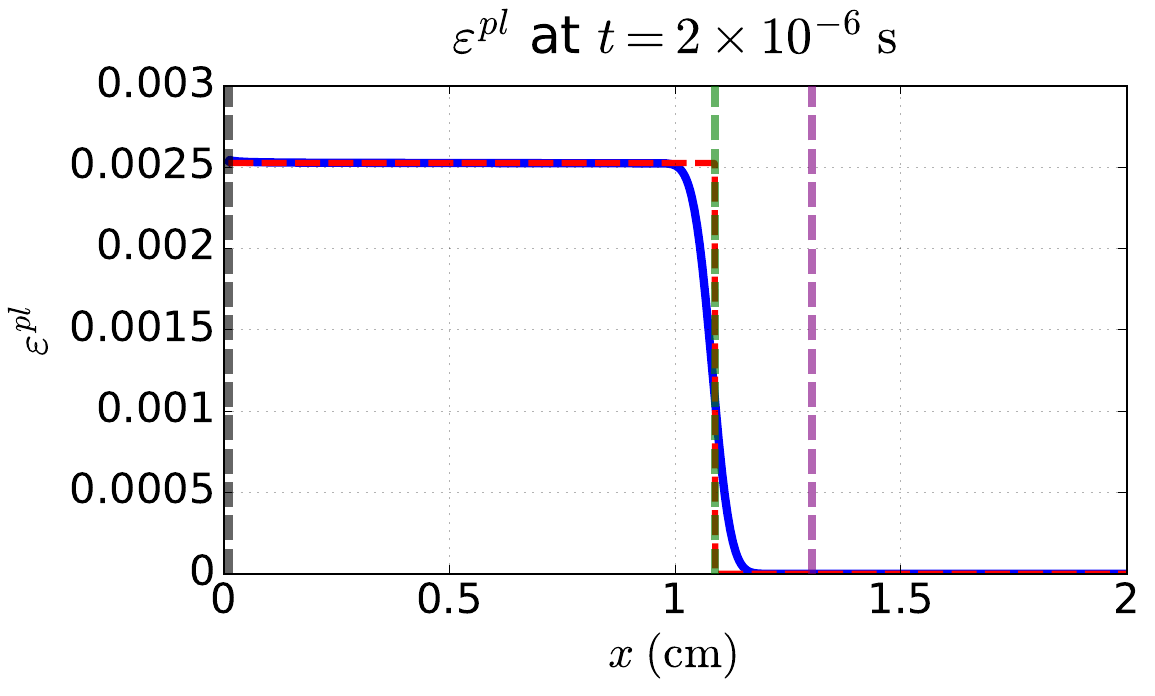}
	}
	\caption{Test~1: Aluminum (Table~\ref{tab:materials}, two-wave) at $t = 2\times10^{-6}~\mathrm{s}$. Analytic profiles are given in Table~\ref{tab:al_profile}.}
	\label{fig:al_combined}
\end{figure}

Aluminum~\citep{Shashkov2013_planar} (Table~\ref{tab:materials}). Artificial viscosity parameters: $c_1 = 0.5$, $c_2 = 1.0$. Piston velocity $v_{\mathrm{piston}} = 5000~\mathrm{cm/s}$, domain length $L=2~\mathrm{cm}$, $N=1000$ cells, $t_{\mathrm{end}} = 2\times10^{-6}~\mathrm{s}$. Figure~\ref{fig:al_combined} compares the simulated and analytic profiles, for these parameters we are in the two-wave regime with $U_e^Y/U_s \approx 1.198$. Table~\ref{tab:al_values} lists the solved values.
\begin{table}[!htbp]
\centering
\caption{Test~1: Computed wave speeds and thermodynamic states for aluminum (Table~\ref{tab:materials}) under both EOS closures: thermal-energy ($e_{\mathrm{eos}}=e_{th}$) and full-internal-energy ($e_{\mathrm{eos}}=e=e_{th}+e_{el}$).}
\label{tab:al_values}
\begin{tabular}{llccr}
\toprule
& & \makecell{Thermal-energy \\ EOS closure} & \makecell{Full-internal-energy \\ EOS closure} & \\
Quantity & Units & $e_{\mathrm{eos}} = e_{th}$ & $e_{\mathrm{eos}} = e_{th} + e_{el}$ & Rel.\ diff.\ (\%) \\
\midrule
$U_e^Y$ & cm/s & $6.51585\times10^{5}$ & $6.52066\times10^{5}$ & 0.0737 \\
$\rho^Y$ & g/cm$^3$ & \multicolumn{2}{c}{2.80271} & --- \\
$P^Y$ & dyn/cm$^2$ & $3.63869\times10^{9}$ & $3.64661\times10^{9}$ & 0.217 \\
$v_x^Y$ & cm/s & 2955.03 & 2957.21 & 0.0737 \\
$e_{\mathrm{eos}}^Y$ & erg/g & $2.95841\times10^{6}$ & $4.37255\times10^{6}$ & 32.3 \\
$U_s$ & cm/s & $5.43892\times10^{5}$ & $5.43900\times10^{5}$ & $1.31\times10^{-3}$ \\
$\rho_2$ & g/cm$^3$ & 2.81335 & 2.81333 & $4.08\times10^{-4}$ \\
$P_2$ & dyn/cm$^2$ & $6.73905\times10^{9}$ & $6.74370\times10^{9}$ & 0.0690 \\
$e_{eos,2}$ & erg/g & $1.22954\times10^{7}$ & $1.37079\times10^{7}$ & 10.3 \\
$\varepsilon_{pl,2}$ & --- & $2.52505\times10^{-3}$ & $2.52233\times10^{-3}$ & 0.108 \\
$e_{el}^Y, e_{el,2}$ & erg/g & \multicolumn{2}{c}{$1.40770\times10^{6}$} & --- \\
\bottomrule
\end{tabular}
\end{table}
Table~\ref{tab:al_profile} lists the piecewise profiles under both EOS closures, specializing~\eqref{eq:spatial_profile} with the values from Table~\ref{tab:al_values}.

\begin{table}[!htbp]
\centering
\caption{Test~1: Piecewise profiles for aluminum under both EOS closures.}
\label{tab:al_profile}
\scriptsize
\begin{tabular}{@{}cl@{}}
\toprule
$e_{\mathrm{eos}}$ & Profiles \\
\midrule
\makecell{Thermal-energy \\ EOS closure \\ $e_{\mathrm{eos}}=e_{th}$} & $\begin{array}[t]{r@{\;=\;}l@{\quad}r@{\;=\;}l}
		\rho(x,t)
		& \begin{cases}
			2.81335 & x < 5.43892\times10^{5}\,t \\[4pt]
			2.80271 & \text{else} \\[4pt]
			2.79 & x \ge 6.51585\times10^{5}\,t
		\end{cases}
		&
		v_x(x,t)
		& \begin{cases}
			5000 & x < 5.43892\times10^{5}\,t \\[4pt]
			2955.03 & \text{else} \\[4pt]
			0 & x \ge 6.51585\times10^{5}\,t
		\end{cases}
		\\[20pt]
		\sigma_x(x,t)
		& \begin{cases}
			-8.47238\times10^{9} & x < 5.43892\times10^{5}\,t \\[4pt]
			-5.37202\times10^{9} & \text{else} \\[4pt]
			0 & x \ge 6.51585\times10^{5}\,t
		\end{cases}
		&
		\varepsilon^{pl}(x,t)
		& \begin{cases}
			0.00252505 & x < 5.43892\times10^{5}\,t \\[4pt]
			0 & x \ge 5.43892\times10^{5}\,t
		\end{cases}
	\end{array}$ \\[12pt]
\midrule
\makecell{Full-internal-energy \\ EOS closure \\ $e_{\mathrm{eos}}=e_{th}\!+\!e_{el}$} & $\begin{array}[t]{r@{\;=\;}l@{\quad}r@{\;=\;}l}
		\rho(x,t)
		& \begin{cases}
			2.81333 & x < 5.43900\times10^{5}\,t \\[4pt]
			2.80271 & \text{else} \\[4pt]
			2.79 & x \ge 6.52066\times10^{5}\,t
		\end{cases}
		&
		v_x(x,t)
		& \begin{cases}
			5000 & x < 5.43900\times10^{5}\,t \\[4pt]
			2957.21 & \text{else} \\[4pt]
			0 & x \ge 6.52066\times10^{5}\,t
		\end{cases}
		\\[20pt]
		\sigma_x(x,t)
		& \begin{cases}
			-8.47703\times10^{9} & x < 5.43900\times10^{5}\,t \\[4pt]
			-5.37995\times10^{9} & \text{else} \\[4pt]
			0 & x \ge 6.52066\times10^{5}\,t
		\end{cases}
		&
		\varepsilon^{pl}(x,t)
		& \begin{cases}
			0.00252233 & x < 5.43900\times10^{5}\,t \\[4pt]
			0 & x \ge 5.43900\times10^{5}\,t
		\end{cases}
	\end{array}$ \\
\bottomrule
\end{tabular}
\end{table}

\subsubsection{Test~2: Copper (Mie--Gr\"uneisen, two-wave)} \label{subsec:copper}

\begin{figure}[pos=htbp]
	\centering
	\subfloat[Density.]{
		\includegraphics[width=0.48\textwidth]{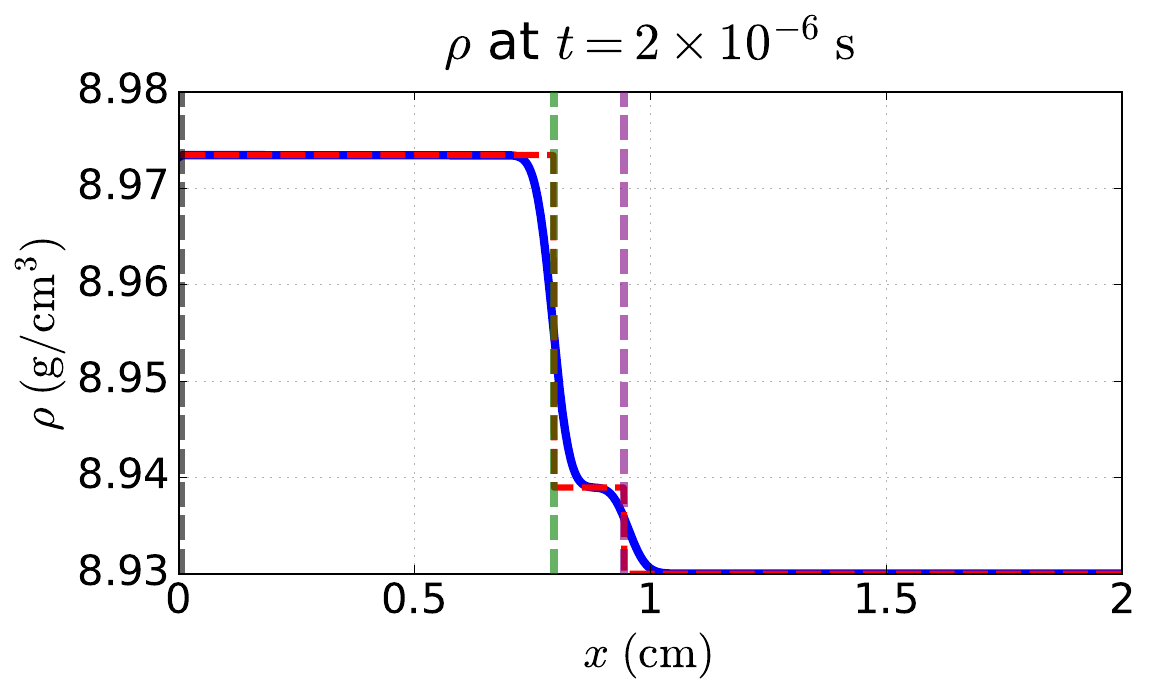}
	}\hfill
	\subfloat[Velocity.]{
		\includegraphics[width=0.48\textwidth]{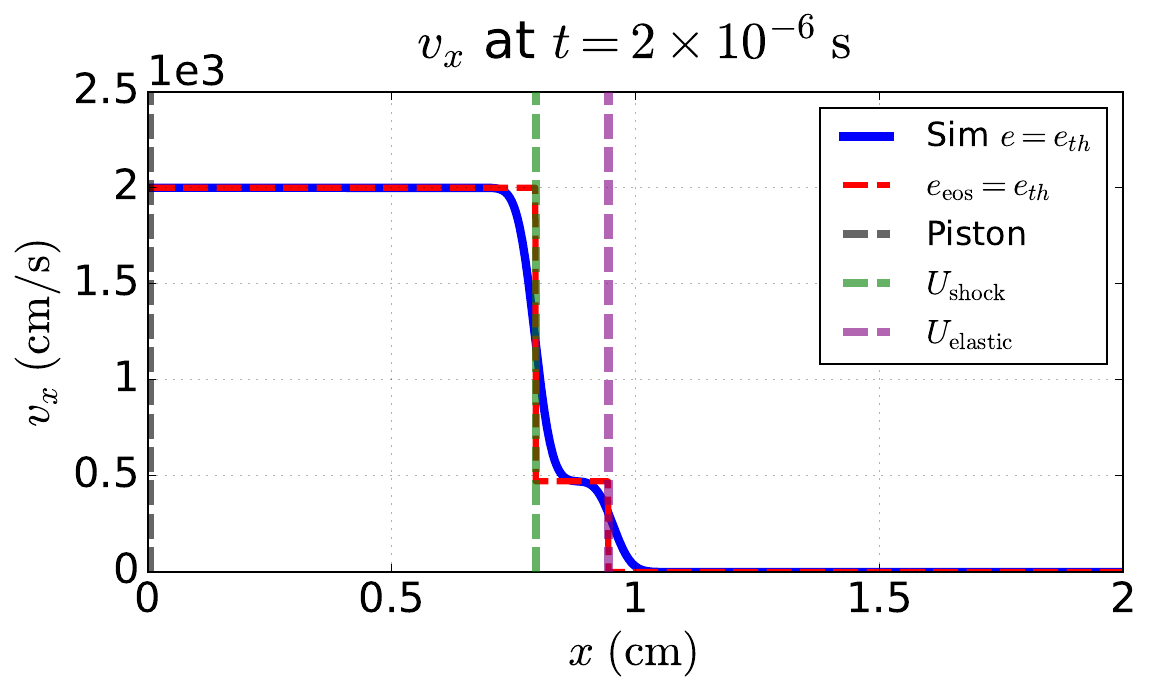}
	}

	\subfloat[Axial stress.]{
		\includegraphics[width=0.48\textwidth]{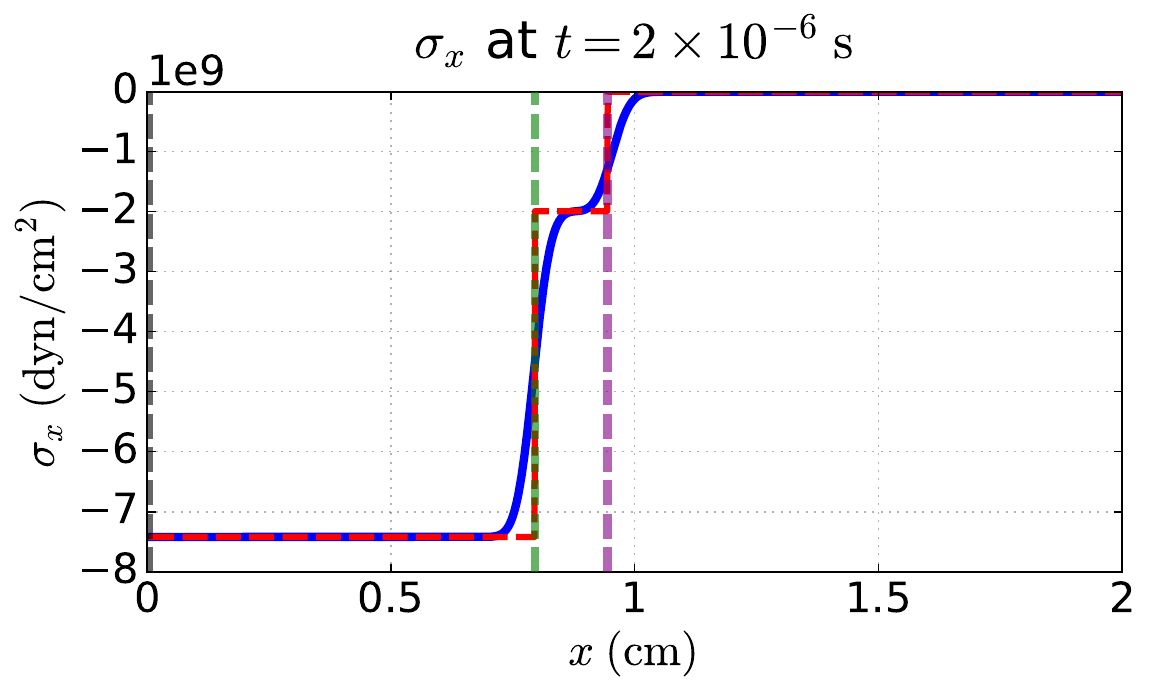}
	}\hfill
	\subfloat[Equivalent plastic strain.]{
		\includegraphics[width=0.48\textwidth]{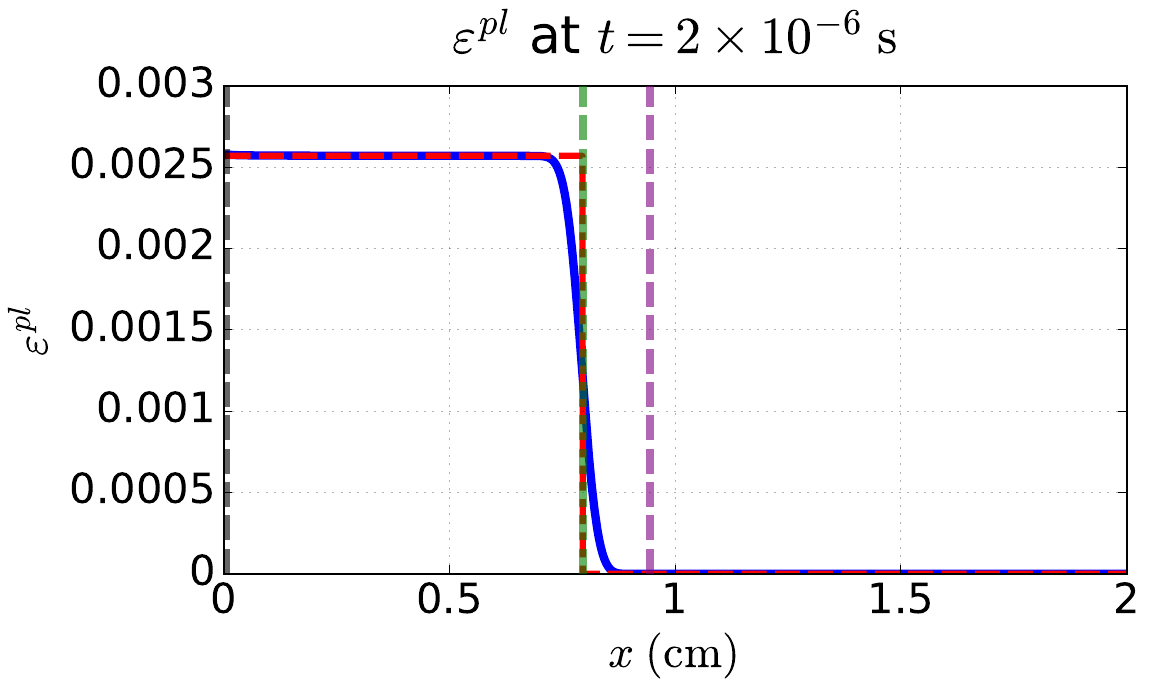}
	}
	\caption{Test~2: Copper (Table~\ref{tab:materials}, two-wave) at $t = 2\times10^{-6}~\mathrm{s}$. Analytic profiles are given in Table~\ref{tab:cu_profile}.}
	\label{fig:cu_combined}
\end{figure}

Copper~\citep{SAMBASIVAN2013334} (Table~\ref{tab:materials}). Artificial viscosity parameters: $c_1 = 0.5$, $c_2 = 1.0$. Piston velocity $v_{\mathrm{piston}} = 2000~\mathrm{cm/s}$, domain length $L=2~\mathrm{cm}$, $N=1000$ cells, $t_{\mathrm{end}} = 2\times10^{-6}~\mathrm{s}$. Figure~\ref{fig:cu_combined} compares the simulated and analytic profiles, for these parameters we are in the two-wave regime with $U_e^Y/U_s \approx 1.187$. Table~\ref{tab:cu_values} lists the solved values.
\begin{table}[!htbp]
\centering
\caption{Test~2: Computed wave speeds and thermodynamic states for copper (Table~\ref{tab:materials}) under both EOS closures: thermal-energy ($e_{\mathrm{eos}}=e_{th}$) and full-internal-energy ($e_{\mathrm{eos}}=e=e_{th}+e_{el}$).}
\label{tab:cu_values}
\begin{tabular}{llccr}
\toprule
& & \makecell{Thermal-energy \\ EOS closure} & \makecell{Full-internal-energy \\ EOS closure} & \\
Quantity & Units & $e_{\mathrm{eos}} = e_{th}$ & $e_{\mathrm{eos}} = e_{th} + e_{el}$ & Rel.\ diff.\ (\%) \\
\midrule
$U_e^Y$ & cm/s & $4.72146\times10^{5}$ & $4.72218\times10^{5}$ & 0.0151 \\
$\rho^Y$ & g/cm$^3$ & \multicolumn{2}{c}{8.93893} & --- \\
$P^Y$ & dyn/cm$^2$ & $1.38970\times10^{9}$ & $1.39030\times10^{9}$ & 0.0432 \\
$v_x^Y$ & cm/s & 471.910 & 471.982 & 0.0151 \\
$e_{\mathrm{eos}}^Y$ & erg/g & $7.77775\times10^{4}$ & $1.11383\times10^{5}$ & 30.2 \\
$U_s$ & cm/s & $3.97695\times10^{5}$ & $3.97696\times10^{5}$ & $5.52\times10^{-5}$ \\
$\rho_2$ & g/cm$^3$ & 8.97345 & 8.97345 & $1.81\times10^{-5}$ \\
$P_2$ & dyn/cm$^2$ & $6.81557\times10^{9}$ & $6.81592\times10^{9}$ & $5.13\times10^{-3}$ \\
$e_{eos,2}$ & erg/g & $2.10159\times10^{6}$ & $2.13530\times10^{6}$ & 1.58 \\
$\varepsilon_{pl,2}$ & --- & $2.56956\times10^{-3}$ & $2.56944\times10^{-3}$ & $4.71\times10^{-3}$ \\
$e_{el}^Y, e_{el,2}$ & erg/g & \multicolumn{2}{c}{$3.35722\times10^{4}$} & --- \\
\bottomrule
\end{tabular}
\end{table}
Table~\ref{tab:cu_profile} lists the piecewise profiles under both EOS closures, specializing~\eqref{eq:spatial_profile} with the values from Table~\ref{tab:cu_values}.

\begin{table}[!htbp]
\centering
\caption{Test~2: Piecewise profiles for copper under both EOS closures.}
\label{tab:cu_profile}
\scriptsize
\begin{tabular}{@{}cl@{}}
\toprule
$e_{\mathrm{eos}}$ & Profiles \\
\midrule
\makecell{Thermal-energy \\ EOS closure \\ $e_{\mathrm{eos}}=e_{th}$} & $\begin{array}[t]{r@{\;=\;}l@{\quad}r@{\;=\;}l}
		\rho(x,t)
		& \begin{cases}
			8.97345 & x < 3.97695\times10^{5}\,t \\[4pt]
			8.93893 & \text{else} \\[4pt]
			8.93 & x \ge 4.72146\times10^{5}\,t
		\end{cases}
		&
		v_x(x,t)
		& \begin{cases}
			2000 & x < 3.97695\times10^{5}\,t \\[4pt]
			471.910 & \text{else} \\[4pt]
			0 & x \ge 4.72146\times10^{5}\,t
		\end{cases}
		\\[20pt]
		\sigma_x(x,t)
		& \begin{cases}
			-7.41557\times10^{9} & x < 3.97695\times10^{5}\,t \\[4pt]
			-1.98970\times10^{9} & \text{else} \\[4pt]
			0 & x \ge 4.72146\times10^{5}\,t
		\end{cases}
		&
		\varepsilon^{pl}(x,t)
		& \begin{cases}
			0.00256956 & x < 3.97695\times10^{5}\,t \\[4pt]
			0 & x \ge 3.97695\times10^{5}\,t
		\end{cases}
	\end{array}$ \\[12pt]
\midrule
\makecell{Full-internal-energy \\ EOS closure \\ $e_{\mathrm{eos}}=e_{th}\!+\!e_{el}$} & $\begin{array}[t]{r@{\;=\;}l@{\quad}r@{\;=\;}l}
		\rho(x,t)
		& \begin{cases}
			8.97345 & x < 3.97696\times10^{5}\,t \\[4pt]
			8.93893 & \text{else} \\[4pt]
			8.93 & x \ge 4.72218\times10^{5}\,t
		\end{cases}
		&
		v_x(x,t)
		& \begin{cases}
			2000 & x < 3.97696\times10^{5}\,t \\[4pt]
			471.982 & \text{else} \\[4pt]
			0 & x \ge 4.72218\times10^{5}\,t
		\end{cases}
		\\[20pt]
		\sigma_x(x,t)
		& \begin{cases}
			-7.41592\times10^{9} & x < 3.97696\times10^{5}\,t \\[4pt]
			-1.99030\times10^{9} & \text{else} \\[4pt]
			0 & x \ge 4.72218\times10^{5}\,t
		\end{cases}
		&
		\varepsilon^{pl}(x,t)
		& \begin{cases}
			0.00256944 & x < 3.97696\times10^{5}\,t \\[4pt]
			0 & x \ge 3.97696\times10^{5}\,t
		\end{cases}
	\end{array}$ \\
\bottomrule
\end{tabular}
\end{table}

\subsubsection{Test~3: Mie--Gr\"uneisen~I -- elastic regime} \label{subsec:mg_elastic}

\begin{figure}[pos=htbp]
	\centering
	\subfloat[Density.]{
		\includegraphics[width=0.48\textwidth]{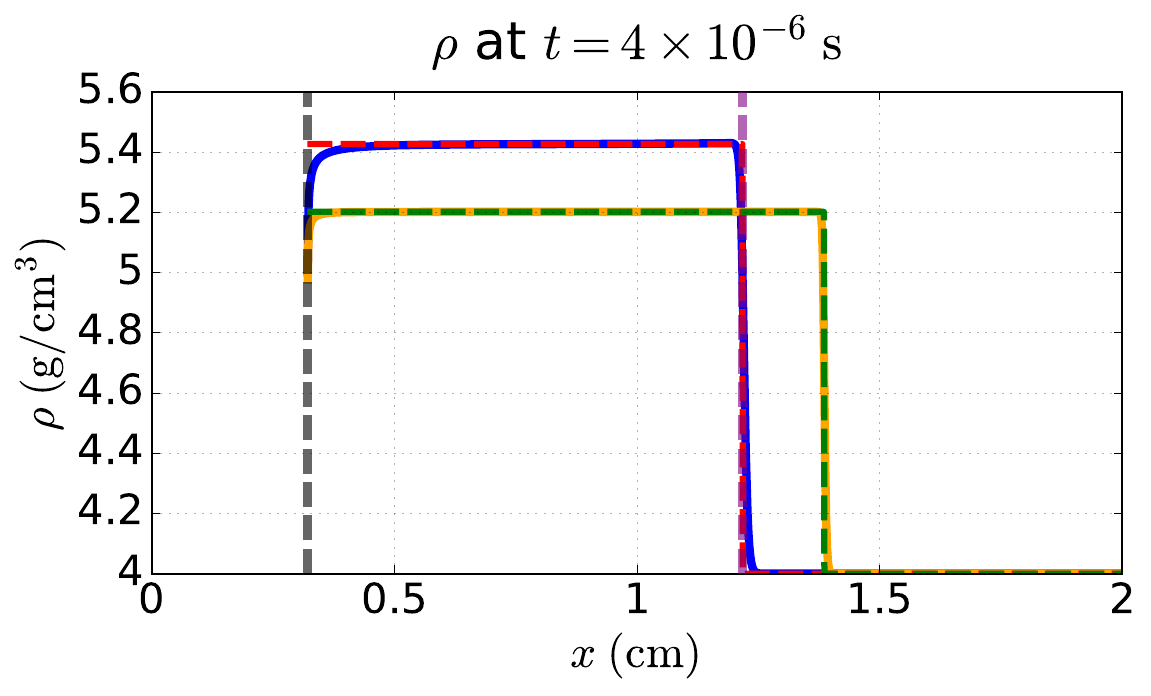}
	}\hfill
	\subfloat[Velocity.]{
		\includegraphics[width=0.48\textwidth]{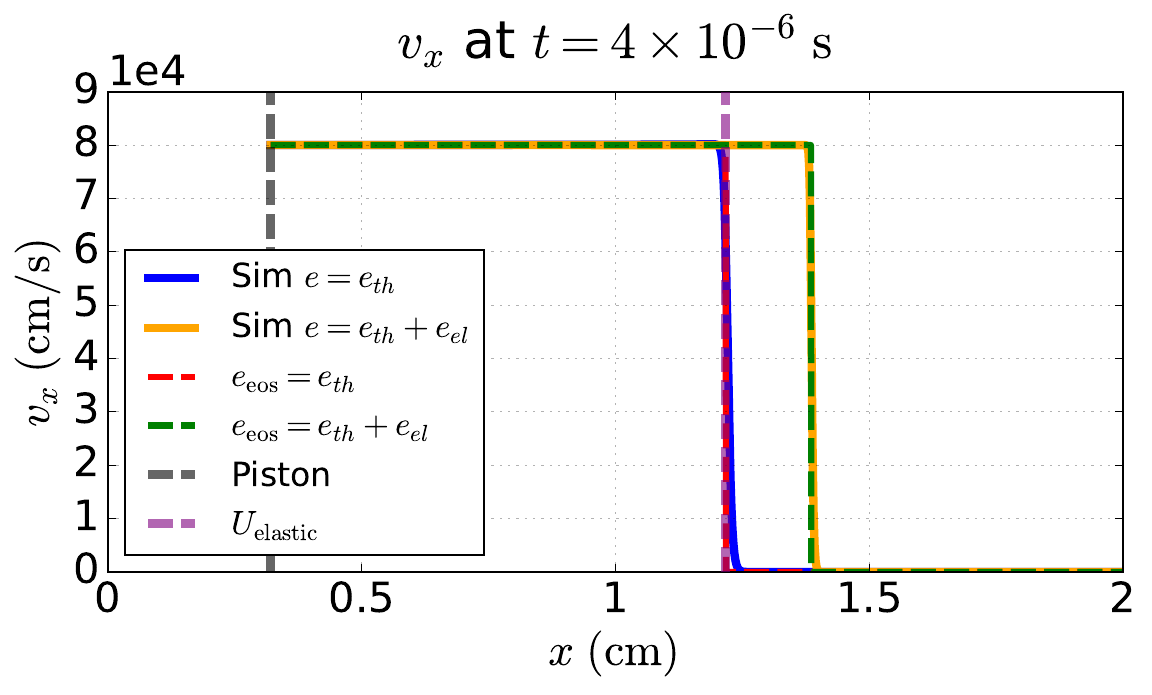}
	}

	\subfloat[Axial stress.]{
		\includegraphics[width=0.48\textwidth]{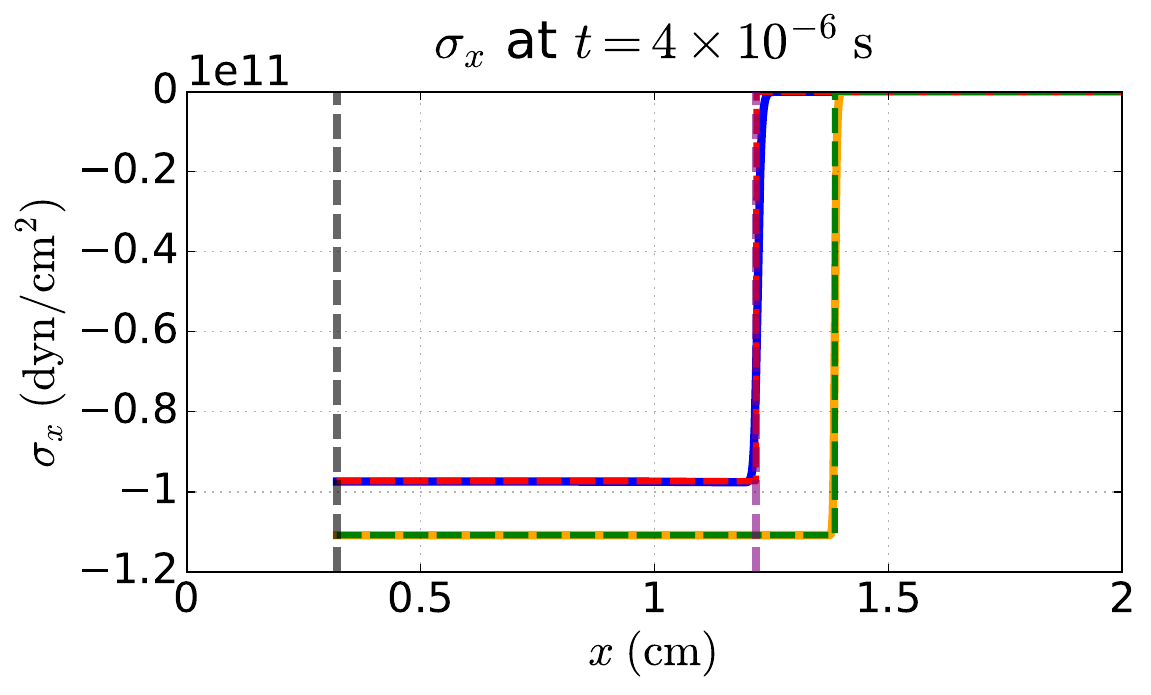}
	}\hfill
	\subfloat[Elastic energy.]{
		\includegraphics[width=0.48\textwidth]{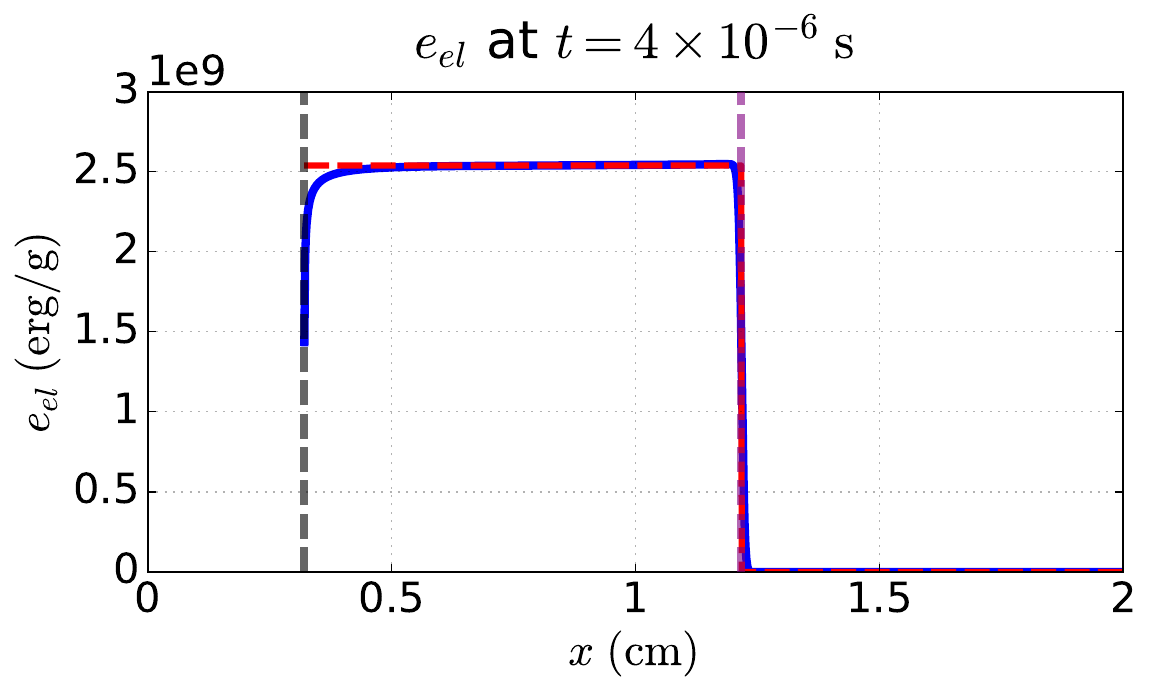}
	}
	\caption{Test~3: Mie--Gr\"uneisen~I (Table~\ref{tab:materials}, elastic regime) at $t = 4\times10^{-6}~\mathrm{s}$. Analytic profiles are given in Table~\ref{tab:mg_el_profile}.}
	\label{fig:mg_el_combined}
\end{figure}

Mie--Gr\"uneisen~I (Table~\ref{tab:materials}). Artificial viscosity parameters: $c_1 = 0.5$, $c_2 = 1.0$. Piston velocity $v_{\mathrm{piston}} = 80{,}000~\mathrm{cm/s}$, domain length $L=2~\mathrm{cm}$, $N=1000$ cells, $t_{\mathrm{end}} = 4\times10^{-6}~\mathrm{s}$. Figure~\ref{fig:mg_el_combined} compares the simulated and analytic profiles, for these parameters we are in the elastic regime ($v_{\mathrm{piston}} < v_x^Y$). Table~\ref{tab:mg_el_values} lists the solved values.
\begin{table}[!htbp]
\centering
\caption{Test~3: Computed wave speeds and thermodynamic states for Mie--Gr\"uneisen~I (Table~\ref{tab:materials}, elastic regime) under both EOS closures: thermal-energy ($e_{\mathrm{eos}}=e_{th}$) and full-internal-energy ($e_{\mathrm{eos}}=e=e_{th}+e_{el}$).}
\label{tab:mg_el_values}
\begin{tabular}{llccr}
\toprule
& & \makecell{Thermal-energy \\ EOS closure} & \makecell{Full-internal-energy \\ EOS closure} & \\
Quantity & Units & $e_{\mathrm{eos}} = e_{th}$ & $e_{\mathrm{eos}} = e_{th} + e_{el}$ & Rel.\ diff.\ (\%) \\
\midrule
$U_e^E$ & cm/s & $3.04177\times10^{5}$ & $3.46219\times10^{5}$ & 12.1 \\
$\rho^E$ & g/cm$^3$ & 5.42744 & 5.20202 & 4.33 \\
$P^E$ & dyn/cm$^2$ & $1.59569\times10^{10}$ & $4.07230\times10^{10}$ & 60.8 \\
$v_x^E$ & cm/s & $8.00000\times10^{4}$ & $8.00000\times10^{4}$ & --- \\
$e_{\mathrm{eos}}^E$ & erg/g & $6.60460\times10^{8}$ & $3.20000\times10^{9}$ & 79.4 \\
$e_{el}^E$ & erg/g & $2.53954\times10^{9}$ & $1.93526\times10^{9}$ & 31.2 \\
\bottomrule
\end{tabular}
\end{table}
Table~\ref{tab:mg_el_profile} lists the piecewise profiles under both EOS closures, specializing~\eqref{eq:spatial_profile} with the values from Table~\ref{tab:mg_el_values}.

\begin{table}[!htbp]
\centering
\caption{Test~3: Piecewise profiles for Mie--Gr\"uneisen~I (elastic) under both EOS closures.}
\label{tab:mg_el_profile}
\scriptsize
\begin{tabular}{@{}cl@{}}
\toprule
$e_{\mathrm{eos}}$ & Profiles \\
\midrule
\makecell{Thermal-energy \\ EOS closure \\ $e_{\mathrm{eos}}=e_{th}$} & $\begin{array}[t]{r@{\;=\;}l@{\quad}r@{\;=\;}l}
		\rho(x,t)
		& \begin{cases}
			5.42744 & x \le 3.04177\times10^{5}\,t \\[4pt]
			4 & x > 3.04177\times10^{5}\,t
		\end{cases}
		&
		v_x(x,t)
		& \begin{cases}
			8\times10^{4} & x \le 3.04177\times10^{5}\,t \\[4pt]
			0 & x > 3.04177\times10^{5}\,t
		\end{cases}
		\\[10pt]
		\sigma_x(x,t)
		& \begin{cases}
			-9.73366\times10^{10} & x \le 3.04177\times10^{5}\,t \\[4pt]
			0 & x > 3.04177\times10^{5}\,t
		\end{cases}
		&
		e_{el}(x,t)
		& \begin{cases}
			2.53954\times10^{9} & x \le 3.04177\times10^{5}\,t \\[4pt]
			0 & x > 3.04177\times10^{5}\,t
		\end{cases}
	\end{array}$ \\[12pt]
\midrule
\makecell{Full-internal-energy \\ EOS closure \\ $e_{\mathrm{eos}}=e_{th}\!+\!e_{el}$} & $\begin{array}[t]{r@{\;=\;}l@{\quad}r@{\;=\;}l}
		\rho(x,t)
		& \begin{cases}
			5.20202 & x \le 3.46219\times10^{5}\,t \\[4pt]
			4 & x > 3.46219\times10^{5}\,t
		\end{cases}
		&
		v_x(x,t)
		& \begin{cases}
			8\times10^{4} & x \le 3.46219\times10^{5}\,t \\[4pt]
			0 & x > 3.46219\times10^{5}\,t
		\end{cases}
		\\[10pt]
		\sigma_x(x,t)
		& \begin{cases}
			-1.10790\times10^{11} & x \le 3.46219\times10^{5}\,t \\[4pt]
			0 & x > 3.46219\times10^{5}\,t
		\end{cases}
		&
		e_{el}(x,t)
		& \begin{cases}
			1.93526\times10^{9} & x \le 3.46219\times10^{5}\,t \\[4pt]
			0 & x > 3.46219\times10^{5}\,t
		\end{cases}
	\end{array}$ \\
\bottomrule
\end{tabular}
\end{table}

\subsubsection{Test~4: Mie--Gr\"uneisen~II -- two-wave regime} \label{subsec:mg_two_wave}

\begin{figure}[pos=htbp]
	\centering
	\subfloat[Density.]{
		\includegraphics[width=0.48\textwidth]{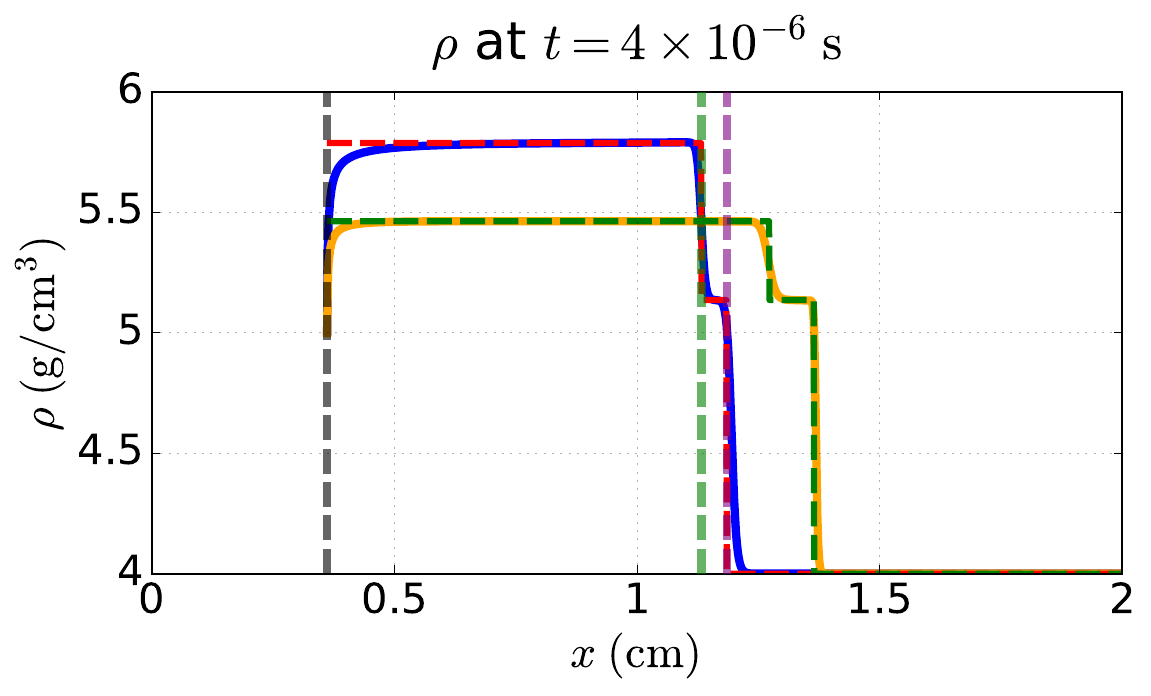}
	}\hfill
	\subfloat[Velocity.]{
		\includegraphics[width=0.48\textwidth]{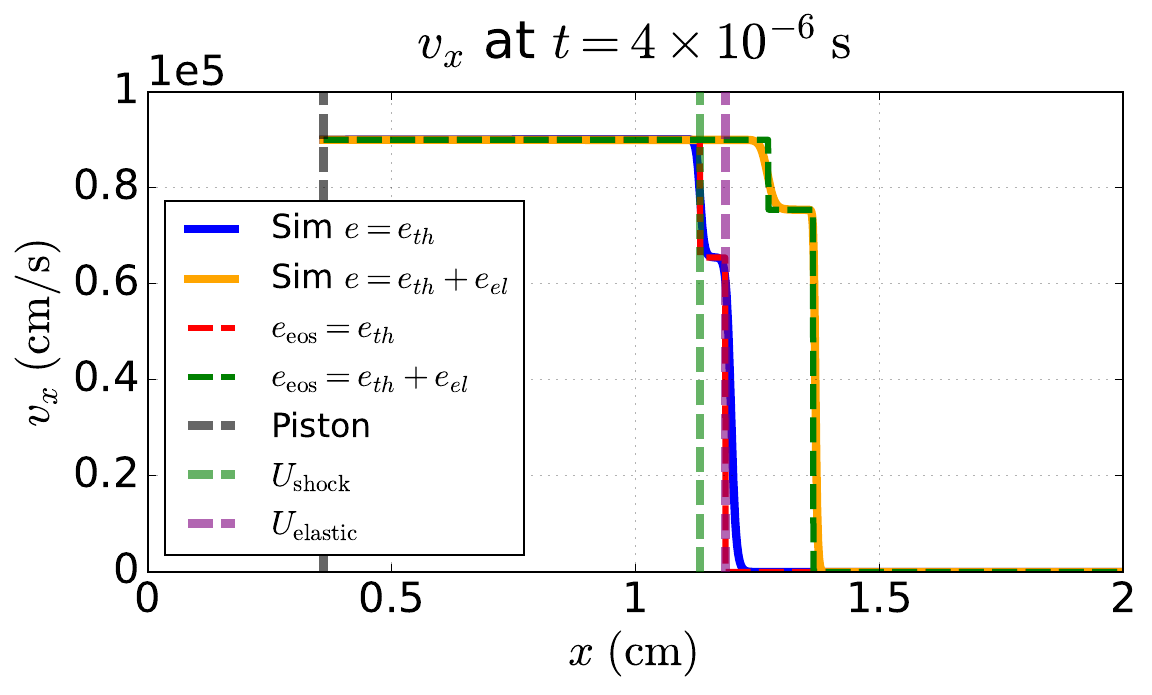}
	}

	\subfloat[Axial stress.]{
		\includegraphics[width=0.48\textwidth]{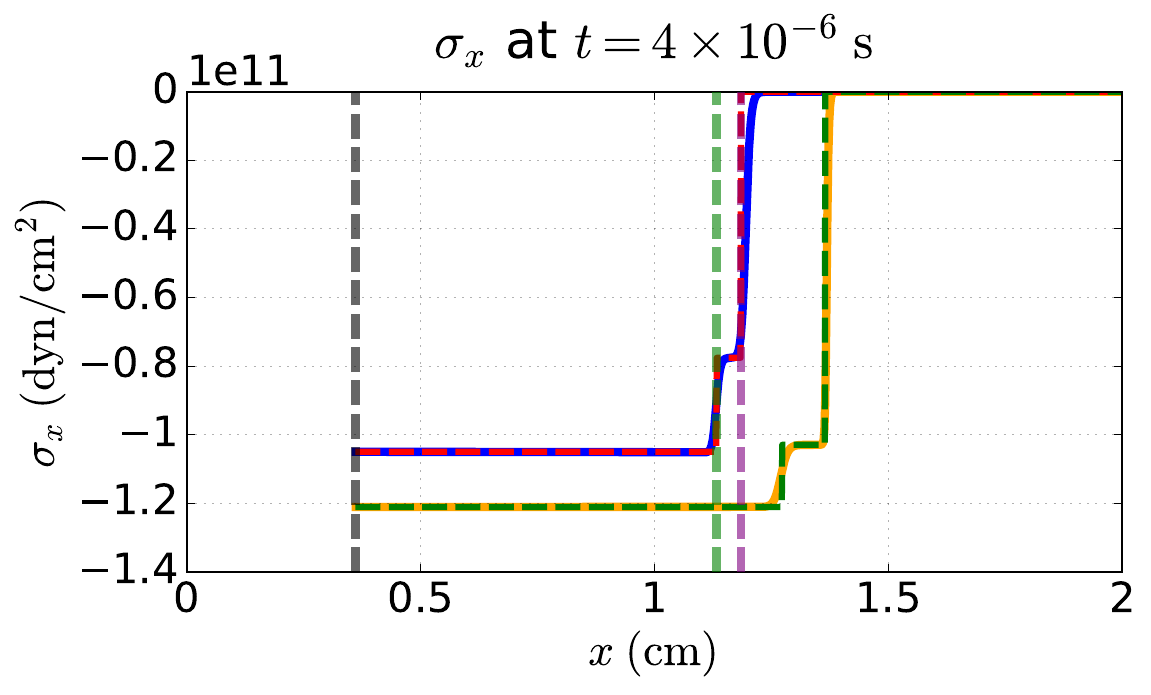}
	}\hfill
	\subfloat[Equivalent plastic strain.]{
		\includegraphics[width=0.48\textwidth]{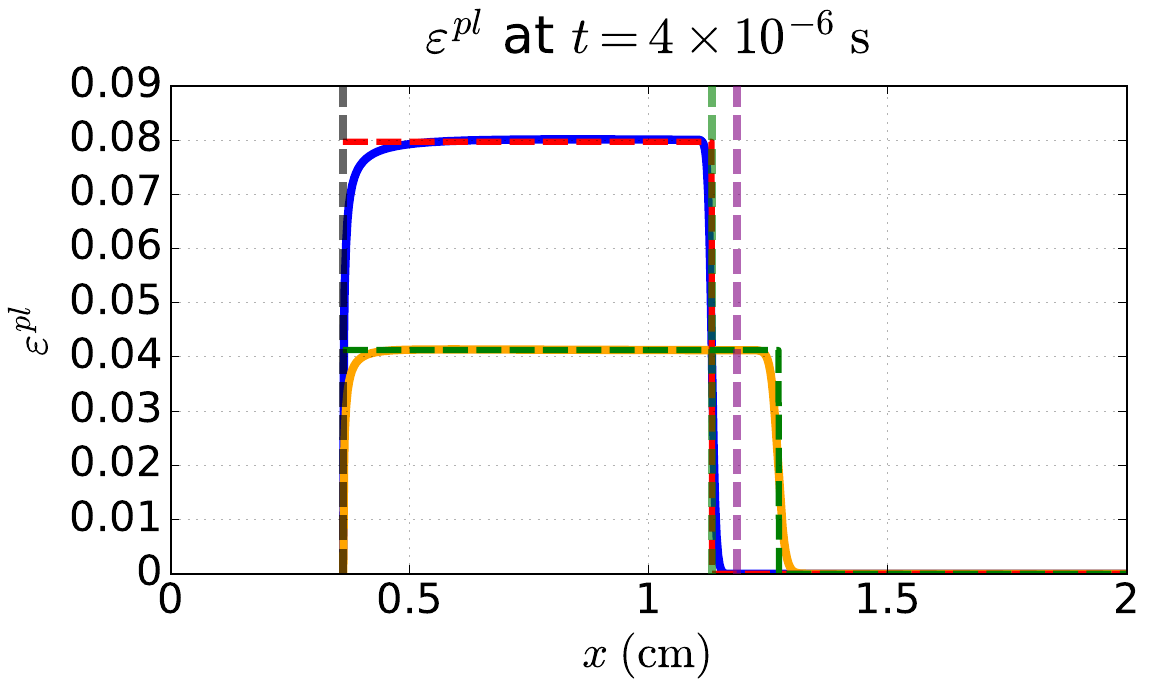}
	}
	\caption{Test~4: Mie--Gr\"uneisen~II (Table~\ref{tab:materials}, two-wave regime) at $t = 4\times10^{-6}~\mathrm{s}$. Analytic profiles are given in Table~\ref{tab:mg_tw_profile}.}
	\label{fig:mg_tw_combined}
\end{figure}

Mie--Gr\"uneisen~II (Table~\ref{tab:materials}). Artificial viscosity parameters: $c_1 = 0.5$, $c_2 = 1.0$. Piston velocity $v_{\mathrm{piston}} = 90{,}000~\mathrm{cm/s}$, domain length $L=2~\mathrm{cm}$, $N=1000$ cells, $t_{\mathrm{end}} = 4\times10^{-6}~\mathrm{s}$. Figure~\ref{fig:mg_tw_combined} compares the simulated and analytic profiles, for these parameters we are in the two-wave regime with $U_e^Y/U_s \approx 1.046$. Table~\ref{tab:mg_tw_values} lists the solved values.
\begin{table}[!htbp]
\centering
\caption{Test~4: Computed wave speeds and thermodynamic states for Mie--Gr\"uneisen~II (Table~\ref{tab:materials}, two-wave regime) under both EOS closures: thermal-energy ($e_{\mathrm{eos}}=e_{th}$) and full-internal-energy ($e_{\mathrm{eos}}=e=e_{th}+e_{el}$).}
\label{tab:mg_tw_values}
\begin{tabular}{llccr}
\toprule
& & \makecell{Thermal-energy \\ EOS closure} & \makecell{Full-internal-energy \\ EOS closure} & \\
Quantity & Units & $e_{\mathrm{eos}} = e_{th}$ & $e_{\mathrm{eos}} = e_{th} + e_{el}$ & Rel.\ diff.\ (\%) \\
\midrule
$U_e^Y$ & cm/s & $2.96097\times10^{5}$ & $3.41056\times10^{5}$ & 13.2 \\
$\rho^Y$ & g/cm$^3$ & \multicolumn{2}{c}{5.13610} & --- \\
$P^Y$ & dyn/cm$^2$ & $1.09063\times10^{10}$ & $3.62520\times10^{10}$ & 69.9 \\
$v_x^Y$ & cm/s & $6.54963\times10^{4}$ & $7.54412\times10^{4}$ & 13.2 \\
$e_{\mathrm{eos}}^Y$ & erg/g & $3.78282\times10^{8}$ & $2.84569\times10^{9}$ & 86.7 \\
$U_s$ & cm/s & $2.83028\times10^{5}$ & $3.18070\times10^{5}$ & 11.0 \\
$\rho_2$ & g/cm$^3$ & 5.78810 & 5.46396 & 5.93 \\
$P_2$ & dyn/cm$^2$ & $3.82834\times10^{10}$ & $5.43946\times10^{10}$ & 29.6 \\
$e_{eos,2}$ & erg/g & $2.37982\times10^{9}$ & $4.15405\times10^{9}$ & 42.7 \\
$\varepsilon_{pl,2}$ & --- & $7.96729\times10^{-2}$ & $4.12532\times10^{-2}$ & 93.1 \\
$e_{el}^Y, e_{el,2}$ & erg/g & \multicolumn{2}{c}{$1.76660\times10^{9}$} & --- \\
\bottomrule
\end{tabular}
\end{table}
Table~\ref{tab:mg_tw_profile} lists the piecewise profiles under both EOS closures, specializing~\eqref{eq:spatial_profile} with the values from Table~\ref{tab:mg_tw_values}.

\begin{table}[!htbp]
\centering
\caption{Test~4: Piecewise profiles for Mie--Gr\"uneisen~II (two-wave) under both EOS closures.}
\label{tab:mg_tw_profile}
\scriptsize
\begin{tabular}{@{}cl@{}}
\toprule
$e_{\mathrm{eos}}$ & Profiles \\
\midrule
\makecell{Thermal-energy \\ EOS closure \\ $e_{\mathrm{eos}}=e_{th}$} & $\begin{array}[t]{r@{\;=\;}l@{\quad}r@{\;=\;}l}
		\rho(x,t)
		& \begin{cases}
			5.78810 & x < 2.83028\times10^{5}\,t \\[4pt]
			5.13610 & \text{else} \\[4pt]
			4 & x \ge 2.96097\times10^{5}\,t
		\end{cases}
		&
		v_x(x,t)
		& \begin{cases}
			9\times10^{4} & x < 2.83028\times10^{5}\,t \\[4pt]
			6.54963\times10^{4} & \text{else} \\[4pt]
			0 & x \ge 2.96097\times10^{5}\,t
		\end{cases}
		\\[20pt]
		\sigma_x(x,t)
		& \begin{cases}
			-1.04950\times10^{11} & x < 2.83028\times10^{5}\,t \\[4pt]
			-7.75729\times10^{10} & \text{else} \\[4pt]
			0 & x \ge 2.96097\times10^{5}\,t
		\end{cases}
		&
		\varepsilon^{pl}(x,t)
		& \begin{cases}
			0.0796729 & x < 2.83028\times10^{5}\,t \\[4pt]
			0 & x \ge 2.83028\times10^{5}\,t
		\end{cases}
	\end{array}$ \\[12pt]
\midrule
\makecell{Full-internal-energy \\ EOS closure \\ $e_{\mathrm{eos}}=e_{th}\!+\!e_{el}$} & $\begin{array}[t]{r@{\;=\;}l@{\quad}r@{\;=\;}l}
		\rho(x,t)
		& \begin{cases}
			5.46396 & x < 3.18070\times10^{5}\,t \\[4pt]
			5.13610 & \text{else} \\[4pt]
			4 & x \ge 3.41056\times10^{5}\,t
		\end{cases}
		&
		v_x(x,t)
		& \begin{cases}
			9\times10^{4} & x < 3.18070\times10^{5}\,t \\[4pt]
			7.54412\times10^{4} & \text{else} \\[4pt]
			0 & x \ge 3.41056\times10^{5}\,t
		\end{cases}
		\\[20pt]
		\sigma_x(x,t)
		& \begin{cases}
			-1.21061\times10^{11} & x < 3.18070\times10^{5}\,t \\[4pt]
			-1.02919\times10^{11} & \text{else} \\[4pt]
			0 & x \ge 3.41056\times10^{5}\,t
		\end{cases}
		&
		\varepsilon^{pl}(x,t)
		& \begin{cases}
			0.0412532 & x < 3.18070\times10^{5}\,t \\[4pt]
			0 & x \ge 3.18070\times10^{5}\,t
		\end{cases}
	\end{array}$ \\
\bottomrule
\end{tabular}
\end{table}

\subsubsection{Test~5: Mie--Gr\"uneisen~II -- overdriven single-shock regime} \label{subsec:mg_plastic}

\begin{figure}[pos=htbp]
	\centering
	\subfloat[Density.]{
		\includegraphics[width=0.48\textwidth]{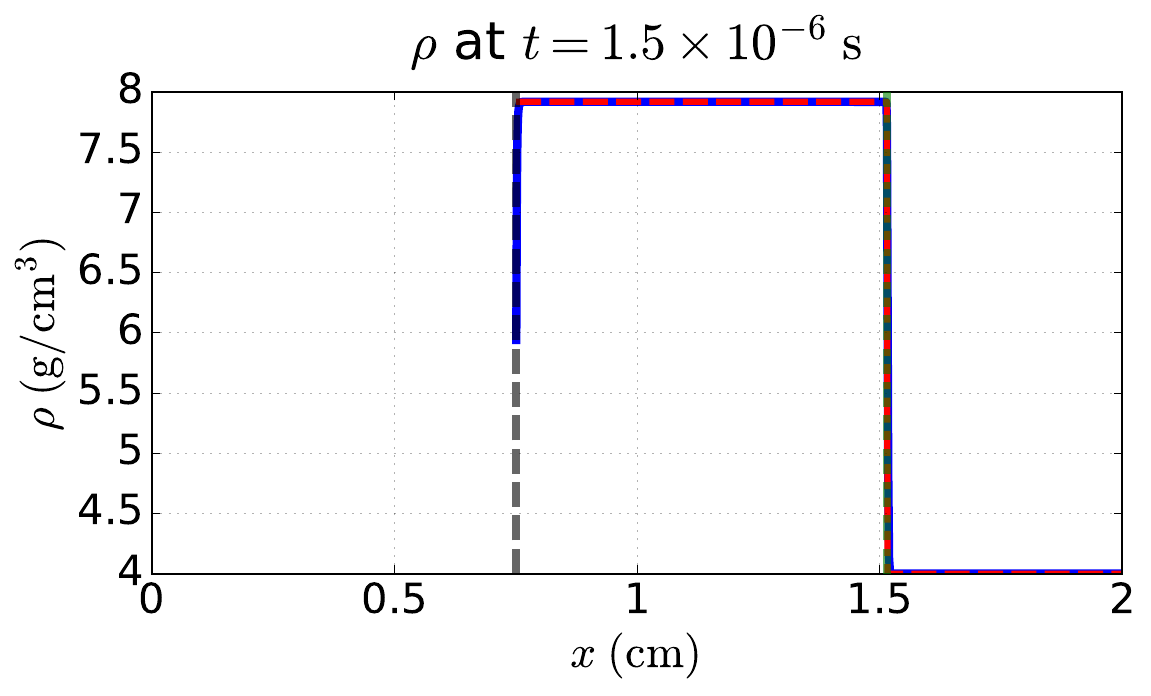}
	}\hfill
	\subfloat[Velocity.]{
		\includegraphics[width=0.48\textwidth]{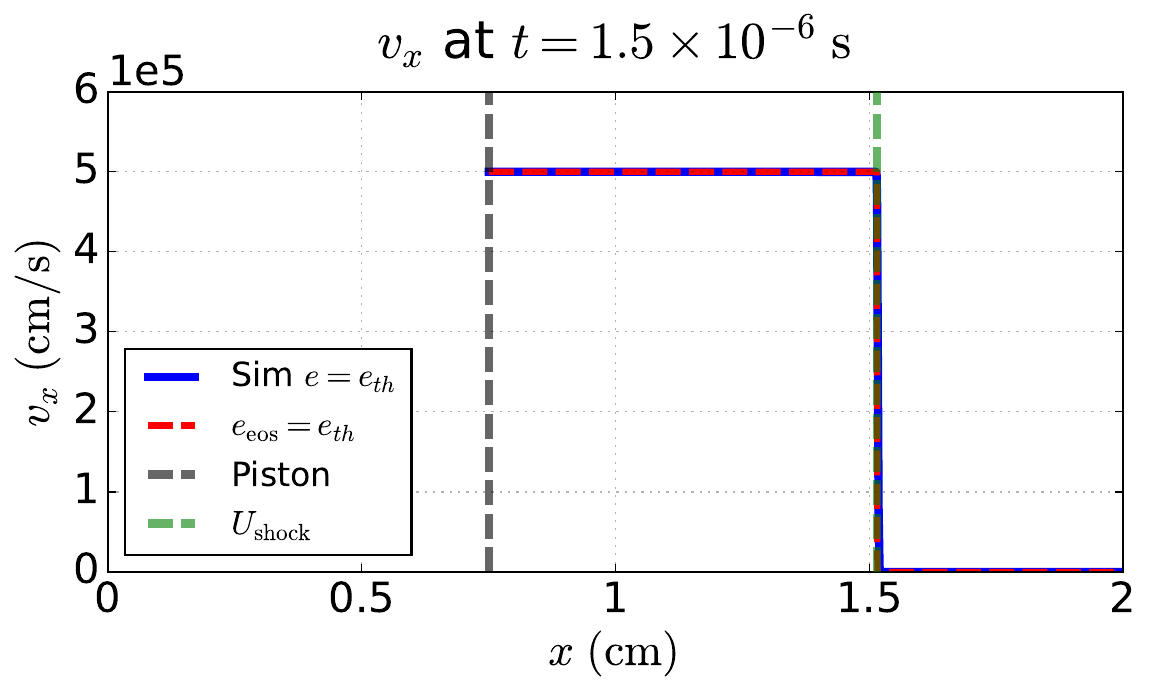}
	}

	\subfloat[Axial stress.]{
		\includegraphics[width=0.48\textwidth]{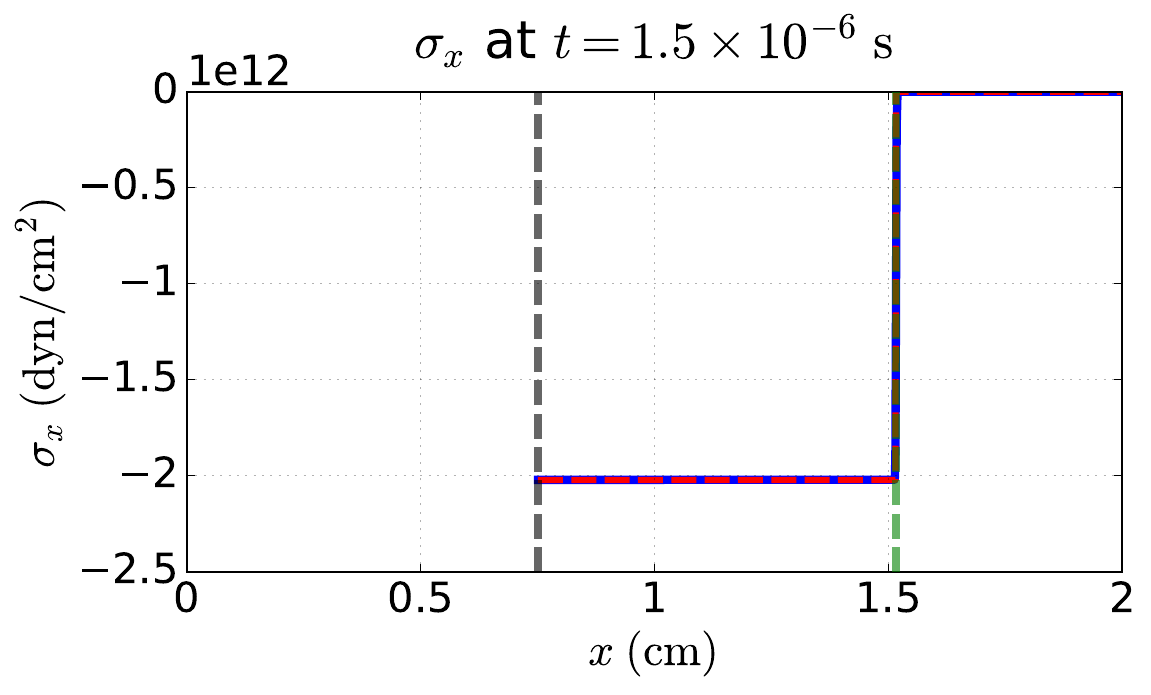}
	}\hfill
	\subfloat[Equivalent plastic strain.]{
		\includegraphics[width=0.48\textwidth]{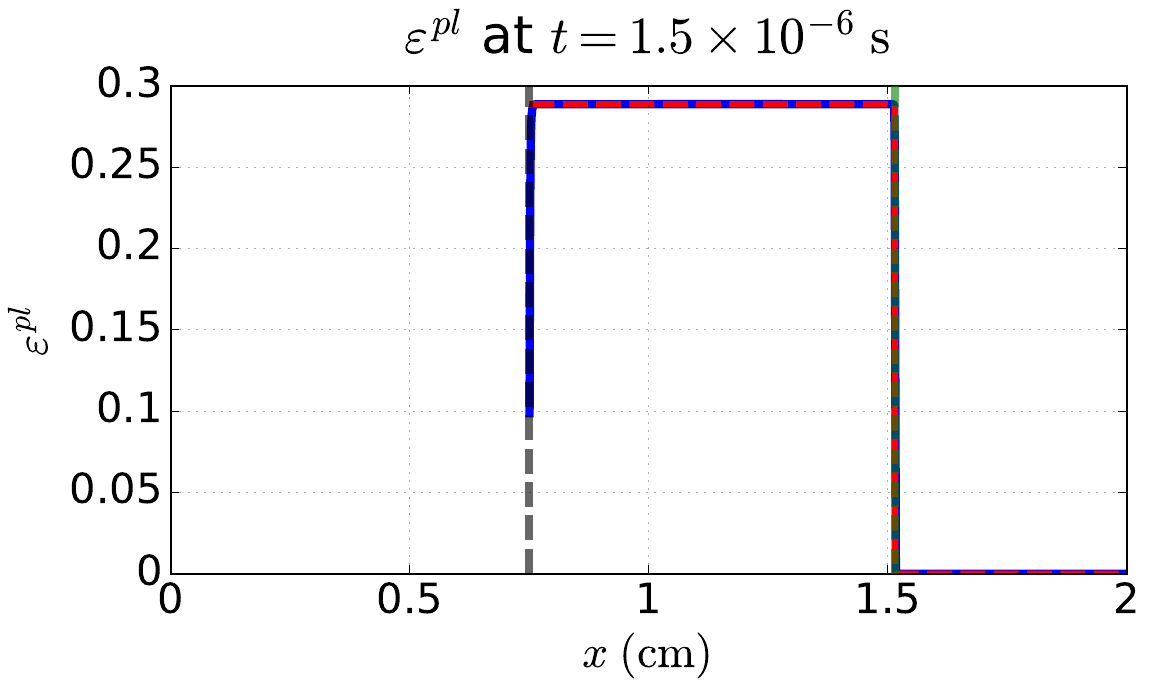}
	}
	\caption{Test~5: Mie--Gr\"uneisen~II (Table~\ref{tab:materials}, overdriven single-shock regime) at $t = 1.5\times10^{-6}~\mathrm{s}$. Analytic profiles are given in Table~\ref{tab:mg_pl_profile}. The full-internal-energy simulation and analytic curves are omitted because the two closures differ by at most $1.7\%$ for the plotted post-shock quantities (see Table~\ref{tab:mg_pl_values}).}
	\label{fig:mg_pl_combined}
\end{figure}

Mie--Gr\"uneisen~II (Table~\ref{tab:materials}). Artificial viscosity parameters: $c_1 = 0.5$, $c_2 = 1.0$. Piston velocity $v_{\mathrm{piston}} = 500{,}000~\mathrm{cm/s}$, domain length $L=2~\mathrm{cm}$, $N=1000$ cells, $t_{\mathrm{end}} = 1.5\times10^{-6}~\mathrm{s}$. Figure~\ref{fig:mg_pl_combined} compares the simulated and analytic profiles, for these parameters we are in the overdriven single-shock regime ($U_{s} > U_e^Y$). Table~\ref{tab:mg_pl_values} lists the solved values.

\begin{table}[!htbp]
\centering
\caption{Test~5: Computed post-shock states for Mie--Gr\"uneisen~II (Table~\ref{tab:materials}, overdriven single-shock regime) under both EOS closures: thermal-energy ($e_{\mathrm{eos}}=e_{th}$) and full-internal-energy ($e_{\mathrm{eos}}=e=e_{th}+e_{el}$).}
\label{tab:mg_pl_values}
\begin{tabular}{llccr}
\toprule
& & \makecell{Thermal-energy \\ EOS closure} & \makecell{Full-internal-energy \\ EOS closure} & \\
Quantity & Units & $e_{\mathrm{eos}} = e_{th}$ & $e_{\mathrm{eos}} = e_{th} + e_{el}$ & Rel.\ diff.\ (\%) \\
\midrule
$U_s$ & cm/s & $1.01021\times10^{6}$ & $1.01769\times10^{6}$ & 0.735 \\
$\rho_2$ & g/cm$^3$ & 7.91994 & 7.86330 & 0.720 \\
$P_2$ & dyn/cm$^2$ & $1.95376\times10^{12}$ & $1.96872\times10^{12}$ & 0.760 \\
$e_{eos,2}$ & erg/g & $1.23233\times10^{11}$ & $1.25000\times10^{11}$ & 1.41 \\
$\varepsilon_{pl,2}$ & --- & $2.88726\times10^{-1}$ & $2.83941\times10^{-1}$ & 1.69 \\
$e_{el}^Y, e_{el,2}$ & erg/g & \multicolumn{2}{c}{$1.76660\times10^{9}$} & --- \\
\bottomrule
\end{tabular}
\end{table}
Table~\ref{tab:mg_pl_profile} lists the piecewise profiles under both EOS closures, specializing~\eqref{eq:spatial_profile} with the values from Table~\ref{tab:mg_pl_values}.

\begin{table}[!htbp]
\centering
\caption{Test~5: Piecewise profiles for Mie--Gr\"uneisen~II (overdriven single-shock) under both EOS closures.}
\label{tab:mg_pl_profile}
\scriptsize
\begin{tabular}{@{}cl@{}}
\toprule
$e_{\mathrm{eos}}$ & Profiles \\
\midrule
\makecell{Thermal-energy \\ EOS closure \\ $e_{\mathrm{eos}}=e_{th}$} & $\begin{array}[t]{r@{\;=\;}l@{\quad}r@{\;=\;}l}
		\rho(x,t)
		& \begin{cases}
			7.91994 & x < 1.01021\times10^{6}\,t \\[4pt]
			4 & x \ge 1.01021\times10^{6}\,t
		\end{cases}
		&
		v_x(x,t)
		& \begin{cases}
			5\times10^{5} & x < 1.01021\times10^{6}\,t \\[4pt]
			0 & x \ge 1.01021\times10^{6}\,t
		\end{cases}
		\\[10pt]
		\sigma_x(x,t)
		& \begin{cases}
			-2.02042\times10^{12} & x < 1.01021\times10^{6}\,t \\[4pt]
			0 & x \ge 1.01021\times10^{6}\,t
		\end{cases}
		&
		\varepsilon^{pl}(x,t)
		& \begin{cases}
			0.288726 & x < 1.01021\times10^{6}\,t \\[4pt]
			0 & x \ge 1.01021\times10^{6}\,t
		\end{cases}
	\end{array}$ \\[12pt]
\midrule
\makecell{Full-internal-energy \\ EOS closure \\ $e_{\mathrm{eos}}=e_{th}\!+\!e_{el}$} & $\begin{array}[t]{r@{\;=\;}l@{\quad}r@{\;=\;}l}
		\rho(x,t)
		& \begin{cases}
			7.86330 & x < 1.01769\times10^{6}\,t \\[4pt]
			4 & x \ge 1.01769\times10^{6}\,t
		\end{cases}
		&
		v_x(x,t)
		& \begin{cases}
			5\times10^{5} & x < 1.01769\times10^{6}\,t \\[4pt]
			0 & x \ge 1.01769\times10^{6}\,t
		\end{cases}
		\\[10pt]
		\sigma_x(x,t)
		& \begin{cases}
			-2.03539\times10^{12} & x < 1.01769\times10^{6}\,t \\[4pt]
			0 & x \ge 1.01769\times10^{6}\,t
		\end{cases}
		&
		\varepsilon^{pl}(x,t)
		& \begin{cases}
			0.283941 & x < 1.01769\times10^{6}\,t \\[4pt]
			0 & x \ge 1.01769\times10^{6}\,t
		\end{cases}
	\end{array}$ \\
\bottomrule
\end{tabular}
\end{table}

\subsubsection{Test~6: Ideal-gas -- elastic regime} \label{subsec:ig_elastic}

\begin{figure}[pos=htbp]
	\centering
	\subfloat[Density.]{
		\includegraphics[width=0.48\textwidth]{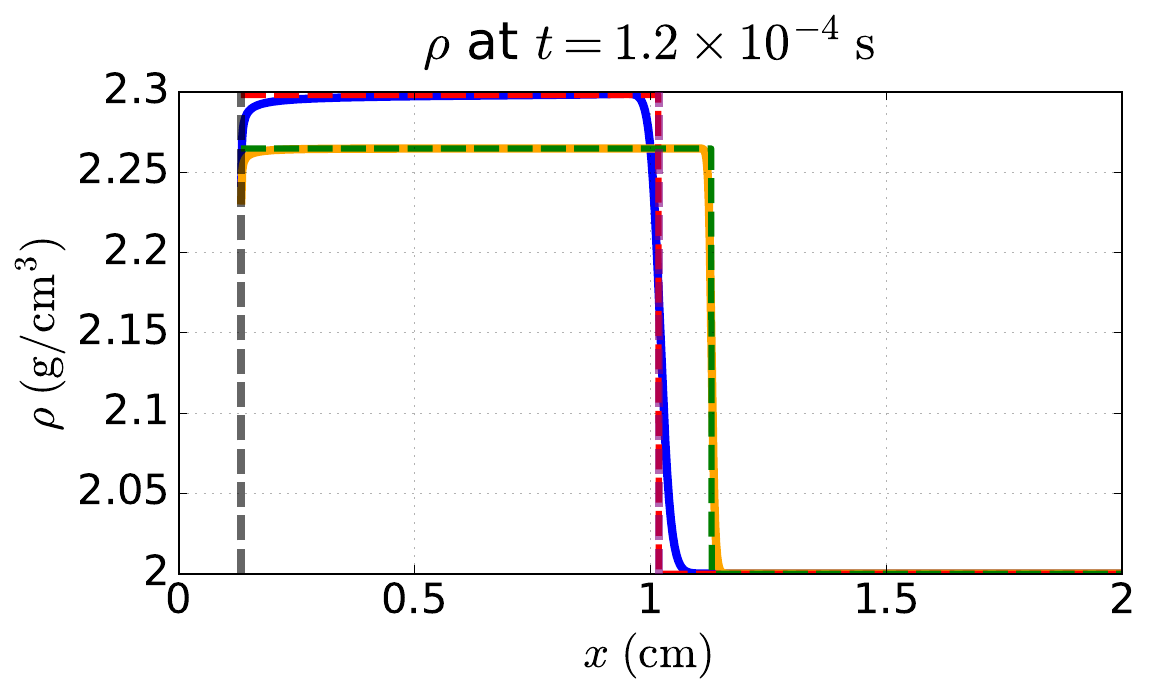}
	}\hfill
	\subfloat[Velocity.]{
		\includegraphics[width=0.48\textwidth]{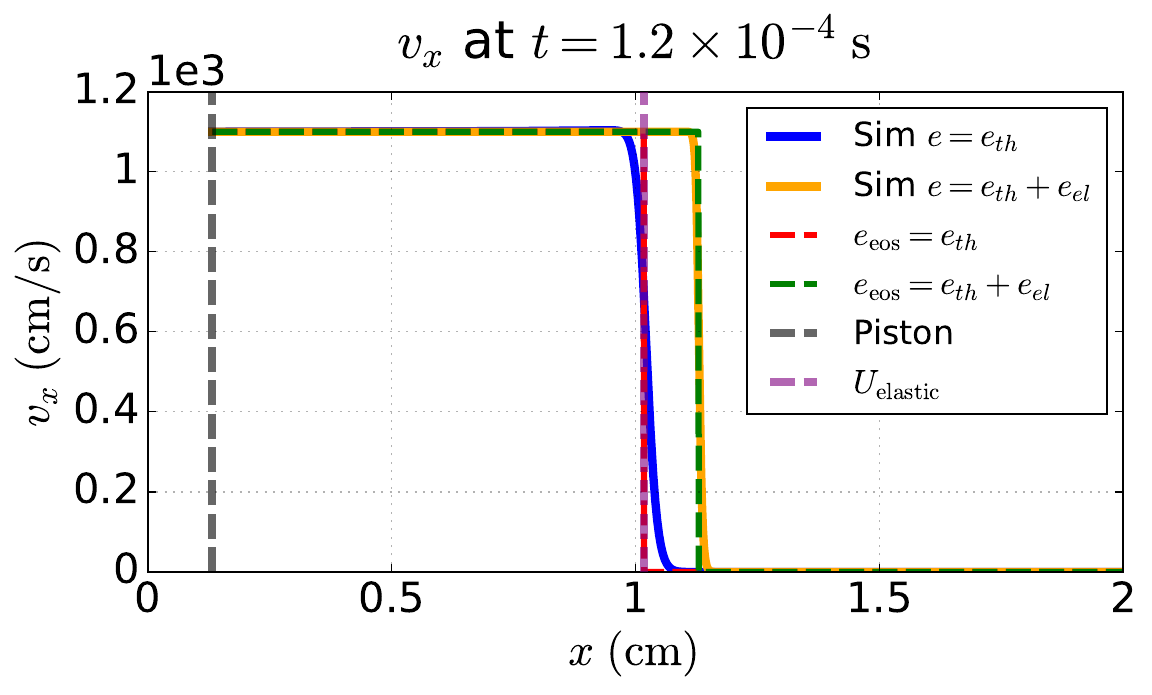}
	}

	\subfloat[Axial stress.]{
		\includegraphics[width=0.48\textwidth]{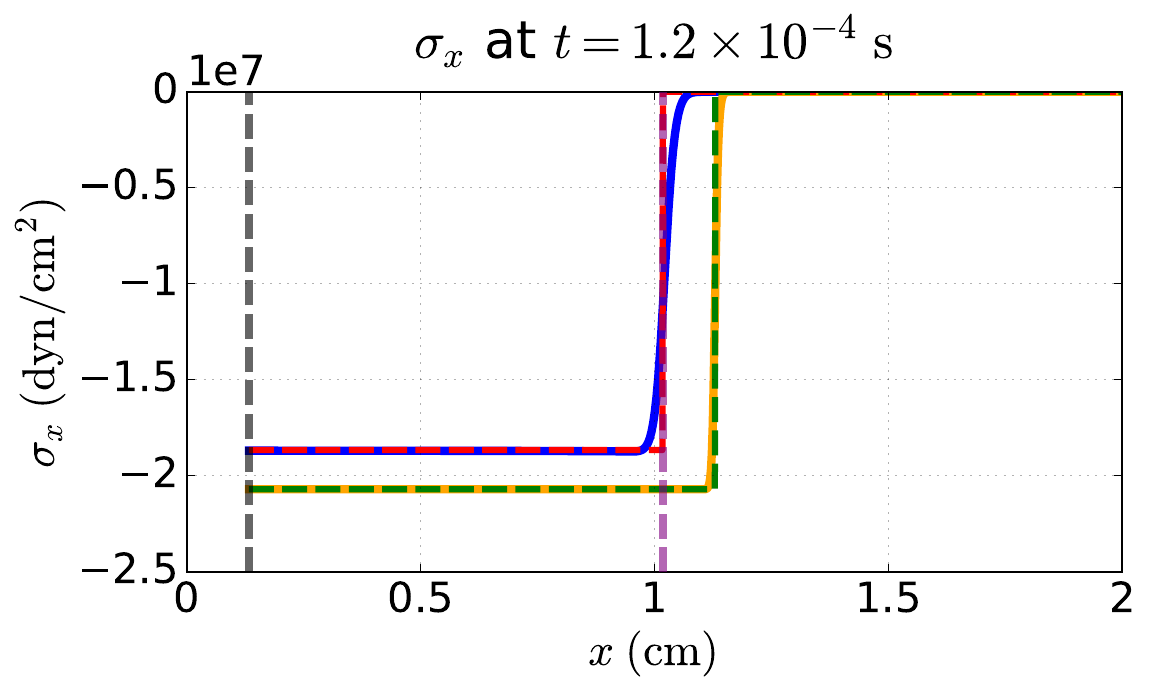}
	}\hfill
	\subfloat[Elastic energy.]{
		\includegraphics[width=0.48\textwidth]{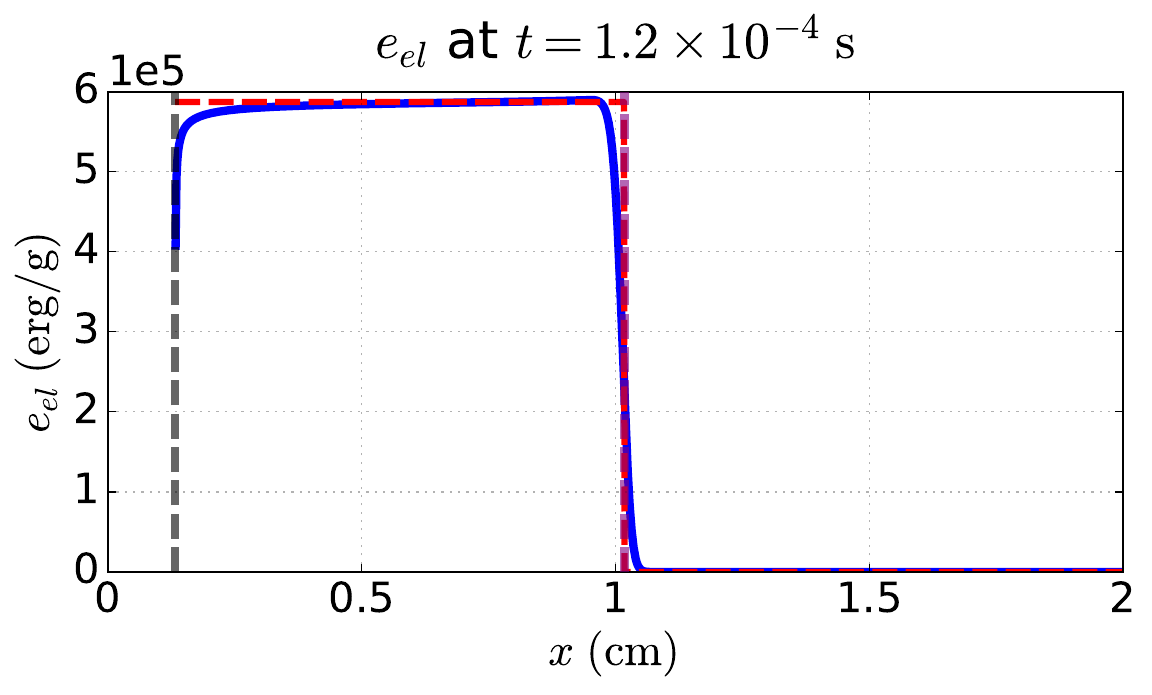}
	}
	\caption{Test~6: Ideal-gas (Table~\ref{tab:materials}, elastic regime) at $t = 1.2\times10^{-4}~\mathrm{s}$. Analytic profiles are given in Table~\ref{tab:ig_el_profile}.}
	\label{fig:ig_el_combined}
\end{figure}

Ideal-gas (Table~\ref{tab:materials}). Artificial viscosity parameters: $c_1 = 0.5$, $c_2 = 1.0$. Piston velocity $v_{\mathrm{piston}} = 1100~\mathrm{cm/s}$, domain length $L=2~\mathrm{cm}$, $N=1000$ cells, $t_{\mathrm{end}} = 1.2\times10^{-4}~\mathrm{s}$. Figure~\ref{fig:ig_el_combined} compares the simulated and analytic profiles, for these parameters we are in the elastic regime ($v_{\mathrm{piston}} < v_x^Y$). Table~\ref{tab:ig_el_values} lists the solved values.
\begin{table}[!htbp]
\centering
\caption{Test~6: Computed wave speeds and thermodynamic states for ideal-gas (Table~\ref{tab:materials}, elastic regime) under both EOS closures: thermal-energy ($e_{\mathrm{eos}}=e_{th}$) and full-internal-energy ($e_{\mathrm{eos}}=e=e_{th}+e_{el}$).}
\label{tab:ig_el_values}
\begin{tabular}{llccr}
\toprule
& & \makecell{Thermal-energy \\ EOS closure} & \makecell{Full-internal-energy \\ EOS closure} & \\
Quantity & Units & $e_{\mathrm{eos}} = e_{th}$ & $e_{\mathrm{eos}} = e_{th} + e_{el}$ & Rel.\ diff.\ (\%) \\
\midrule
$U_e^E$ & cm/s & $8.47835\times10^{3}$ & $9.40604\times10^{3}$ & 9.86 \\
$\rho^E$ & g/cm$^3$ & 2.29817 & 2.26487 & 1.47 \\
$P^E$ & dyn/cm$^2$ & $1.23572\times10^{5}$ & $4.11073\times10^{6}$ & 97.0 \\
$v_x^E$ & cm/s & 1100.00 & 1100.00 & --- \\
$e_{\mathrm{eos}}^E$ & erg/g & $1.79232\times10^{4}$ & $6.05000\times10^{5}$ & 97.0 \\
$e_{el}^E$ & erg/g & $5.87077\times10^{5}$ & $4.74770\times10^{5}$ & 23.7 \\
\bottomrule
\end{tabular}
\end{table}
Table~\ref{tab:ig_el_profile} lists the piecewise profiles under both EOS closures, specializing~\eqref{eq:spatial_profile} with the values from Table~\ref{tab:ig_el_values}.

\begin{table}[!htbp]
\centering
\caption{Test~6: Piecewise profiles for ideal-gas (elastic) under both EOS closures.}
\label{tab:ig_el_profile}
\scriptsize
\begin{tabular}{@{}cl@{}}
\toprule
$e_{\mathrm{eos}}$ & Profiles \\
\midrule
\makecell{Thermal-energy \\ EOS closure \\ $e_{\mathrm{eos}}=e_{th}$} & $\begin{array}[t]{r@{\;=\;}l@{\quad}r@{\;=\;}l}
		\rho(x,t)
		& \begin{cases}
			2.29817 & x \le 8478.35\,t \\[4pt]
			2 & x > 8478.35\,t
		\end{cases}
		&
		v_x(x,t)
		& \begin{cases}
			1100 & x \le 8478.35\,t \\[4pt]
			0 & x > 8478.35\,t
		\end{cases}
		\\[10pt]
		\sigma_x(x,t)
		& \begin{cases}
			-1.86524\times10^{7} & x \le 8478.35\,t \\[4pt]
			0 & x > 8478.35\,t
		\end{cases}
		&
		e_{el}(x,t)
		& \begin{cases}
			5.87077\times10^{5} & x \le 8478.35\,t \\[4pt]
			0 & x > 8478.35\,t
		\end{cases}
	\end{array}$ \\[12pt]
\midrule
\makecell{Full-internal-energy \\ EOS closure \\ $e_{\mathrm{eos}}=e_{th}\!+\!e_{el}$} & $\begin{array}[t]{r@{\;=\;}l@{\quad}r@{\;=\;}l}
		\rho(x,t)
		& \begin{cases}
			2.26487 & x \le 9406.04\,t \\[4pt]
			2 & x > 9406.04\,t
		\end{cases}
		&
		v_x(x,t)
		& \begin{cases}
			1100 & x \le 9406.04\,t \\[4pt]
			0 & x > 9406.04\,t
		\end{cases}
		\\[10pt]
		\sigma_x(x,t)
		& \begin{cases}
			-2.06933\times10^{7} & x \le 9406.04\,t \\[4pt]
			0 & x > 9406.04\,t
		\end{cases}
		&
		e_{el}(x,t)
		& \begin{cases}
			4.74770\times10^{5} & x \le 9406.04\,t \\[4pt]
			0 & x > 9406.04\,t
		\end{cases}
	\end{array}$ \\
\bottomrule
\end{tabular}
\end{table}

\subsubsection{Test~7: Ideal-gas -- two-wave regime} \label{subsec:ig_two_wave}

\begin{figure}[pos=htbp]
	\centering
	\subfloat[Density.]{
		\includegraphics[width=0.48\textwidth]{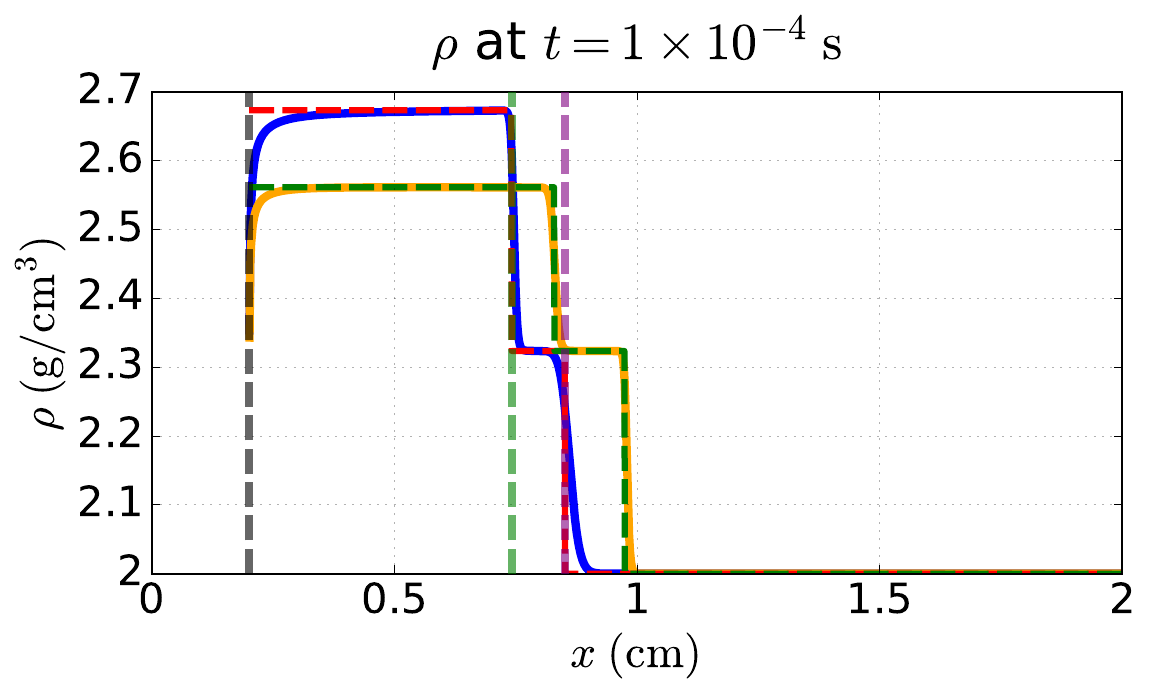}
	}\hfill
	\subfloat[Velocity.]{
		\includegraphics[width=0.48\textwidth]{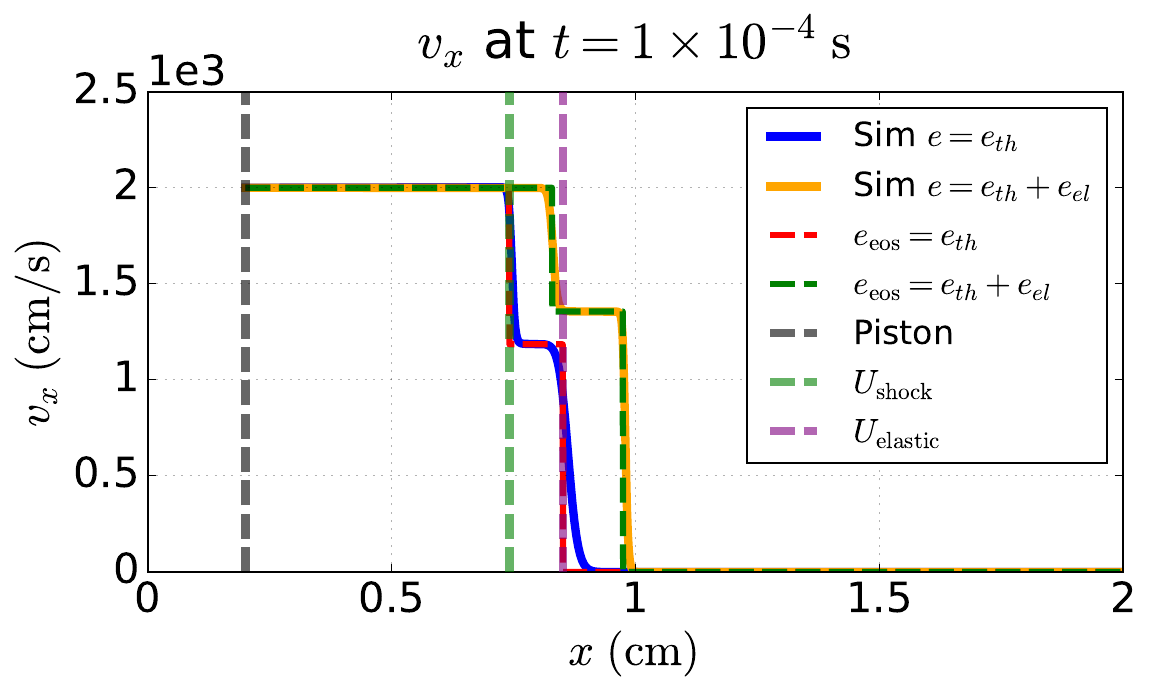}
	}

	\subfloat[Axial stress.]{
		\includegraphics[width=0.48\textwidth]{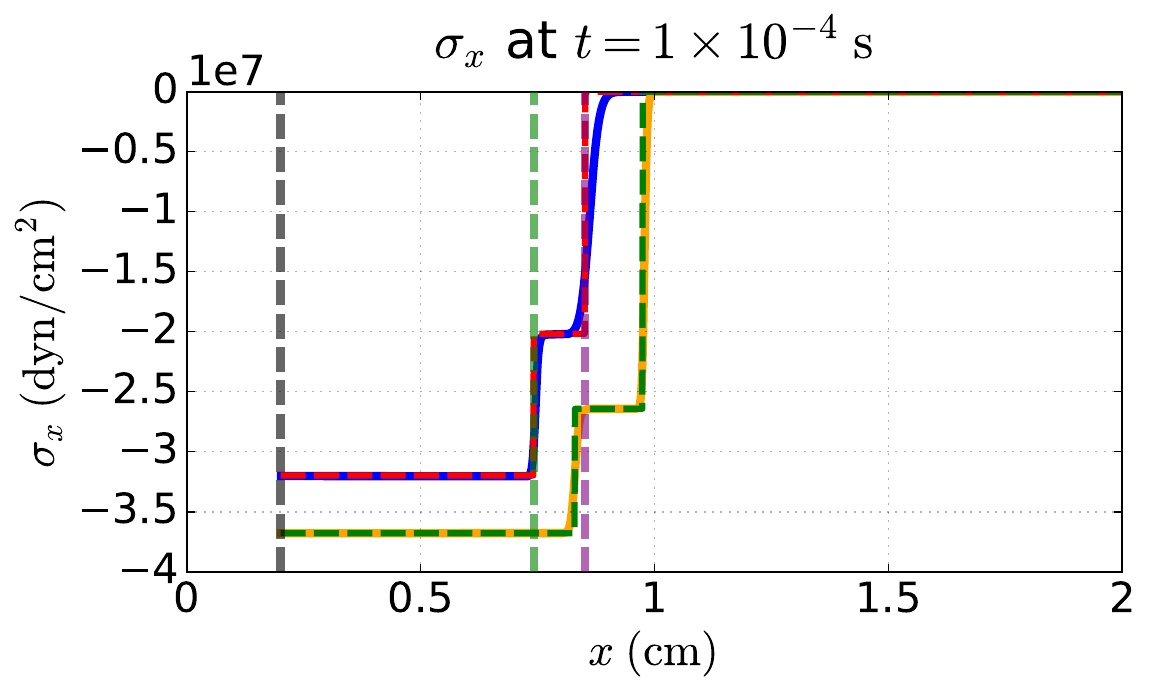}
	}\hfill
	\subfloat[Equivalent plastic strain.]{
		\includegraphics[width=0.48\textwidth]{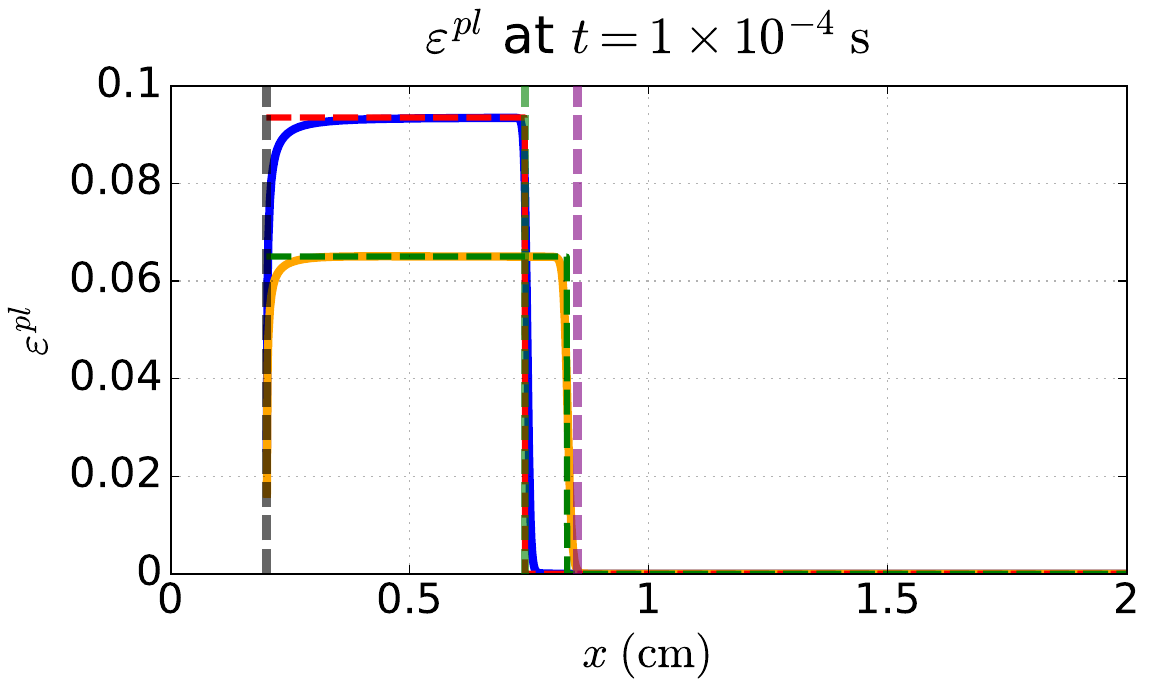}
	}
	\caption{Test~7: Ideal-gas (Table~\ref{tab:materials}, two-wave regime) at $t = 10^{-4}~\mathrm{s}$. Analytic profiles are given in Table~\ref{tab:ig_tw_profile}.}
	\label{fig:ig_tw_combined}
\end{figure}

Ideal-gas (Table~\ref{tab:materials}). Artificial viscosity parameters: $c_1 = 0.5$, $c_2 = 1.0$. Piston velocity $v_{\mathrm{piston}} = 2000~\mathrm{cm/s}$, domain length $L=2~\mathrm{cm}$, $N=1000$ cells, $t_{\mathrm{end}} = 10^{-4}~\mathrm{s}$. Figure~\ref{fig:ig_tw_combined} compares the simulated and analytic profiles, for these parameters we are in the two-wave regime with $U_e^Y/U_s \approx 1.148$. Table~\ref{tab:ig_tw_values} lists the solved values.
\begin{table}[!htbp]
\centering
\caption{Test~7: Computed wave speeds and thermodynamic states for ideal-gas (Table~\ref{tab:materials}, two-wave regime) under both EOS closures: thermal-energy ($e_{\mathrm{eos}}=e_{th}$) and full-internal-energy ($e_{\mathrm{eos}}=e=e_{th}+e_{el}$).}
\label{tab:ig_tw_values}
\begin{tabular}{llccr}
\toprule
& & \makecell{Thermal-energy \\ EOS closure} & \makecell{Full-internal-energy \\ EOS closure} & \\
Quantity & Units & $e_{\mathrm{eos}} = e_{th}$ & $e_{\mathrm{eos}} = e_{th} + e_{el}$ & Rel.\ diff.\ (\%) \\
\midrule
$U_e^Y$ & cm/s & $8.50687\times10^{3}$ & $9.73683\times10^{3}$ & 12.6 \\
$\rho^Y$ & g/cm$^3$ & \multicolumn{2}{c}{2.32367} & --- \\
$P^Y$ & dyn/cm$^2$ & $1.60225\times10^{5}$ & $6.41140\times10^{6}$ & 97.5 \\
$v_x^Y$ & cm/s & 1184.94 & 1356.26 & 12.6 \\
$e_{\mathrm{eos}}^Y$ & erg/g & $2.29845\times10^{4}$ & $9.19724\times10^{5}$ & 97.5 \\
$U_s$ & cm/s & $7.41290\times10^{3}$ & $8.28510\times10^{3}$ & 10.5 \\
$\rho_2$ & g/cm$^3$ & 2.67356 & 2.56166 & 4.37 \\
$P_2$ & dyn/cm$^2$ & $1.19556\times10^{7}$ & $1.67758\times10^{7}$ & 28.7 \\
$e_{eos,2}$ & erg/g & $1.49059\times10^{6}$ & $2.18293\times10^{6}$ & 31.7 \\
$\varepsilon_{pl,2}$ & --- & $9.35094\times10^{-2}$ & $6.50068\times10^{-2}$ & 43.8 \\
$e_{el}^Y, e_{el,2}$ & erg/g & \multicolumn{2}{c}{$6.79055\times10^{5}$} & --- \\
\bottomrule
\end{tabular}
\end{table}
Table~\ref{tab:ig_tw_profile} lists the piecewise profiles under both EOS closures, specializing~\eqref{eq:spatial_profile} with the values from Table~\ref{tab:ig_tw_values}.

\begin{table}[!htbp]
\centering
\caption{Test~7: Piecewise profiles for ideal-gas (two-wave) under both EOS closures.}
\label{tab:ig_tw_profile}
\scriptsize
\begin{tabular}{@{}cl@{}}
\toprule
$e_{\mathrm{eos}}$ & Profiles \\
\midrule
\makecell{Thermal-energy \\ EOS closure \\ $e_{\mathrm{eos}}=e_{th}$} & $\begin{array}[t]{r@{\;=\;}l@{\quad}r@{\;=\;}l}
		\rho(x,t)
		& \begin{cases}
			2.67356 & x < 7412.90\,t \\[4pt]
			2.32367 & \text{else} \\[4pt]
			2 & x \ge 8506.87\,t
		\end{cases}
		&
		v_x(x,t)
		& \begin{cases}
			2000 & x < 7412.90\,t \\[4pt]
			1184.94 & \text{else} \\[4pt]
			0 & x \ge 8506.87\,t
		\end{cases}
		\\[20pt]
		\sigma_x(x,t)
		& \begin{cases}
			-3.19556\times10^{7} & x < 7412.90\,t \\[4pt]
			-2.01602\times10^{7} & \text{else} \\[4pt]
			0 & x \ge 8506.87\,t
		\end{cases}
		&
		\varepsilon^{pl}(x,t)
		& \begin{cases}
			0.0935094 & x < 7412.90\,t \\[4pt]
			0 & x \ge 7412.90\,t
		\end{cases}
	\end{array}$ \\[12pt]
\midrule
\makecell{Full-internal-energy \\ EOS closure \\ $e_{\mathrm{eos}}=e_{th}\!+\!e_{el}$} & $\begin{array}[t]{r@{\;=\;}l@{\quad}r@{\;=\;}l}
		\rho(x,t)
		& \begin{cases}
			2.56166 & x < 8285.10\,t \\[4pt]
			2.32367 & \text{else} \\[4pt]
			2 & x \ge 9736.83\,t
		\end{cases}
		&
		v_x(x,t)
		& \begin{cases}
			2000 & x < 8285.10\,t \\[4pt]
			1356.26 & \text{else} \\[4pt]
			0 & x \ge 9736.83\,t
		\end{cases}
		\\[20pt]
		\sigma_x(x,t)
		& \begin{cases}
			-3.67758\times10^{7} & x < 8285.10\,t \\[4pt]
			-2.64114\times10^{7} & \text{else} \\[4pt]
			0 & x \ge 9736.83\,t
		\end{cases}
		&
		\varepsilon^{pl}(x,t)
		& \begin{cases}
			0.0650068 & x < 8285.10\,t \\[4pt]
			0 & x \ge 8285.10\,t
		\end{cases}
	\end{array}$ \\
\bottomrule
\end{tabular}
\end{table}

\subsubsection{Test~8: Ideal-gas -- overdriven single-shock regime} \label{subsec:ig_plastic}

\begin{figure}[pos=htbp]
	\centering
	\subfloat[Density.]{
		\includegraphics[width=0.48\textwidth]{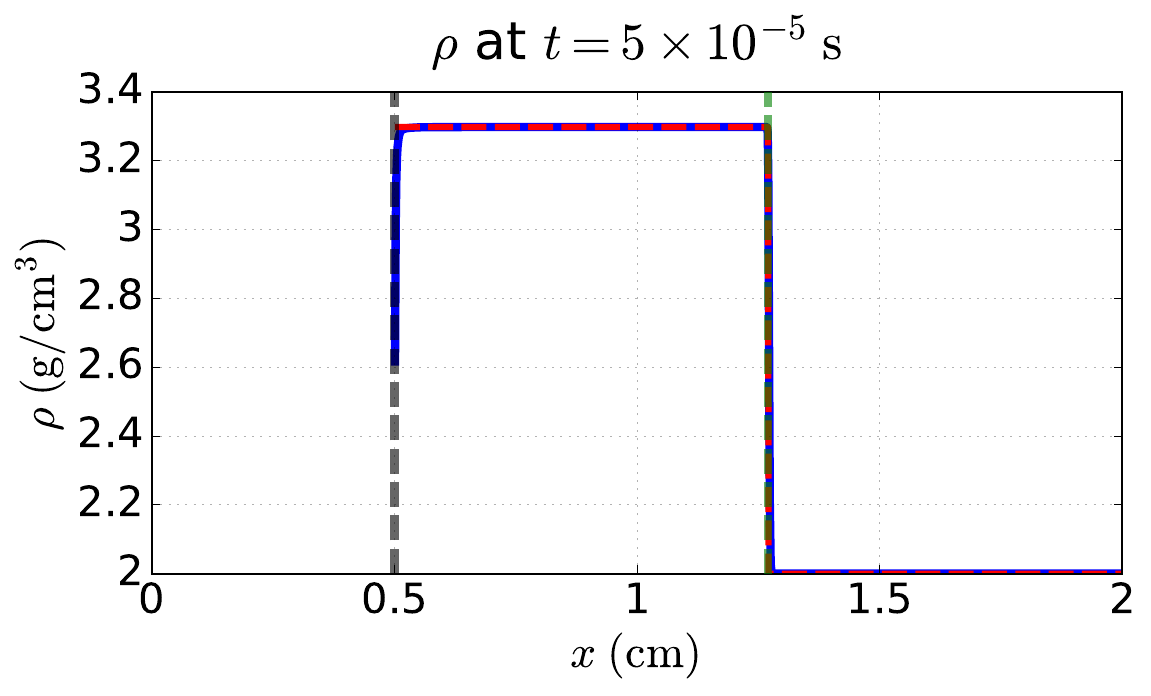}
	}\hfill
	\subfloat[Velocity.]{
		\includegraphics[width=0.48\textwidth]{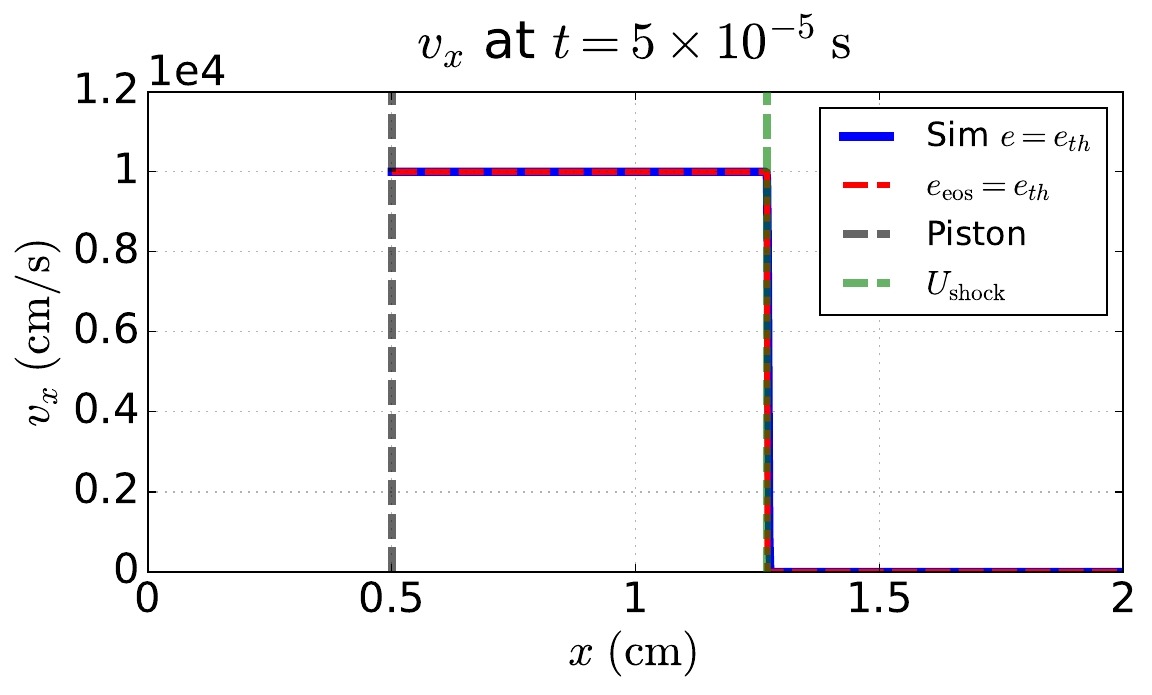}
	}

	\subfloat[Axial stress.]{
		\includegraphics[width=0.48\textwidth]{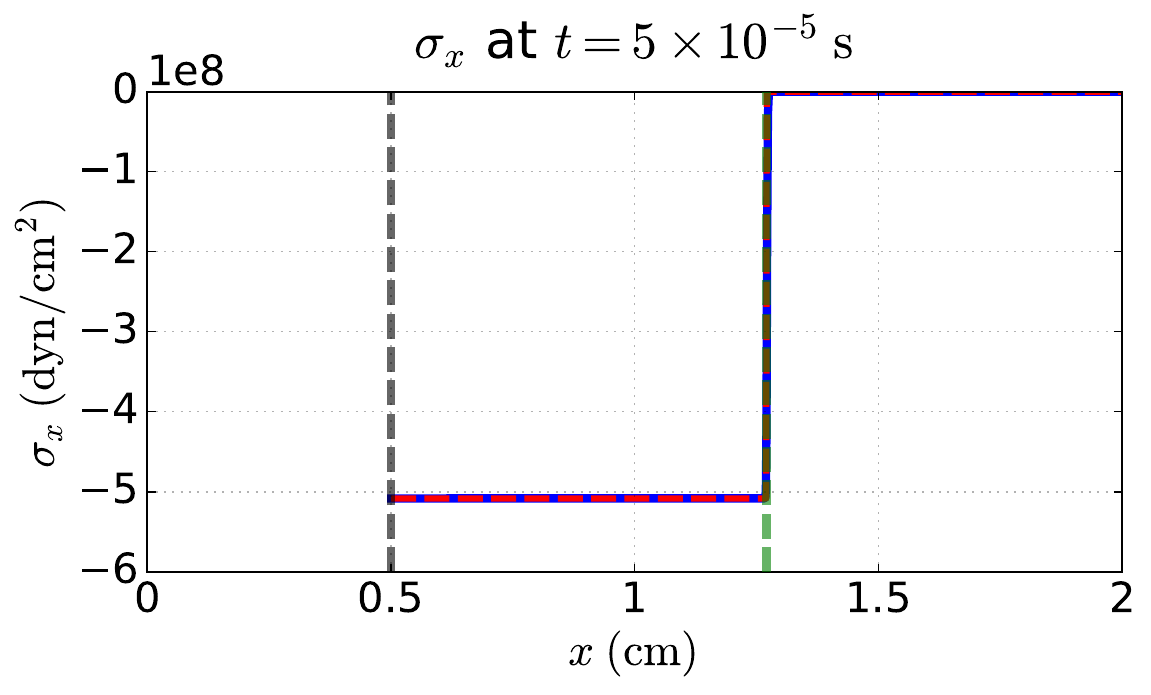}
	}\hfill
	\subfloat[Equivalent plastic strain.]{
		\includegraphics[width=0.48\textwidth]{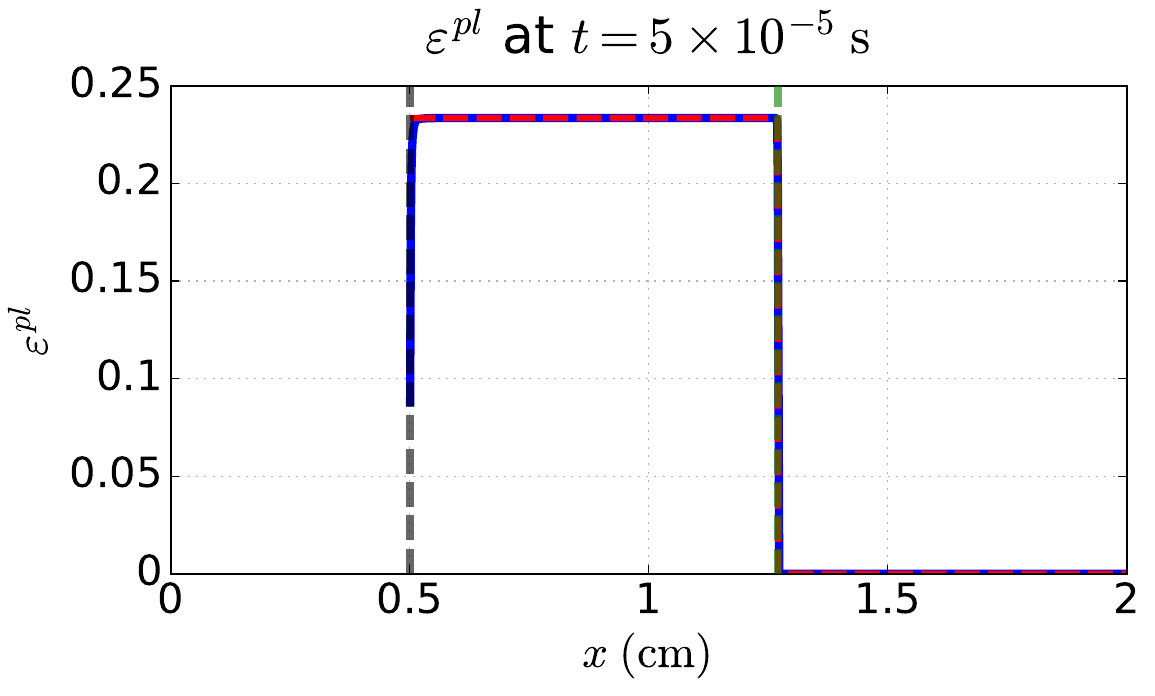}
	}
	\caption{Test~8: Ideal-gas (Table~\ref{tab:materials}, overdriven single-shock regime) at $t = 5\times10^{-5}~\mathrm{s}$. Analytic profiles are given in Table~\ref{tab:ig_pl_profile}. The full-internal-energy simulation and analytic curves are omitted because the two closures differ by at most $1.5\%$ for the plotted post-shock quantities (see Table~\ref{tab:ig_pl_values}).}
	\label{fig:ig_pl_combined}
\end{figure}

Ideal-gas (Table~\ref{tab:materials}). Artificial viscosity parameters: $c_1 = 0.5$, $c_2 = 1.0$. Piston velocity $v_{\mathrm{piston}} = 10{,}000~\mathrm{cm/s}$, domain length $L=2~\mathrm{cm}$, $N=1000$ cells, $t_{\mathrm{end}} = 5\times10^{-5}~\mathrm{s}$. Figure~\ref{fig:ig_pl_combined} compares the simulated and analytic profiles, for these parameters we are in the overdriven single-shock regime ($U_{s} > U_e^Y$). Table~\ref{tab:ig_pl_values} lists the solved values.

\begin{table}[!htbp]
\centering
\caption{Test~8: Computed post-shock states for ideal-gas (Table~\ref{tab:materials}, overdriven single-shock regime) under both EOS closures: thermal-energy ($e_{\mathrm{eos}}=e_{th}$) and full-internal-energy ($e_{\mathrm{eos}}=e=e_{th}+e_{el}$).}
\label{tab:ig_pl_values}
\begin{tabular}{llccr}
\toprule
& & \makecell{Thermal-energy \\ EOS closure} & \makecell{Full-internal-energy \\ EOS closure} & \\
Quantity & Units & $e_{\mathrm{eos}} = e_{th}$ & $e_{\mathrm{eos}} = e_{th} + e_{el}$ & Rel.\ diff.\ (\%) \\
\midrule
$U_s$ & cm/s & $2.54026\times10^{4}$ & $2.56095\times10^{4}$ & 0.808 \\
$\rho_2$ & g/cm$^3$ & 3.29848 & 3.28127 & 0.525 \\
$P_2$ & dyn/cm$^2$ & $4.88052\times10^{8}$ & $4.92190\times10^{8}$ & 0.841 \\
$e_{eos,2}$ & erg/g & $4.93209\times10^{7}$ & $5.00000\times10^{7}$ & 1.36 \\
$\varepsilon_{pl,2}$ & --- & $2.33543\times10^{-1}$ & $2.30055\times10^{-1}$ & 1.52 \\
$e_{el}^Y, e_{el,2}$ & erg/g & \multicolumn{2}{c}{$6.79055\times10^{5}$} & --- \\
\bottomrule
\end{tabular}
\end{table}
Table~\ref{tab:ig_pl_profile} lists the piecewise profiles under both EOS closures, specializing~\eqref{eq:spatial_profile} with the values from Table~\ref{tab:ig_pl_values}.

\begin{table}[!htbp]
\centering
\caption{Test~8: Piecewise profiles for ideal-gas (overdriven single-shock) under both EOS closures.}
\label{tab:ig_pl_profile}
\scriptsize
\begin{tabular}{@{}cl@{}}
\toprule
$e_{\mathrm{eos}}$ & Profiles \\
\midrule
\makecell{Thermal-energy \\ EOS closure \\ $e_{\mathrm{eos}}=e_{th}$} & $\begin{array}[t]{r@{\;=\;}l@{\quad}r@{\;=\;}l}
		\rho(x,t)
		& \begin{cases}
			3.29848 & x < 2.54026\times10^{4}\,t \\[4pt]
			2 & x \ge 2.54026\times10^{4}\,t
		\end{cases}
		&
		v_x(x,t)
		& \begin{cases}
			1\times10^{4} & x < 2.54026\times10^{4}\,t \\[4pt]
			0 & x \ge 2.54026\times10^{4}\,t
		\end{cases}
		\\[10pt]
		\sigma_x(x,t)
		& \begin{cases}
			-5.08052\times10^{8} & x < 2.54026\times10^{4}\,t \\[4pt]
			0 & x \ge 2.54026\times10^{4}\,t
		\end{cases}
		&
		\varepsilon^{pl}(x,t)
		& \begin{cases}
			0.233543 & x < 2.54026\times10^{4}\,t \\[4pt]
			0 & x \ge 2.54026\times10^{4}\,t
		\end{cases}
	\end{array}$ \\[12pt]
\midrule
\makecell{Full-internal-energy \\ EOS closure \\ $e_{\mathrm{eos}}=e_{th}\!+\!e_{el}$} & $\begin{array}[t]{r@{\;=\;}l@{\quad}r@{\;=\;}l}
		\rho(x,t)
		& \begin{cases}
			3.28127 & x < 2.56095\times10^{4}\,t \\[4pt]
			2 & x \ge 2.56095\times10^{4}\,t
		\end{cases}
		&
		v_x(x,t)
		& \begin{cases}
			1\times10^{4} & x < 2.56095\times10^{4}\,t \\[4pt]
			0 & x \ge 2.56095\times10^{4}\,t
		\end{cases}
		\\[10pt]
		\sigma_x(x,t)
		& \begin{cases}
			-5.12190\times10^{8} & x < 2.56095\times10^{4}\,t \\[4pt]
			0 & x \ge 2.56095\times10^{4}\,t
		\end{cases}
		&
		\varepsilon^{pl}(x,t)
		& \begin{cases}
			0.230055 & x < 2.56095\times10^{4}\,t \\[4pt]
			0 & x \ge 2.56095\times10^{4}\,t
		\end{cases}
	\end{array}$ \\
\bottomrule
\end{tabular}
\end{table}

\subsection{Effect of artificial viscosity} \label{subsec:av_comparison}

\begin{figure}[pos=htbp]
	\centering
	\subfloat[Density.]{
		\includegraphics[width=0.48\textwidth]{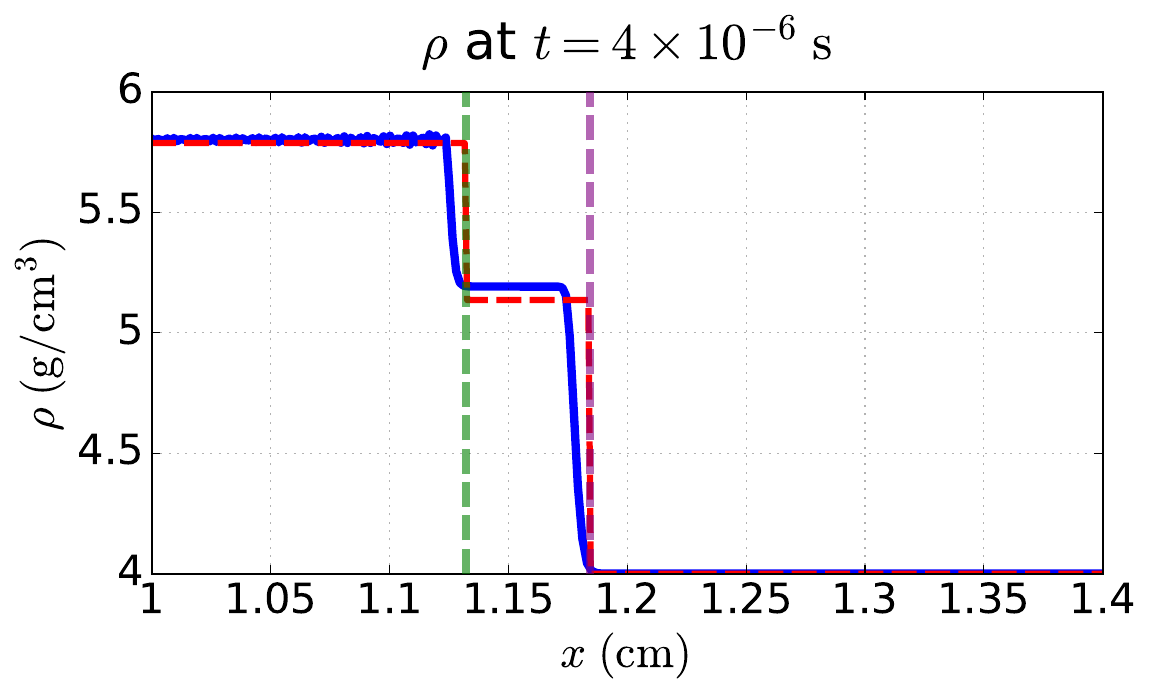}
	}\hfill
	\subfloat[Velocity.]{
		\includegraphics[width=0.48\textwidth]{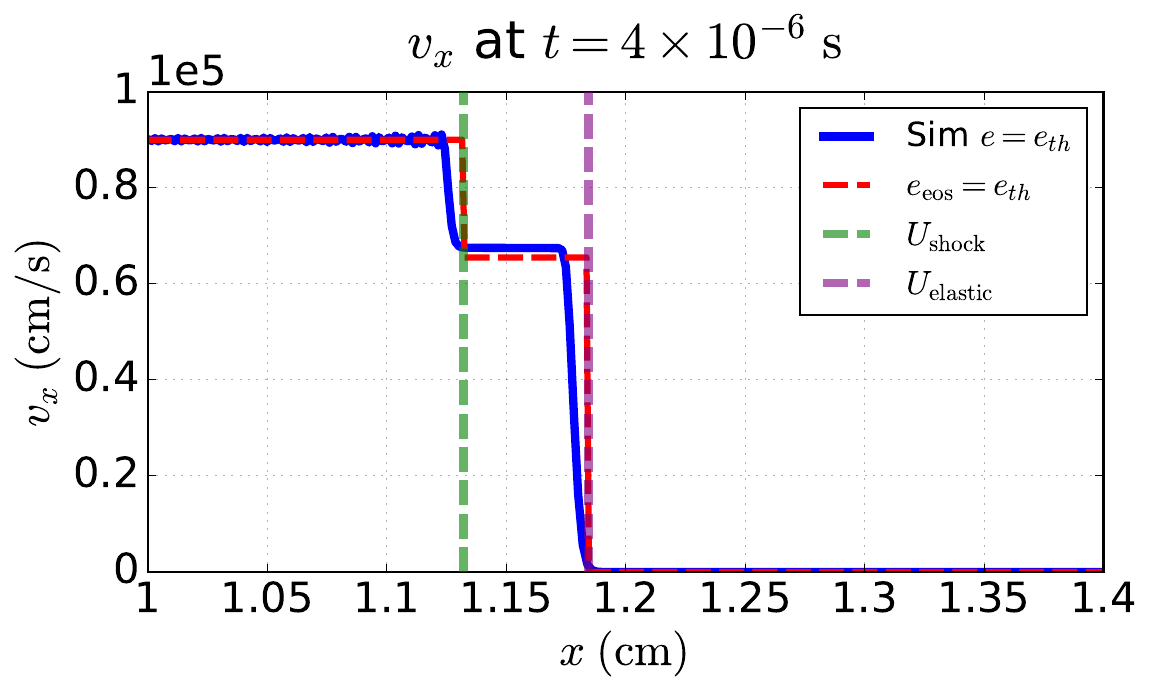}
	}

	\subfloat[Axial stress.]{
		\includegraphics[width=0.48\textwidth]{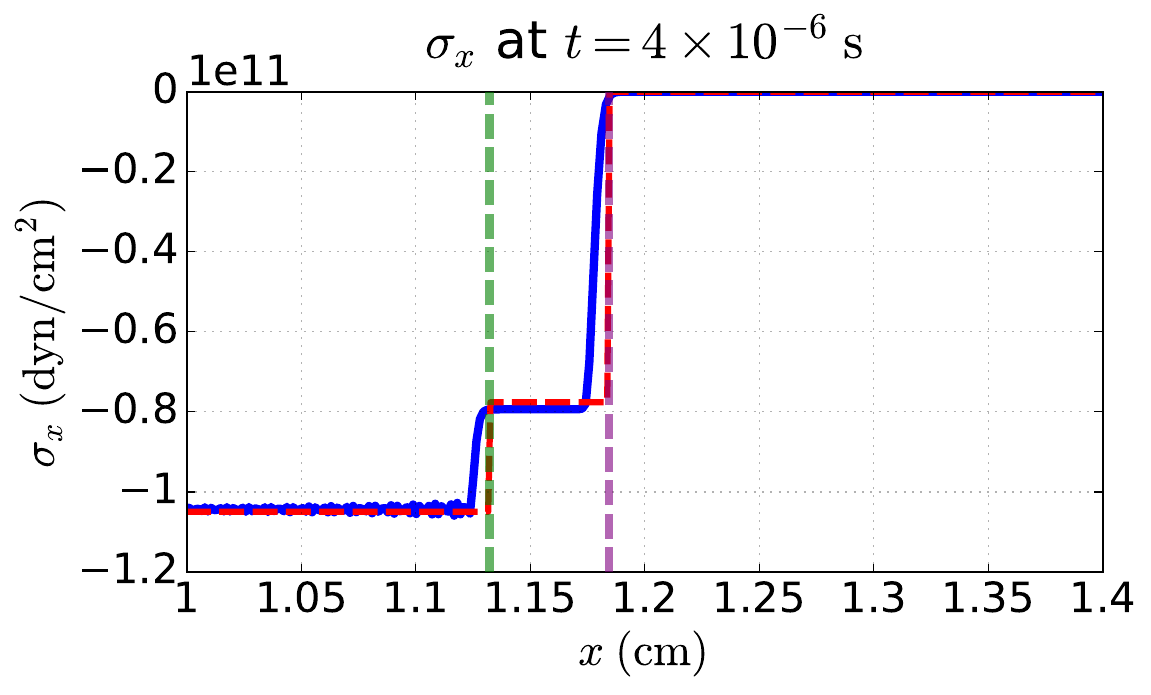}
	}\hfill
	\subfloat[Equivalent plastic strain.]{
		\includegraphics[width=0.48\textwidth]{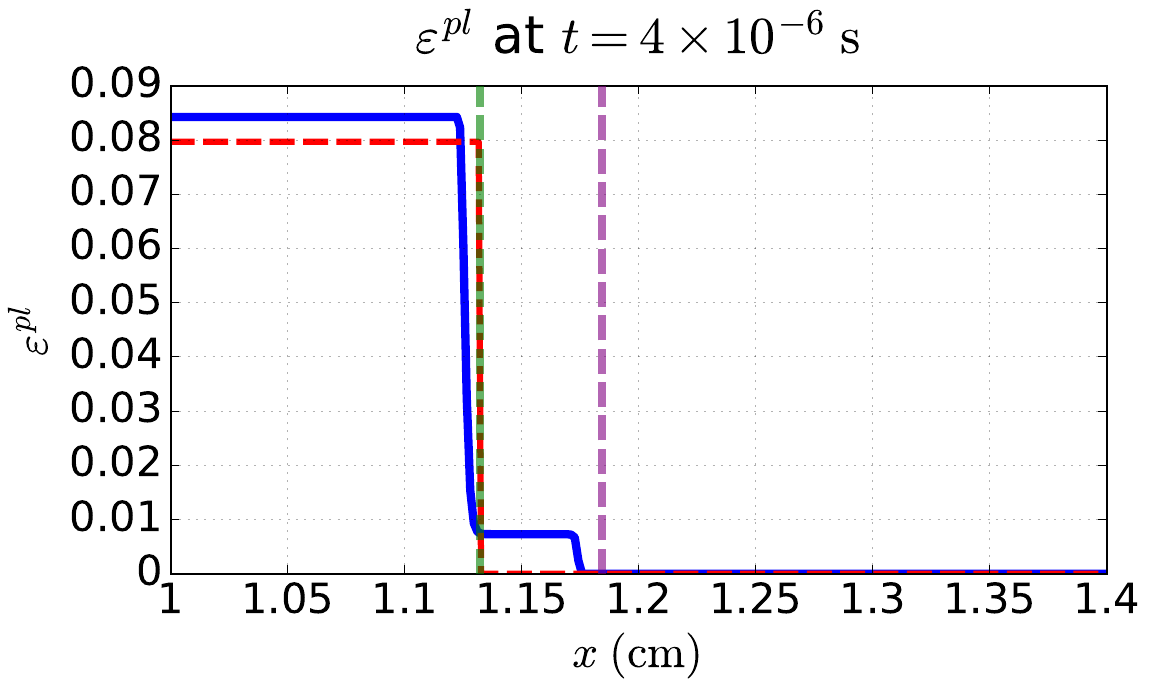}
	}
	\caption{Test~4: Mie--Gr\"uneisen~II (Table~\ref{tab:materials}, two-wave regime) with quadratic-only artificial viscosity ($c_1 = 0$) at $t = 4\times10^{-6}~\mathrm{s}$, zoomed into the wave region and compared with Figure~\ref{fig:mg_tw_combined} for the same problem with $c_1 = 0.5$. Removing the linear viscosity term produces nonphysical artifacts between the elastic precursor and the plastic shock, most visibly as a spurious bump in $\varepsilon^{pl}$ where the material should remain unplastified. The post-shock value of $\varepsilon^{pl}$ is also shifted away from the analytic plateau.}
	\label{fig:mg_tw_quadratic}
\end{figure}

For the shock-dominated cases considered here, the main numerical question is not only whether the artificial viscosity captures the shock, but whether the solution converges cleanly to the correct post-shock state. In the Kuropatenko artificial viscosity~\citep{KuropatenkoAF,CampbellShashkov2001} (see Appendix~\ref{app:viscosity}), the quadratic term~\citep{vonNeumann1950,MorganArcher2021}, controlled by $c_2$, provides the baseline shock dissipation, whereas the linear term~\citep{Landshoff1955}, controlled by $c_1$, suppresses the post-shock ringing that otherwise remains in the numerical solution. To isolate this role, we repeat Test~4, the Mie--Gr\"uneisen~II two-wave case (Section~\ref{subsec:mg_two_wave}), using quadratic-only artificial viscosity ($c_1 = 0$, $c_2 = 1.0$) instead of the combined formulation ($c_1 = 0.5$, $c_2 = 1.0$). Figure~\ref{fig:mg_tw_quadratic} shows that when the linear term is removed, oscillations appear behind the plastic shock in all fields, most visibly in the equivalent plastic strain and axial stress. When the linear damping term is removed, the simulation develops nonphysical artifacts between the elastic precursor and the plastic shock rather than simply a less smooth representation of the same profile. This is most clearly seen in the equivalent plastic strain, where a spurious bump appears in the region that should remain unplastified ahead of the plastic shock. The shocked state behind the plastic wave is also affected, since the equivalent plastic strain does not settle to the correct analytic plateau. This artifact is not eliminated by mesh refinement, and the quadratic-only simulations therefore do not converge cleanly to the analytic solution, as shown in the convergence study in the next subsection.

\subsubsection{Convergence study} \label{subsec:convergence}

We perform a convergence study for five piston configurations using mesh resolutions from 20 to 20000 cells on a logarithmic scale. The test cases are: Test~1, aluminum two-wave (Section~\ref{subsec:aluminum}), Test~2, copper two-wave (Section~\ref{subsec:copper}), Test~3, Mie--Gr\"uneisen~I elastic (Section~\ref{subsec:mg_elastic}), Test~4, Mie--Gr\"uneisen~II two-wave (Section~\ref{subsec:mg_two_wave}), and Test~8, Ideal-gas plastic (Section~\ref{subsec:ig_plastic}). For each case, resolution, and field variable we compute the normalized $L_1$ error against the analytic solution. The field variables are density $\rho$, velocity $v_x$, axial stress $\sigma_x$, and equivalent plastic strain $\varepsilon^{pl}$. For a simulated field $X$ and analytic reference $X^{\mathrm{ref}}$ on a grid with $N$ points, the normalized error is defined as
\begin{equation}
	L_1^{\mathrm{rel}}
	= \frac{\displaystyle\frac{1}{N}\sum_{i=1}^{N}
	  |X_i - X_i^{\mathrm{ref}}|}
	  {\displaystyle\max_i X_i^{\mathrm{ref}}
	   - \min_i X_i^{\mathrm{ref}}}
	\label{eq:L1_norm}
\end{equation}
where the denominator is the range of $X^{\mathrm{ref}}$. The convergence rate $p$ in $\mathcal{O}(h^p)$ is obtained by least-squares linear regression of $\ln(L_1^{\mathrm{rel}})$ against $\ln(h)$, where $h = L/N$ is the initial cell size. The study is carried out independently with quadratic-only artificial viscosity ($c_1 = 0$, $c_2 = 1.0$) and with the combined quadratic-plus-linear artificial viscosity ($c_1 = 0.5$, $c_2 = 1.0$), see Appendix~\ref{app:viscosity}.

\begin{figure}[pos=htbp]
	\centering
	\subfloat[$c_1 = 0$ (quadratic only).]{
		\includegraphics[width=0.48\textwidth]{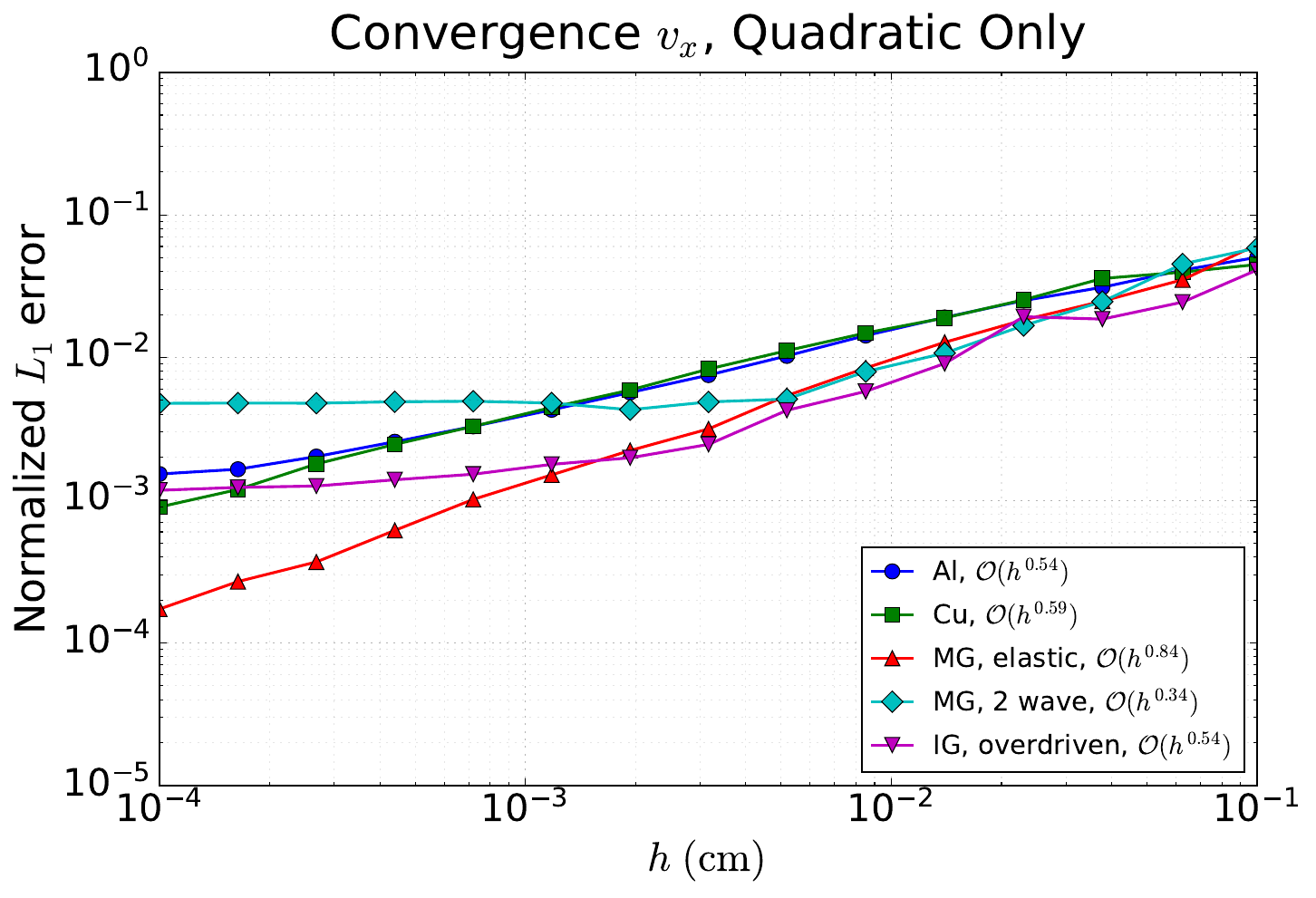}
	}\hfill
	\subfloat[$c_1 = 0.5$ (quadratic + linear).]{
		\includegraphics[width=0.48\textwidth]{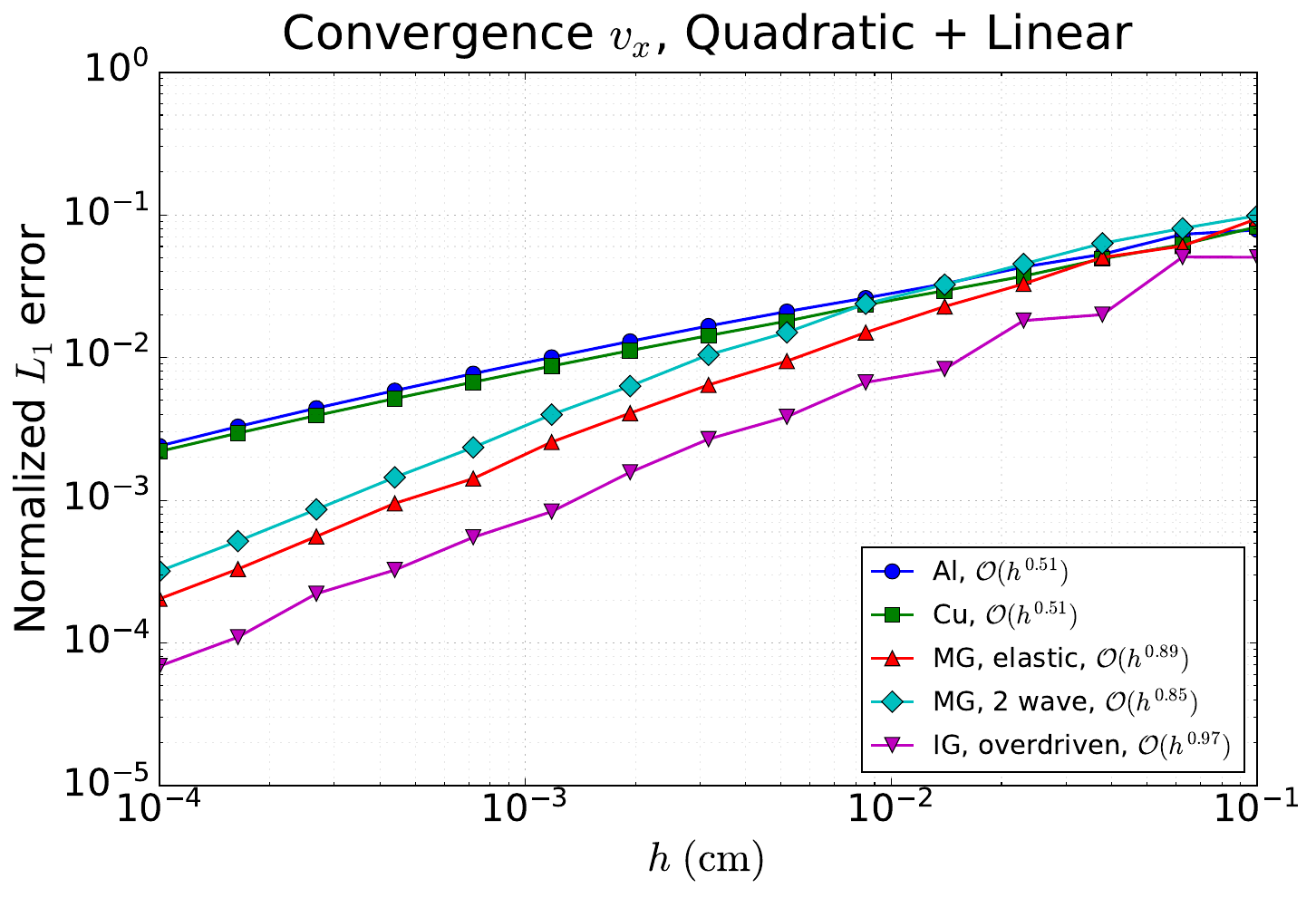}
	}
	\caption{Convergence of the normalized $L_1$ error in velocity $v_x$ for Tests~1--4 and~8, comparing quadratic-only viscosity (left) with quadratic-plus-linear viscosity (right). Including the linear term restores markedly steeper error decay in the shock-dominated cases.}

	\label{fig:convergence_velocity}
\end{figure}

\begin{figure}[pos=htbp]
	\centering
	\subfloat[$c_1 = 0$ (quadratic only).]{
		\includegraphics[width=0.48\textwidth]{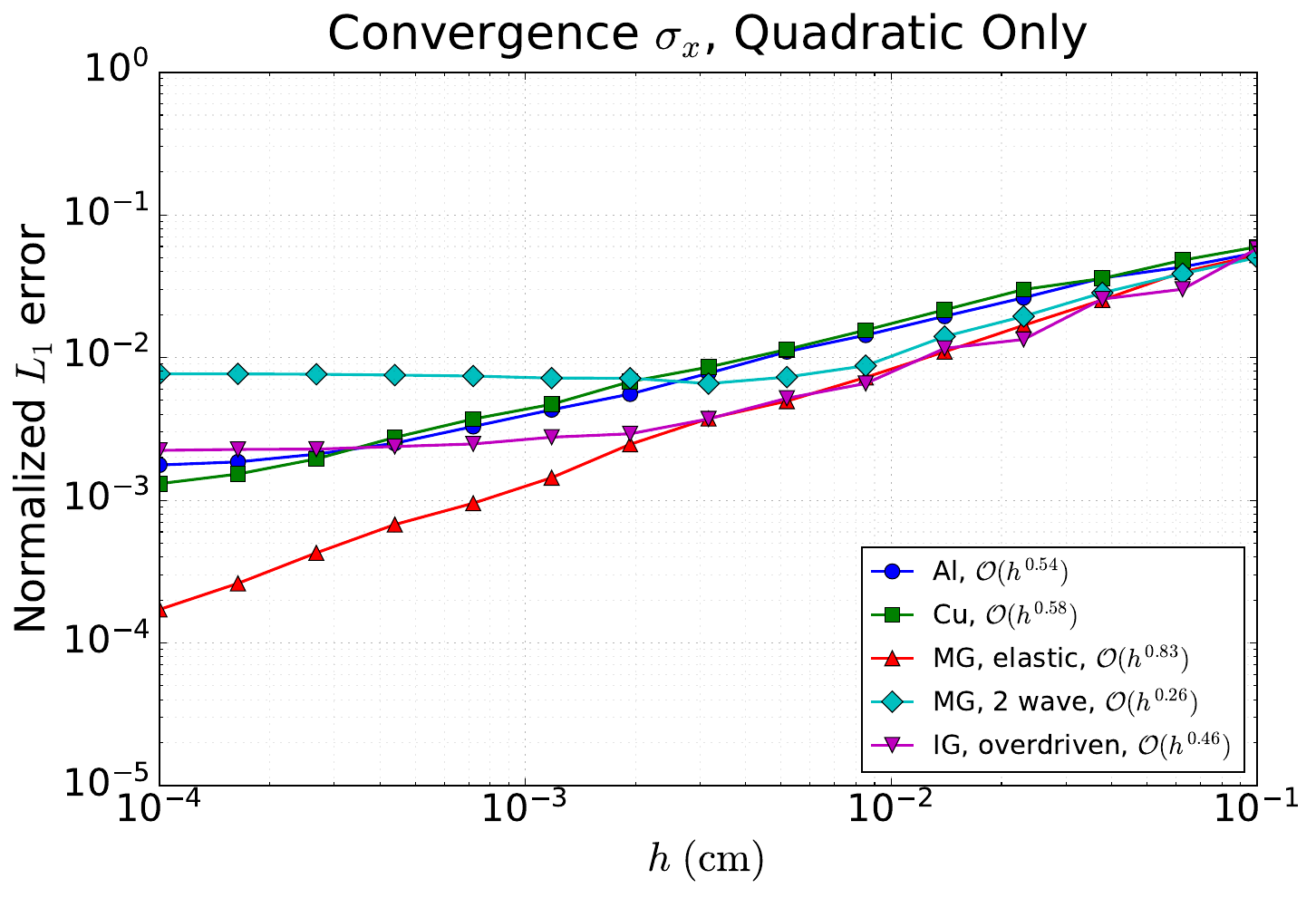}
	}\hfill
	\subfloat[$c_1 = 0.5$ (quadratic + linear).]{
		\includegraphics[width=0.48\textwidth]{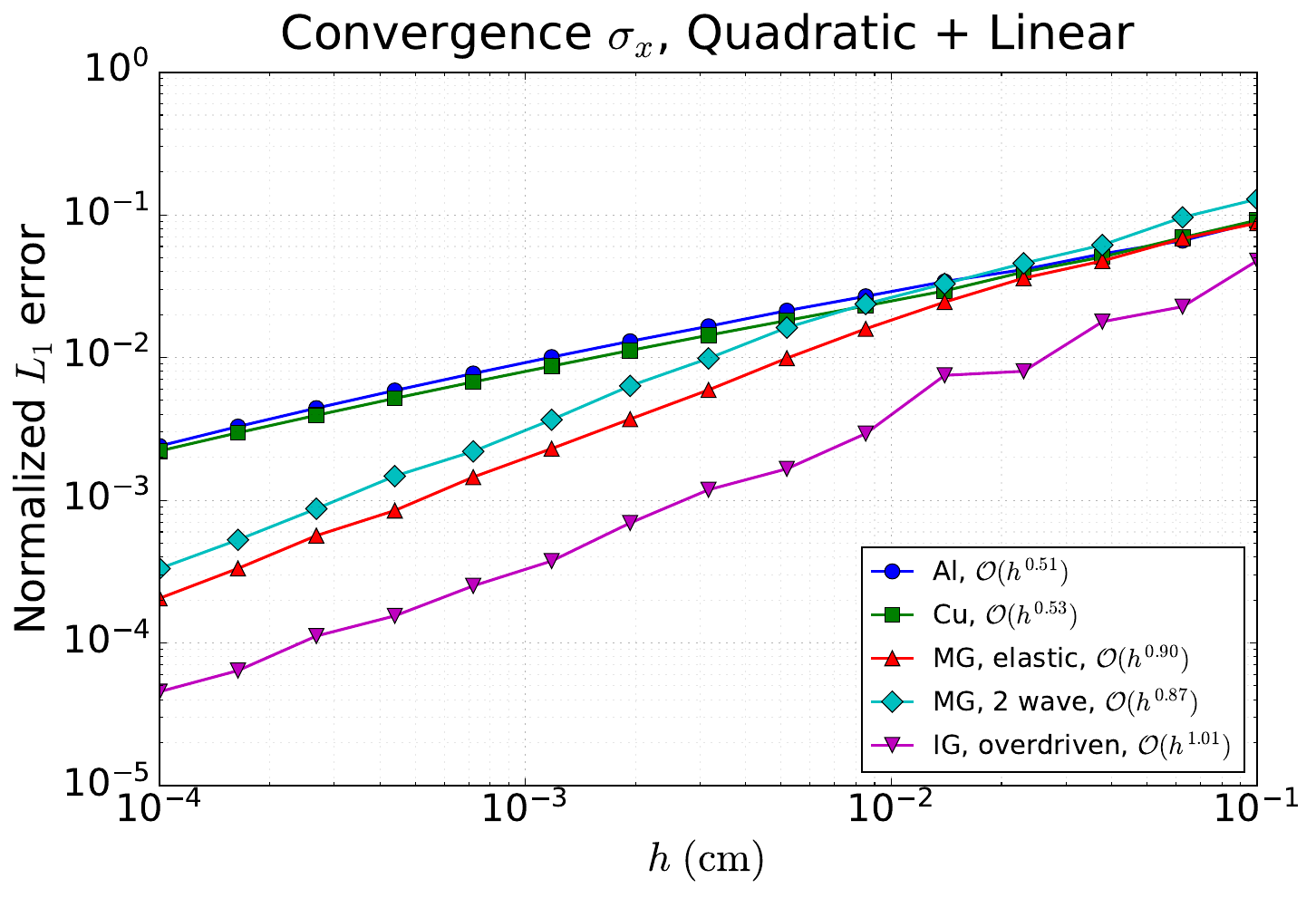}
	}
	\caption{Convergence of the normalized $L_1$ error in axial stress $\sigma_x$ for Tests~1--4 and~8, comparing quadratic-only viscosity (left) with quadratic-plus-linear viscosity (right). The improvement from the linear term is especially strong for the Mie--Gr\"uneisen~II two-wave case.}

	\label{fig:convergence_stress}
\end{figure}

\begin{figure}[pos=htbp]
	\centering
	\subfloat[$c_1 = 0$ (quadratic only).]{
		\includegraphics[width=0.48\textwidth]{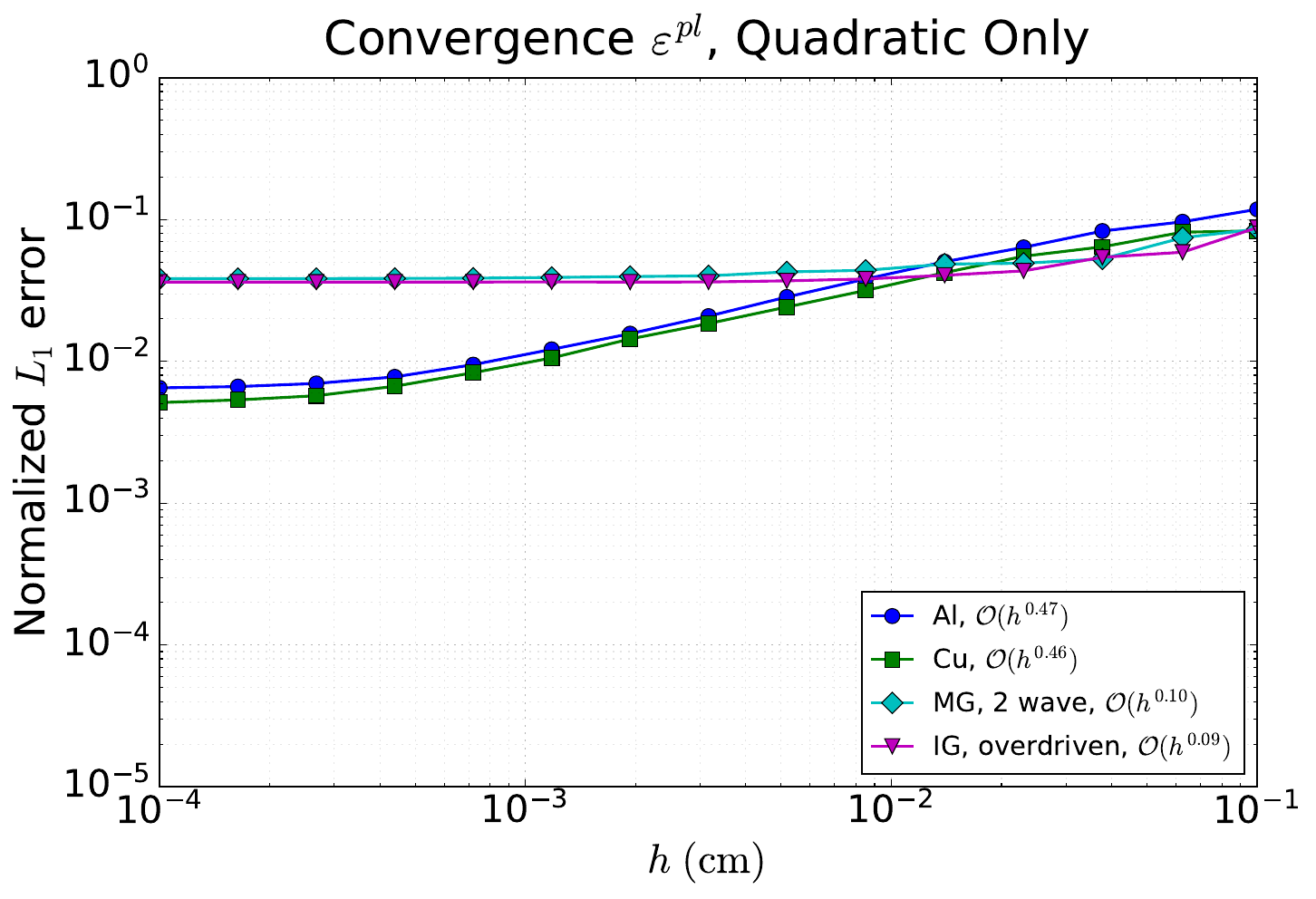}
	}\hfill
	\subfloat[$c_1 = 0.5$ (quadratic + linear).]{
		\includegraphics[width=0.48\textwidth]{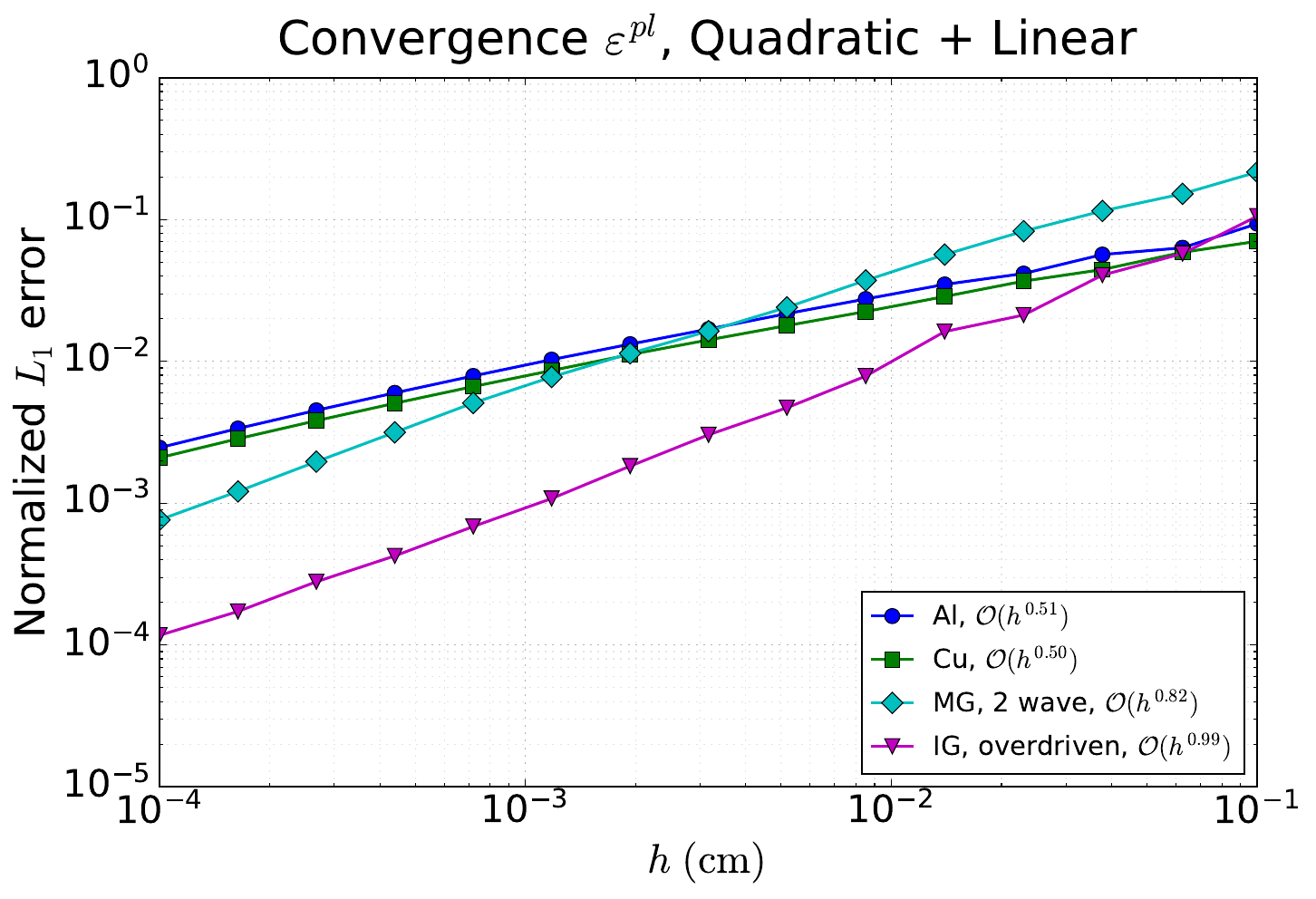}
	}
	\caption{Convergence of the normalized $L_1$ error in equivalent plastic strain $\varepsilon^{pl}$ for Tests~1,2, 4 and~8. Test~3 (MG, elastic) is omitted because it has no plastic deformation. Among the plotted fields, $\varepsilon^{pl}$ is the most sensitive to the presence of the linear viscosity term, with the largest improvement occurring in the strong-shock cases.}
	\label{fig:convergence_eps_pl}
\end{figure}

Figures~\ref{fig:convergence_density}--\ref{fig:convergence_eps_pl} and Table~\ref{tab:convergence_rates} show that the linear term is not merely a cosmetic addition. For the weak-shock aluminum and copper cases, the fitted rates are very similar with and without the linear term, indicating that the quadratic term alone is already adequate there. In contrast, once strong shocks are present, the effect of $c_1$ on convergence is substantial across all fields. In the Mie--Gr\"uneisen~II two-wave case (Test~4), the rates in $(\rho, v_x, \sigma_x, \varepsilon^{pl})$ increase from $(0.28, 0.34, 0.26, 0.10)$ with $c_1 = 0$ to $(0.82, 0.85, 0.87, 0.82)$ with $c_1 = 0.5$. The same trend appears in the ideal-gas plastic case (Test~8), where the rates improve from $(0.49, 0.54, 0.46, 0.09)$ to $(1.00, 0.97, 1.01, 0.99)$. The equivalent plastic strain is the most sensitive diagnostic, which is consistent with the strong oscillations seen in Figure~\ref{fig:mg_tw_quadratic}. Taken together, these results show that the quadratic term is sufficient to spread the shock, but the linear term is essential for obtaining robust convergence to the analytic solution in shock-dominated elastic--plastic piston problems. For comparison for a similar aluminum (Test~1) piston problem (second-order cell-centered Lagrangian scheme, grids of 125 to 1000 cells),~\citet{Shashkov2013_planar} report a convergence rate of $0.69$ for $\rho$, $0.71$ for $v_x$, and $0.63$ for the internal energy. All fall in the sub-first-order range expected for solutions containing discontinuities.

\begin{table}[!htbp]
\centering
\caption{Fitted convergence rates $p$ in $\mathcal{O}(h^p)$ for each test case and field variable. MG = Mie--Gr\"uneisen, IG = Ideal-gas. ``quadratic'' denotes $c_1 = 0$, $c_2 = 1$, ``quadratic + linear'' denotes $c_1 = 0.5$, $c_2 = 1$.}
\label{tab:convergence_rates}
\begin{tabular}{cll cccc}
\toprule
Test & Case & Viscosity & $\rho$ & $v_x$ & $\sigma_x$ & $\varepsilon^{pl}$ \\
\midrule
\multirow{2}{*}{1} & \multirow{2}{*}{Al} & quadratic          & 0.53 & 0.54 & 0.54 & 0.47 \\
                   &                     & quadratic + linear & 0.51 & 0.51 & 0.51 & 0.51 \\
\midrule
\multirow{2}{*}{2} & \multirow{2}{*}{Cu} & quadratic          & 0.55 & 0.59 & 0.58 & 0.46 \\
                   &                     & quadratic + linear & 0.52 & 0.51 & 0.53 & 0.50 \\
\midrule
\multirow{2}{*}{3} & \multirow{2}{*}{MG, elastic} & quadratic          & 0.84 & 0.84 & 0.83 & ---  \\
                   &                              & quadratic + linear & 0.86 & 0.89 & 0.90 & ---  \\
\midrule
\multirow{2}{*}{4} & \multirow{2}{*}{MG, 2 wave}  & quadratic          & 0.28 & 0.34 & 0.26 & 0.10 \\
                   &                              & quadratic + linear & 0.82 & 0.85 & 0.87 & 0.82 \\
\midrule
\multirow{2}{*}{8} & \multirow{2}{*}{IG, plastic} & quadratic          & 0.49 & 0.54 & 0.46 & 0.09 \\
                   &                              & quadratic + linear & 1.00 & 0.97 & 1.01 & 0.99 \\
\bottomrule
\end{tabular}
\end{table}

\begin{figure}[pos=htbp]
	\centering
	\subfloat[$c_1 = 0$ (quadratic only).]{
		\includegraphics[width=0.48\textwidth]{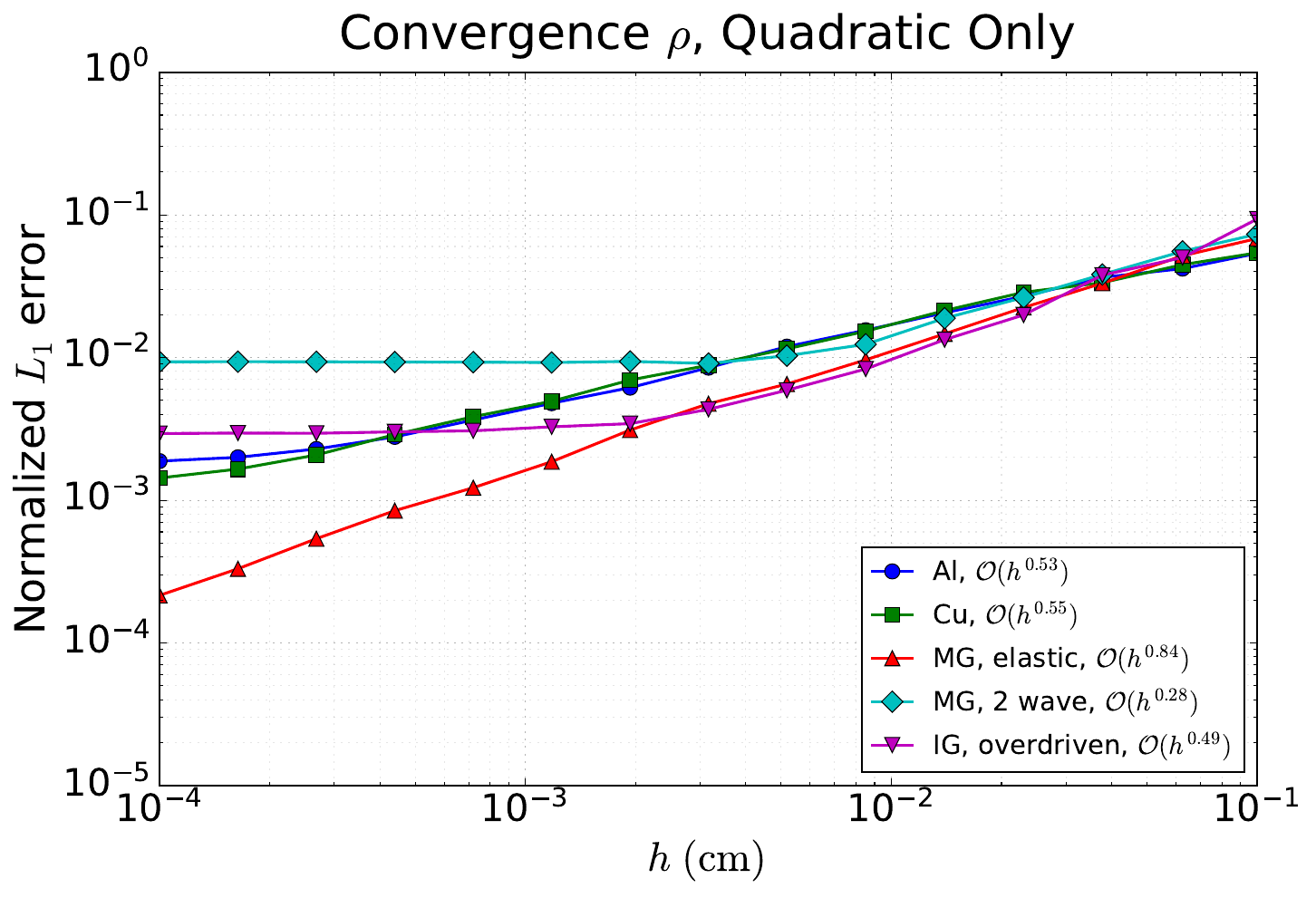}
	}\hfill
	\subfloat[$c_1 = 0.5$ (quadratic + linear).]{
		\includegraphics[width=0.48\textwidth]{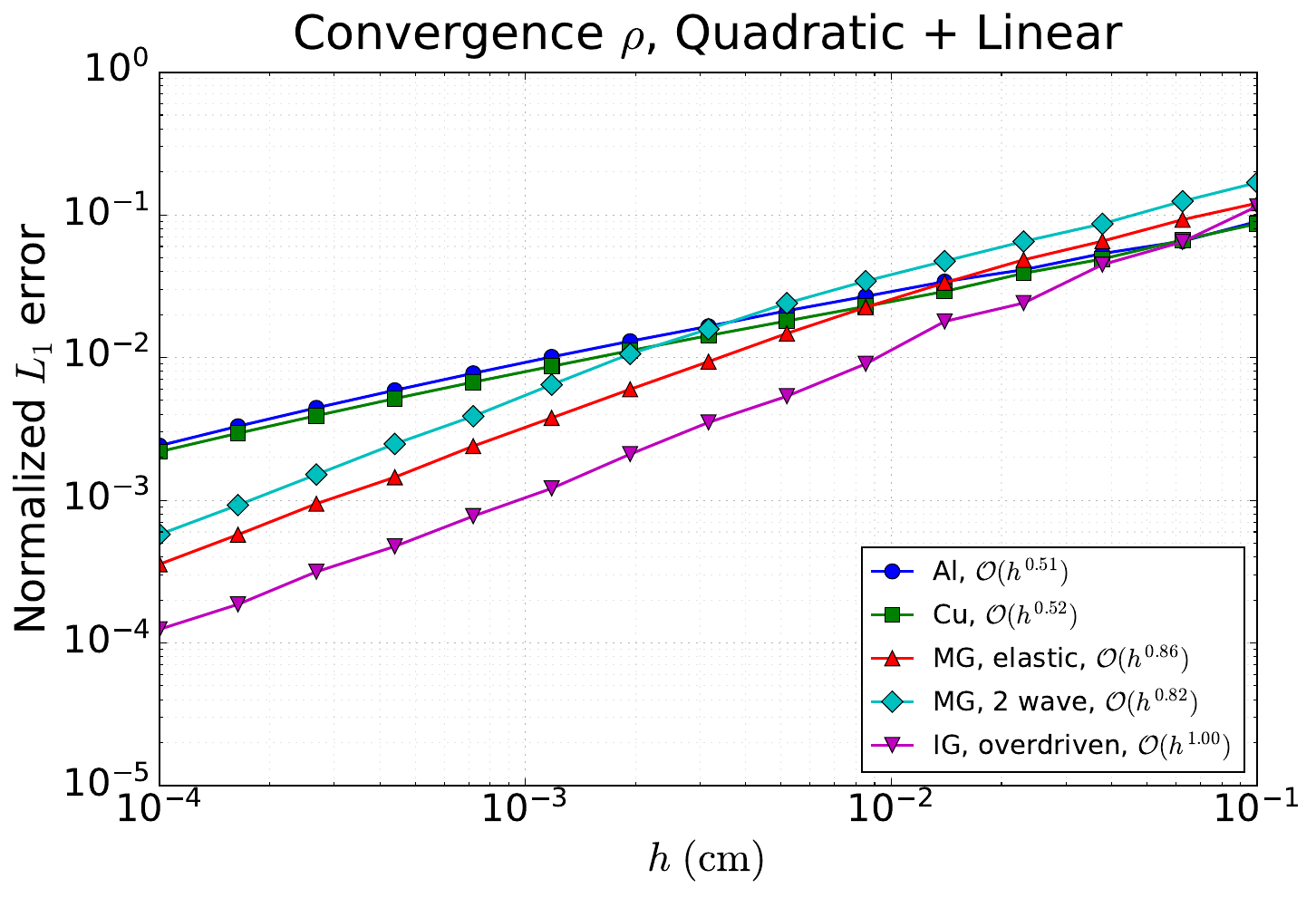}
	}
	\caption{Convergence of the normalized $L_1$ error in density $\rho$ for Tests~1--4 and~8, comparing quadratic-only viscosity (left) with quadratic-plus-linear viscosity (right). The linear term has little effect in the weak-shock cases, but substantially improves the strong-shock MG two-wave and IG overdriven cases.}

	\label{fig:convergence_density}
\end{figure}

\section{Conclusions} \label{sec:conclusions}

We have derived a complete analytic solution of the one-dimensional elastic--perfectly plastic piston problem in a hypoelastic solid under uniaxial strain for a general equation of state. The analysis covers all three wave structures of interest: a single elastic wave, a two-wave elastic--plastic solution with an elastic precursor followed by a plastic shock, and the overdriven single-shock regime, in which the plastic shock overtakes the elastic precursor and the response reduces to a single elastoplastic shock. The formulation is developed in parallel for two EOS closures: the full-internal-energy EOS closure ($e_{\mathrm{eos}}=e=e_{th}+e_{el}$), in which the EOS is supplied with the total internal energy, and the thermal-energy EOS closure ($e_{\mathrm{eos}}=e_{th}$), in which recoverable elastic shear energy is excluded from the EOS input and the elastic contribution is tracked separately.

The main analytical result is a unified set of relations for the wave speeds, yield state, post-wave states, and piecewise-constant solution profiles under a general EOS $P=P(e_{\mathrm{eos}},\rho)$. This extends the widely used piston solutions by incorporating the thermal--elastic energy decomposition directly into the exact solution and by treating the elastic, two-wave, and overdriven regimes within a single framework. In this form, the solution isolates the role of the EOS closure in a canonical elastic--plastic benchmark and makes explicit how stored deviatoric elastic energy enters the wave construction.

The comparison between the two closures shows that the distinction is negligible when $Y_0/G \ll 1$, but can become substantial when $Y_0/G$ is moderate or large. In particular, differences are most pronounced in the elastic branch and in the two-wave regime, where the EOS coupling influences the precursor state, the yield state, and the admissible wave speeds. In the overdriven regime, the sensitivity is reduced once the elastic energy has saturated at its yield value. These results identify the parameter range in which the conventional practice of supplying the EOS with the total internal energy ceases to be an innocuous approximation.

The analytic solution also provides a useful verification target for numerical methods for compressible elastic--plastic flow. Comparisons with the compatible staggered-grid Lagrangian scheme show good agreement across Mie--Gr\"uneisen and ideal-gas test problems spanning the three wave regimes and a broad range of $Y_0/G$. The convergence study exhibits the expected sub-first-order behavior for discontinuous solutions and shows that retaining the linear artificial-viscosity term~\citep{Landshoff1955} alongside the quadratic term~\citep{vonNeumann1950,MorganArcher2021} of the Kuropatenko artificial viscosity~\citep{KuropatenkoAF} improves robustness and convergence in shock-dominated cases.

Overall, the present work provides a general-EOS benchmark for elastic--plastic piston problems that is simultaneously useful for analysis and for code verification. It also shows that the choice of EOS closure, whether recoverable elastic shear energy is included in or excluded from the EOS input, can materially affect the solution structure outside the small-$Y_0/G$ regime, and therefore should be taken into account in the verification and interpretation of numerical simulations of solid dynamics. Natural extensions of the present framework include the incorporation of strain hardening and rate- and temperature-dependent strength models, such as those of \citet{Steinberg_Guinan} and \citet{JOHNSON_COOK}, thereby extending the applicability of the analysis to a broader class of materials. \citet{Lieberman2026MultiMat} recently obtained the hypoelastic solution for linear and power-law hardening.

\appendix

\section{Mie--Gr\"uneisen Equation of State} \label{app:MG}

The Mie--Gr\"uneisen equation of state with constant Gr\"uneisen parameter $\Gamma(\rho) = \Gamma_0$ is~\citep{wilkins2013computer,Shashkov2013_planar}
\begin{equation}
	P(e_{\mathrm{eos}},\rho) = P_H(\rho) + \Gamma_0\rho(e_{\mathrm{eos}} - e_H(\rho))
	\label{eq:MG_eos}
\end{equation}
where $e_{\mathrm{eos}}=e=e_{th}+e_{el}$ in the full-internal-energy EOS closure and $e_{\mathrm{eos}}=e_{th}$ in the thermal-energy EOS closure. The Hugoniot reference pressure and specific energy are
\begin{equation}
	P_H(\rho) =
	\begin{cases}
		\dfrac{\rho_0 C_0^2 \mu}{(1-s\mu)^2} & \rho \ge \rho_0 \\[6pt]
		\rho_0 C_0^2 \mu & \rho < \rho_0
	\end{cases}
	\label{eq:PH}
\end{equation}
\begin{equation}
	e_H(\rho) = \frac{1}{2}P_H(\rho)\frac{\mu}{\rho_0}
	\label{eq:eH}
\end{equation}
where $\mu = 1 - \rho_0/\rho$, $C_0$ is the bulk sound speed at reference density, and $s$ is the Hugoniot slope parameter.

\section{Artificial Viscosity} \label{app:viscosity}

We use the Campbell--Shashkov tensor artificial-viscosity corner force~\citep[Eq.~(50)]{CampbellShashkov2001}, integrated into the numerical scheme presented in~\citet{companion}. In the one-dimensional setting of the present work, the tensor formulation reduces to the Kuropatenko artificial viscosity~\citep{KuropatenkoAF,CARAMANA199870}. The scalar viscosity coefficient is
\begin{equation}
	q_{\mathrm{Kur},c}^{p}
	=
	\begin{cases}
		\rho_{c}^{p}\,|\Delta v_{c}^{p}|
		\left(
		\dfrac{c_2(\gamma_c+1)}{4}\Delta v_{c}^{p}
		+\sqrt{
			\left(\dfrac{c_2(\gamma_c+1)}{4}\Delta v_{c}^{p}\right)^2
			+\left(c_1 c_{s,c}\right)^2}
		\right) & (\nabla\cdot\vec{u})_{c}^{p}<0\\[4pt]
		0 & (\nabla\cdot\vec{u})_{c}^{p}\ge0
	\end{cases}
	\label{eq:q_kur}
\end{equation}
where $|\Delta v_{c}^{p}|$ is the velocity jump across the cell boundaries adjacent to point $p$. Here $c_{s,c}$ is the local sound speed and $c_1$, $c_2$ are dimensionless coefficients. The quadratic contribution~\citep{vonNeumann1950,MorganArcher2021} (controlled by $c_2$) provides the principal shock dissipation, while the linear contribution~\citep{Landshoff1955} (controlled by $c_1$) damps post-shock oscillations, see~\citet{Wilkins1980} for their multidimensional use. Setting $c_1 = 0$ recovers a purely quadratic formulation. For the full derivation and geometric details of the multi-dimensional tensor form, see~\citet{CampbellShashkov2001} and~\citet{CARAMANA199870}.

\section*{Declaration of generative AI and AI-assisted technologies in the manuscript preparation process}

During the preparation of this work the authors used ChatGPT 5.4 and Opus 4.6 in order to assist with writing and refactoring the solver code, writing code to generate the plots for the paper, and improving phrasing and wording. After using these tools, the authors reviewed and edited the content as needed and take full responsibility for the content of the published article.

\section*{Declaration of interests}

The authors declare that they have no known competing financial interests or personal relationships that could have appeared to influence the work reported in this paper.

\printcredits

\FloatBarrier
\bibliographystyle{elsarticle-num-names}
\bibliography{bib}

\end{document}